\documentclass[journal]{IEEEtran}
\usepackage{amsmath,amsfonts,amssymb}
\usepackage{algorithmic}
\usepackage{algorithm}
\usepackage{array}
\usepackage{textcomp}
\usepackage{xurl}
\usepackage{hyperref}
\usepackage{stfloats}
\usepackage{url}
\usepackage{verbatim}
\usepackage{graphicx}
\usepackage{cite}
\usepackage[table]{xcolor}
\usepackage{caption}
\usepackage{subcaption}
\usepackage[capitalise, noabbrev]{cleveref}
\usepackage[utf8]{inputenc}
\usepackage{comment}
\usepackage{overpic}
\usepackage{booktabs}
\usepackage{forest}
\usepackage{tikz}
\usepackage{pgfplots}
\usepackage[most]{tcolorbox}
\usepackage{balance}

\usepackage{newfloat}

\DeclareFloatingEnvironment[
    fileext=los,
    listname={List of Sidebars},
    name=Sidebar
]{mysidebarfloat}

\pgfplotsset{compat=1.18}
\usetikzlibrary{positioning,calc}
\usepgfplotslibrary{fillbetween}

\definecolor{cF1}{HTML}{2A78D6}
\definecolor{cF2}{HTML}{EB6834}
\definecolor{cMV}{HTML}{7C5CC4}
\definecolor{cNavy}{HTML}{0B2F86}
\definecolor{cRed}{HTML}{D63B3A}
\definecolor{cGreen}{HTML}{1F9D6B}
\definecolor{cAmber}{HTML}{E8A317}
\definecolor{cInk}{HTML}{1F1F1D}
\definecolor{cGray}{HTML}{5B5A55}
\definecolor{cBrown}{HTML}{8A6A3B}
\definecolor{cL1}{HTML}{8B5A2B}
\definecolor{cL2}{HTML}{2B2B2B}
\definecolor{cL3}{HTML}{9A9A9A}

\newcommand{\Yes}{\cellcolor{cGreen!75}\textcolor{white}{\checkmark}}
\newcommand{\Prt}{\cellcolor{cGreen!25}$\circ$}
\newcommand{\No}{--}
\newcommand{\Wrs}{\cellcolor{cRed!75}\textcolor{white}{!}}

\newtcolorbox{sidebar}[1]{enhanced, breakable=false, colback=cF1!4, colframe=cF1!70!black, boxrule=0.6pt, arc=2pt,
  fonttitle=\bfseries\sffamily\small, title={#1}, left=4pt, right=4pt, top=3pt, bottom=3pt, fontupper=\small}

\newsavebox{\xsLVbare}\newsavebox{\xsMV}\newsavebox{\xsABC}\newsavebox{\xsCable}\newsavebox{\xsTrafo}
\tikzset{xsring/.style={draw=cGray!70, line width=0.4pt, fill=white}}
\sbox{\xsLVbare}{\tikz{\draw[xsring] (0,0) circle (0.23);
  \draw[cBrown!80!black, line width=0.8pt] (-0.19,-0.03) -- (0.19,-0.03);
  \foreach \x in {-0.15,-0.05,0.05,0.15} \fill[black!75] (\x,0.02) circle (0.028);}}
\sbox{\xsMV}{\tikz{\draw[xsring] (0,0) circle (0.23);
  \draw[cBrown!80!black, line width=0.8pt] (-0.19,-0.05) -- (0.19,-0.05);
  \foreach \x in {-0.14,0,0.14} {\draw[cMV, line width=0.5pt] (\x,-0.05) -- (\x,0.03); \fill[cMV] (\x,0.05) circle (0.03);}}}
\sbox{\xsABC}{\tikz{\draw[xsring] (0,0) circle (0.23);
  \foreach \a in {45,135,225,315} {\fill[black] (\a:0.07) circle (0.068); \fill[cGray!55] (\a:0.07) circle (0.034);}}}
\sbox{\xsCable}{\tikz{\draw[xsring] (0,0) circle (0.23);
  \fill[black!85] (0,0) circle (0.185);
  \fill[cL1] (0,0) -- (0.15,0) arc (0:90:0.15) -- cycle; \fill[cL2!80] (0,0) -- (0,0.15) arc (90:180:0.15) -- cycle;
  \fill[cL3] (0,0) -- (-0.15,0) arc (180:270:0.15) -- cycle; \fill[cF1] (0,0) -- (0,-0.15) arc (270:360:0.15) -- cycle;
  \draw[white, line width=0.4pt] (-0.15,0)--(0.15,0) (0,-0.15)--(0,0.15);}}
\sbox{\xsTrafo}{\tikz{\draw[xsring] (0,0) circle (0.23);
  \draw[cMV, line width=0.7pt] (-0.06,0) circle (0.11); \draw[cF1, line width=0.7pt] (0.06,0) circle (0.11);}}

\begin{document}

\markboth
{CUED 4B19, 9/2026}{}

\IEEEpubid{10.17863/CAM\$50.00~\copyright~2026 SMG, all rights reserved}

\title{
When the Last Mile of the Electricity Grid Reaches Its Limits:\\
Electrification, Electronification, Bidirectional Power Flow, and the Emerging Fragility of Power Distribution in the UK and Worldwide
 }

 \author{%
	\vskip 1em
    Stephan Goetz
	
}

\maketitle

\begin{abstract}
The world is undergoing a second wave of electrification. Whereas the first one around 1900 brought electricity to almost every place within only a few decades, it got stuck at about only one fifth of all energy. The second wave aims for the remaining share that is still fossil. However, the infrastructure was not made for this second wave.

The secondary distribution system, the last few hundred metres of cable or overhead line between the medium- to low-voltage substation and the customer, was built as the passive end of a one-way power system: power came from large plants and flowed from the higher voltage levels down to home level, loads were small and not strongly correlated so that they rarely peaked together, and fuses relied on large fault currents as well as choke points where they can reliably interrupt the current. Several developments stress this part of the grid. The ongoing electrification of everything adds large loads previously unknown to households. Rooftop photovoltaics and home batteries place generation and storage operated without incorporated grid needs where none was planned. In-house artificial-intelligence (AI) racks in companies may be the newest addition to these rapidly fluctuating, purely electronic loads of high power with active feedback control. Electric vehicle chargers, which preceded them in this class of loads, are still increasing steadily in number. Almost all of these devices are connected through electronic converters with fast feedback control and hard current limits, which assume a stiff supply voltage. The grid historically consists of slow magnetic, mechanical, and thermal components, and is now encircled by electronics. Electronic devices follow fast development cycles, whereas grid assets need to last for decades.

The consequential problems are voltage rise and drop, thermal overload due to high-power generation and load bypassing substation protection, blinded monitoring and protection, phase unbalance, reduced fault current, and the inability of electronic inverters to support the grid during faults, voltage distortion and resonance in high-impedance networks, and the simultaneous disconnection of inverters during wide-area voltage dips. A common theme is that the connected power keeps growing, whereas the grid impedance is unchanged. Remedies such as voltage support through reactive power from inverters, now mandatory in many places, have limited effect in underground cables and load the distribution grid and its equipment with reactive current. Under this physical and technical pressure, regulators worldwide are reacting and testing measures such as direct control of consumers' devices, dynamic export limits, and waiting lists for new connections. We furthermore compare technical remedies, including reinforcement, regulated transformers, electronics in the grid, and grid-supportive inverter functions.
\end{abstract}

\newpage
\section{Introduction}\label{sec:intro}
\IEEEpubidadjcol

\IEEEPARstart{W}{ithin} five years, regulators in several countries had to respond to technical and physical pressure to set up rules that would have been unusual a decade ago. Since 2024, German distribution system operators (DSOs) have the means to throttle heat pumps, air conditioning, vehicle chargers, and battery storage in consumers' homes when the local grid is under pressure (Section~14a of the German Energy Industry Act, EnWG). Since February 2025, they can also remotely curtail new solar systems from 7\,kWp (Section~9 of the Renewable Energy Sources Act, EEG)~\cite{BNetzA2023par14a,Solarspitzen2025}. New rooftop PV systems in South Australia must be able to follow export limits that the grid operator updates in near real time, and most owners accept them in exchange for exporting more than a fixed 1.5\,kW per phase~\cite{SAPN2023flexible,SolarQuotes2025sapn}. In the Netherlands, households have been queued for grid connections since July 2026~\cite{Netbeheer2026congestion}, and in several Chinese provinces a large share of counties has already run out of grid capacity for new distributed photovoltaic (PV) systems~\cite{WRI2025china}. Customer complaints reflect the same limits: in 2023, solar inverters of about one in twenty Dutch PV owners disconnected because of over-voltage. Complaints at the Dutch DSO Enexis rose from 1,300 to 3,759 within one year~\cite{SolarMag2026nl}.

For at least a decade, the public debate on the energy transition has focused on new high-voltage transmission lines, which have also been the subject of legislation (e.g., the German redispatch rules, which allow transmission system operators to override the market schedules of power plants to relieve congested lines). The problems above, however, do not originate in generation or transmission. They occur in the last stretch of the grid, the medium- and particularly the low-voltage (LV) distribution grid, which delivers electricity at 230\,V/400\,V in most of Europe, Africa, Asia, and Oceania as well as in parts of South America or at 120\,V/240\,V in North America and 100\,V/200\,V in Japan.

The last stretch of the grid was built as the passive end of a one-way system. Power was generated in large plants, transmitted at high voltage, and passed down through the medium-voltage (MV) to consumers on the low-voltage level whose individual demand was small and which rarely required peak power at the same time (so-called load diversity). Accordingly, the voltage was set preferably high at the output of the transformer, closer to the upper tolerance limit because it would only fall on its way downstream, along the feeder due to the feeder's impedance. Cables and transformers were dimensioned for a fraction of the sum of the individual customers' fuse ratings to give the customers more peak power, which they would not need at the same time anyway. As all power came from the transformer and faults furthermore led to sufficiently high currents, a fuse at the transformer would reliably trigger and could protect all downstream equipment. Below the secondary substation, a grid operator is practically blind as it does not have sensors there, and also smart meters do not substantially change that as they are still rare in some countries and, where installed, deliver measurements to the grid operator with a delay at a low rate or only on request. Four changes now invalidate these assumptions.

\begin{mysidebarfloat}
\begin{sidebar}{Box 1: A short glossary}
\textbf{Distribution system operator (DSO)}: the company that owns and operates the distribution grid, often but not always with secondary and primary distribution of a region, typically low-voltage and often also medium-voltage, rarely sub-transmission high-voltage lines, and connects customers to them, although they may buy their electricity from another company. In the United Kingdom, the operator is called \textbf{distribution network operator (DNO)}. Since 2023, the British DNOs also perform the functions of a DSO under their licences~\cite{Ofgem2024dso}.
\textbf{Feeder}: a cable or overhead line leaving a substation that supplies a street or area; low-voltage feeders in Europe are typically 0.2--1\,km long.
\textbf{Service cable, cut-out}: the service cable connects a house to the feeder and ends in the cut-out, a sealed box with the service fuse ahead of the meter. A service shared by several houses is called looped.
\textbf{Fuse link (gG)}: the replaceable part of a fuse with notched fuse elements in quartz sand. Class gG protects cables against overload and short circuit. NH links with blade contacts are common in continental Europe, BS~88 links with bolted tags in Great Britain.
\textbf{Link box, open point}: an underground box in which LV cables meet. A removed link forms a normally open point, which keeps feeders radial.
\textbf{PME}: protective multiple earthing, the common British TN-C-S arrangement, in which the network's combined neutral and protective conductor (PEN) earths the installation.
\textbf{Secondary substation}: medium-voltage/low-voltage (MV/LV) transformer station (e.g., 250--630\,kVA in Europe), which converts 10--20\,kV (in Great Britain mostly 11\,kV, in some areas 6.6\,kV) to low voltage (three-phase 400\,V in most places including Europe, in North America 120\,V single phase or 2$\times$120\,V = 240\,V split phase, in some major cities also 120\,V\,/\,208\,V, industrially 277\,V\,/\,480\,V).
\textbf{Tap changer}: a switch between several available transformer turns ratios to raise or lower the output voltage; whereas almost all high-voltage transformers allow changing the transformer ratio for voltage and load control in the grid, most MV/LV transformers have only an off-load setting, which is adjusted once at installation.
\textbf{Impedance $Z=R+jX$}: the opposition of a cable or transformer to current. The resistive part $R$ dissipates energy, the reactive part $X$ stores it in magnetic fields. The ratio $R/X$ determines whether active or reactive power drives voltage changes.
\textbf{Short-circuit ratio (SCR)}: available fault current at a connection point divided by the rating of the device connected there; a low SCR means a \textit{weak grid}, whose voltage readily drops or increases when the current changes.
\textbf{Coincidence (diversity) factor}: the ratio of the actual peak of a group of customers to the sum of their individual peaks.
\textbf{Hosting capacity}: how much generation or load a grid can accept before a limit (voltage, current, power quality) is violated~\cite{BollenHassan2011}.
\textbf{Grid-following / grid-forming}: a grid-following inverter measures the grid voltage and injects a current synchronised to it. A grid-forming one behaves like a voltage source and helps define the voltage itself.
\textbf{p.u.\ (per unit)}: a quantity expressed as a multiple of its rated value.
\textbf{Reverse power flow}: power flowing from the LV grid back through the secondary substation into the MV grid.
\textbf{Q(V) or volt--var control}: an inverter function that absorbs or supplies reactive power as a function of the local voltage.
\textbf{Net metering}: billing that offsets exported against imported energy over a month or a year, so that a kilowatt-hour fed into the grid is worth as much as one drawn from it. Under net billing, exported energy is credited at a lower rate, which favours self-consumption and storage.
\textbf{Dynamic tariff}: a retail electricity price that follows the wholesale spot price, typically in hourly or quarter-hourly steps. Its network component is fixed or follows static time bands. The wholesale price applies to a large price zone, so that local grid conditions or congestion are not priced in.
\end{sidebar}
\end{mysidebarfloat}

First, higher-power generation is connected on all levels of the grid all the way to low voltage, where it was never considered. Rooftop PV systems feed into the distribution grid. If there are high-power loads nearby, e.g., a car charger of a neighbour, they absorb it, but the current bypasses fuses and measurement at the substation and still loads the now unprotected cable. If it is around midday during the work week, the demand is likely low and power then flows upstream through the transformer to the next voltage level. In both cases, the voltage typically rises due to the current flow against the intended direction, and protection misses its job.

Second, households reach power levels for both sources and sinks that no household had before: a vehicle charger of 11\,kW or 22\,kW, a heat pump with electrical backup heater in the kilowatt range, a PV system of 10\,kW, a home battery. The sum of these ratings in one street can exceed the rating of the transformer multiple times over. The grid remains within its limits only as long as the devices do not operate simultaneously, but the grid operator has no influence, and does not even know.

Third, storage and flexible loads are increasingly operated according to price signals, which tend to synchronise them. Dynamic tariffs offered by some suppliers voluntarily in Great Britain and required for sufficiently large utilities in the European Union~\cite[Art. 11]{EU2019directive}\footnote{Some countries require also small suppliers to offer such tariffs already \cite{EnWG41a}.}\footnote{Northern Ireland has not rolled out smart meters yet, which would be a technical requirement. It is not part of the British electricity market but of the Single Electricity Market of the island of Ireland. Directive 2019/944 continues to apply there under the Northern Ireland Protocol, now the Windsor Framework~\cite{DfENI2020directive}.} follow the wholesale or exchange price of a large-area bidding zone as large as a country. Great Britain just decided in 2025 to keep a single price,  which however does not contain any information about problems of the local feeder.

Fourth, almost every new source and load is connected through power electronics. Power electronics are fast on the microsecond scale, use active feedback regulation, and have practically no overload capability. The grid, in contrast, is slow and consists of transformers, cables, tap changers, as well as fuses, which operate on the order of seconds for large fault currents and even need minutes or hours for moderate but still damaging overload.

Artificial intelligence (AI) may be the latest addition. It is driven by companies rather than households, but in many European countries, mixed zoning places businesses and homes on the same feeders. These smaller AI systems still reach 10\,kW to even 100\,kW for a single rack to date, which furthermore ramps its power from stand-by power to full load in milliseconds when an AI request arrives \cite{10938551, Elsayed2026training}. The trend of companies to run their own AI infrastructure on their premises for sensitive information promises major stress on distribution grids in the near future. 

The background is the ongoing second wave of electrification. The first wave, from the late nineteenth century onwards, built the grid within a few decades and supplied lighting, motors, and appliances to almost any place on several continents. However, it still left heating, mobility, and transport largely to fossil fuels. Electricity at present covers about one fifth of final energy use in the European Union (EU). The European Commission has set a reference value of 32\,\% for 2030 and an indicative target of 46\,\% for 2040~\cite{EC2026electrification}. In residential areas, the additional demand comes mainly from heat pumps and EVs connected at the lowest voltage level. The EU counts about 30~million heat pumps and about eight million battery-electric cars and aims to install about four million heat pumps every year by 2030~\cite{EC2026electrification}. At the same time, about 70\,\% of renewable capacity in Europe may feed into the primary and secondary distribution grids rather than the transmission system \cite{EUDSO2025}. About 40\,\% of European distribution grids are more than four decades old. The EU expects necessary investments of EUR~584~billion in the electricity grids this decade, while the industry estimates EUR~375--425~billion for distribution grids alone~\cite{EC2023gridplan}.
Great Britain follows the same trend. Electricity covered 18.6\,\% of the final energy use of the United Kingdom in 2025~\cite{DESNZ2026brief}. The government aims at more than 450,000 heat pump installations per year in the United Kingdom by 2030~\cite{DESNZ2026warmhomes}. By the end of 2025, more than two million zero emission vehicles were licensed in the United Kingdom~\cite{SMMT2026}. Ofgem, the regulator for Great Britain, in turn allowed £22.2~billion of investment in the British distribution networks for 2023 to 2028~\cite{Ofgem2022ED2}.

Devices and grid also change at very different rates according to different innovation cycles. Loads and generation are now largely power-electronic and follow the tech industry's extremely fast pace. The rating of the on-board chargers of EVs, for example, has roughly tripled within a decade (\cref{sec:change}) \cite{Rivera2021ev}. Grid equipment and new grid technology however are planned for decades. German network regulation depreciates LV cables over 40--45 years and distribution transformers over 30--35 years~\cite{StromNEV}. Many assets remain in service notably longer. There are two reasons for this slow pace. The first is deliberate conservatism of grid operators and risk aversion: a supply that must work for decades with very few interruptions cannot adopt new technology at the pace of consumer electronics, but it also cannot keep up with changing conditions when the loads do so. The second is cost. A charger or a heat pump costs a few thousand euros, whereas the grid work needed to accommodate them can be one or two orders of magnitude higher.  A single household can therefore cause grid costs far above the cost of its own devices.

In European planning literature, planning values for an LV cable route are 90--150\,kEUR per kilometre for civil works alone and can exceed EUR~1~million per kilometre in some urban areas, compared with about 24\,kEUR per kilometre for the cable itself and about 40\,kEUR for a compact secondary substation without the transformer~\cite{Sillaber2016}. A large share is absorbed already for opening and resealing the street. For California's three large investor-owned utilities, the state's consumer advocate estimated the distribution upgrades needed for electrification, mainly for EV charging, at about USD~26~billion until 2035. Shifting charging away from the peak would avoid a substantial part of this cost~\cite{CalPA2023electrification}. The LV grids in service today were largely financed by earlier generations. Rebuilding the electricity infrastructure at the pace at which the connected devices change would be neither affordable nor desirable as it might affect reliability.
These different innovation speeds leave the grid far behind. The two sides do not meet on a level playing field.

Much of the technical debate about the stability of converter-dominated power systems has concerned frequency and inertia, i.e., maintaining a common 50\,Hz or 60\,Hz rhythm when large rotating generators are replaced by inverters~\cite{Milano2018foundations,Hatziargyriou2021definition}. Frequency, however, is largely a system-wide quantity. The local problems concern current and particularly voltage. A street can suffer from over-voltage, an overloaded cable, often at joints, or failures that no fuse covers, while the frequency of the interconnected system is perfectly stable. This article argues that these local limits, rather than system-wide frequency, are becoming the less-recognised but binding constraint for further electrification.

We group these four changes into three developments: \emph{electrification}, \emph{distributed generation and storage in the last mile}, and \emph{power-electronification}, i.e., that practically every recent device, source and load, uses an electronic converter.
We trace each limit of the last mile of the grid back to the now violated design assumption and to the reason that causes it, quantify the limits, and discuss the regulatory measures tested in various countries.

\Cref{sec:legacy} summarises the design principles of legacy secondary distribution. \Cref{sec:change} describes the changes caused by the ongoing developments. \Cref{sec:village} quantifies the consequences in an example. \Cref{sec:breaks} analyses voltage and thermal limits, and \cref{sec:converters} converter interaction, power quality, and protection. \Cref{sec:regulation} reviews the regulatory responses and \cref{sec:toolbox} the technical remedies. \Cref{sec:outlook} lists open questions.

\section{Design Principles of Legacy Low-Voltage Networks}\label{sec:legacy}

In contrast to public perception, distribution grids form by far the largest part of the electrical power system.  
In Great Britain, 14 licensed distribution network operators operate the distribution networks as regional monopolies~\cite{Ofgem2024dso}. Since Iberdrola, the owner of SP Energy Networks, acquired Electricity North West in 2024, they belong to five corporate groups~\cite{Iberdrola2024enw}. The low-voltage and 6.6\,kV to 20\,kV lines of the United Kingdom alone extend over about 700,000\,km~\cite{BEIS2022ENSF}. In Germany, the transmission grid accounts for only 2\,\% of the total circuit length. The distribution grids on the other side are operated by almost 900 DSOs, each with a local monopoly~\cite{Synwoldt2021}.

The United Kingdom comprises two separate electricity systems. Great Britain, i.e., England, Scotland, and Wales, forms one synchronous system and one wholesale market. It is regulated by Ofgem and operated by the National Energy System Operator (NESO). The Electricity Safety, Quality and Continuity Regulations set its standards of supply~\cite{ESQCR2002}. The regulation of electricity is reserved to the UK Government, whereas Scotland and Wales decide on planning and on heat in buildings themselves. Northern Ireland belongs to the synchronous system of the island of Ireland and, since 2007, to its Single Electricity Market. There, the Utility Regulator oversees the sector, and SONI operates the transmission system. NIE Networks owns the transmission network and holds the only distribution licence~\cite{UR2026electricity}. Separate safety regulations prescribe the same voltage band of 230\,V with $+10\,\%$ and $-6\,\%$~\cite{ESQCRNI2012}. For small generators, NIE Networks applies Northern Irish versions of the British connection rules (G98/NI and G99/NI)~\cite{UR2026G98NI}. Most British rules in this article therefore apply to Great Britain only, whereas many statistics cover the whole United Kingdom.

The design of low-voltage networks rests on a small number of assumptions that were reasonable for passive consumers.

\subsection{Radial supply and fault-current-based protection}

In the conventional arrangement, all power exclusively entered a low-voltage feeder through the secondary substation and flowed preferably radially to the consumers. Generation was not foreseen. The corresponding absence of reverse flow is what allowed straight-forward voltage setting, dimensioning, and protection. Every cable section, joint, and service connection was protected by the next fuse upstream.
Additional power injection did not exist so that the fuse could control all downstream power at this choke point.
Selective and fast operation of these thermal fuses requires a fault current far above their rated current. For a fault at distance $\ell$ from the transformer, the prospective fault current is approximately
\begin{equation}
  I_\mathrm{k} \approx \frac{c\,V_\mathrm{n}}{\sqrt{3}\,\left|Z_\mathrm{MV}+Z_\mathrm{T}+Z'\ell\right|},
  \label{eq:ik}
\end{equation}
with the voltage factor $c\approx 1$, the source impedance of the medium-voltage network $Z_\mathrm{MV}$, the transformer impedance $Z_\mathrm{T}$, and the per-length cable impedance $Z'$.
Thus, in contrast to initial intuition, a large short-circuit current is good.

Distribution transformers up to 630\,kVA typically have a short-circuit impedance $u_\mathrm{kr}$ of 4\,\% (short-circuit current of 25 times the rated current), larger units higher~\cite{IEC60076-5}.
Further downstream, the cable impedance reduces the short-circuit current, but in a correctly planned network the minimum fault current at the end of each protected section still lets the upstream fuse reliably melt within the required disconnection time. Protection planning therefore sets an upper limit on the loop impedance as a large fault current is a mandatory design objective.

\subsection{Allocation of the voltage band}

In Europe, 95\,\% of the ten-minute mean values of the supply voltage within one week must lie within $\pm10\,\%$ of 230\,V~\cite{EN50160}. In Great Britain, the statutory limits are 10\,\% above and 6\,\% below 230\,V~\cite{ESQCR2002}, which leaves less room for a voltage drop. With previous unidirectional flow conditions, the voltage decreased monotonically along a feeder. The operator could therefore set the transformer output closer to the upper end of the band, so that most of the permitted range between the upper and the lower limit remained available for the voltage drop in the medium- and low-voltage networks.

When generation is connected, German planning practice allows a voltage rise of about 2\,\% caused by generation in the MV network and 3\,\% in the LV network~\cite{VDE4110,VDE4105}. Great Britain has no comparable national allocation. Its network operators assess generation against the statutory limits of $+10\,\%$ and $-6\,\%$~\cite{ESQCR2002}. The asymmetry is built into the equipment instead. British distribution transformers are specified for 11\,kV/433\,V, i.e., 250\,V phase-to-neutral or 8.7\,\% above the nominal 230\,V, to compensate for the voltage drop along the feeders at full load. Near the transformer, only a few volts therefore remain below the upper limit of 253\,V. The average supply voltage of about 243\,V already lies 5.7\,\% above the nominal value~\cite{IET2026voltage}.

Most medium-/low-voltage (MV/LV) transformers have at best an off-load tap changer, which is set once during commissioning. So far, tap changers that can be set during operation are common only on high-voltage/medium-voltage (HV/MV) transformers. Their automatic voltage control uses mechanical switches and typically acts with an initial delay of 10--120\,s and an inter-tap delay of 5--60\,s. They are often equipped with line-drop compensation, which estimates the voltage at a remote point of the network from the transformer current for an assumed feeder impedance~\cite{Sarimuthu2016review}. However, also line-drop compensation either presupposes that current flows towards the load or can only take the current measured at the substation. This current previously was a sum of positive values (loads) only but now includes positive (loads) and negative (generation) currents. It therefore not only contains no information on how load and generation are distributed along the feeder but can also reflect just a fraction of the currents in the feeder downstream if large loads and sources are active simultaneously. Distributed generation can lead to current that is consumed by a neighbour, bypasses measurement but still changes the voltage and loads the cable. Thus, the controller misestimates the voltage drop so that additional measurements or modified relay schemes are required~\cite{Sarimuthu2016review}.

\subsection{Cables and overhead lines}

Dependent on the location, low-voltage networks consist of underground cables and overhead lines. Their impedances substantially differ in a way that matters for voltage control (\cref{fig:hosting}). The conductors of a cable are closely packaged together, which leads to a small inductance as the area in between determines the generated magnetic flux. A PVC-insulated four-core cable with 150\,mm$^2$ aluminium conductors (type designation NAYY\,4$\times$150) has $R'\approx 0.21\,\Omega$/km and $X'\approx 0.08\,\Omega$/km, i.e., $R/X\approx 2.6$. Cables of smaller cross section are even more resistive~\cite{Sillaber2016,Kerber2011aufnahme}. The conductors of bare overhead lines in contrast are spaced further apart, which raises the reactance to about $0.3\,\Omega$/km and yields $R/X$ ratios of about 1 for 95\,mm$^2$ and 2 for 50\,mm$^2$ aluminium conductors. Insulated aerial bundled cables, which have replaced bare conductors in many rural networks, twist the conductors closely together. Their reactance is therefore similar to that of underground cables, and with their smaller cross section their $R/X$ ratio is higher than that of a 150\,mm$^2$ cable~\cite{Kerber2011aufnahme,Thurner2018pandapower} (\cref{tab:lines}). The MV/LV transformer, in contrast, is mainly inductive: a 400\,kVA unit with $u_\mathrm{kr}=4\,\%$ has an impedance of about $0.016\,\Omega$ referred to 400\,V, of which about $0.0044\,\Omega$ is resistance.

The share of overhead lines differs widely between countries. In the United Kingdom, about 83\,\% of the 376,000\,km of low-voltage lines are underground, but only 48\,\% of the 323,000\,km of 6.6--20\,kV lines~\cite{BEIS2022ENSF}. The remaining low-voltage  overhead lines on wooden poles are primarily in rural areas. Around the year 2000, about 70\,\% of the German low-voltage network was underground, compared with only 29\,\% in France~\cite{Reporterre2023enfouir}. The French DSO Enedis now lays all new low-voltage lines underground. About half of its 1.4~million kilometres of low- and medium-voltage lines are underground. Its remaining bare-wire low-voltage lines are to be removed by 2035~\cite{Reporterre2023enfouir}. In Germany, too, overhead low-voltage lines and roof-mounted service connections are now found mainly in rural areas.

\subsection{Load diversity}

\begin{figure*}[!t]\centering
\begin{subfigure}{\textwidth}\centering
\includegraphics[width=\textwidth]{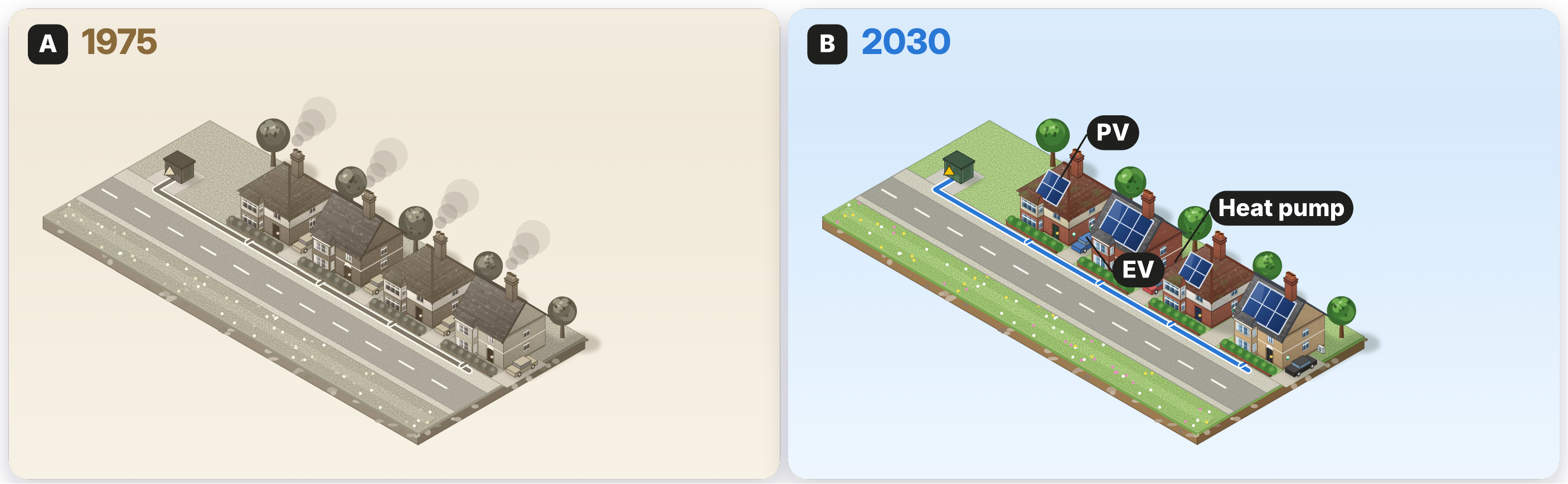}%
\end{subfigure}\\[2pt]
\begin{subfigure}[b]{0.49\textwidth}\centering
\begin{tikzpicture}[x=0.215cm, y=1cm, font=\scriptsize]
  \foreach \v in {-10,-5,0,5,10,15,20,25} {\draw[gray!25] (\v,-0.35) -- (\v,2.05); \node[below, gray] at (\v,-0.35) {\v};}
  \draw[gray!70, thick] (0,-0.35) -- (0,2.05);
  \node[below=9pt] at (7.5,-0.35) {kW \quad (injection $\leftarrow$ \;$|$\; $\rightarrow$ demand)};
  \node[anchor=east, font=\footnotesize\bfseries, text=cBrown] at (-10.5,1.45) {1975};
  \fill[cBrown!55, rounded corners=1pt] (0,1.2) rectangle (2.9,1.7);
  \fill[cBrown!35, rounded corners=1pt] (3,1.2) rectangle (9.9,1.7) node[midway, text=black] {cooker};
  \node[anchor=west, font=\footnotesize\bfseries] at (10.2,1.45) {10 kW};
  \node[anchor=east, font=\footnotesize\bfseries, text=cF1] at (-10.5,0.45) {2030};
  \fill[cF2, rounded corners=1pt] (-10,0.2) rectangle (-0.1,0.7) node[midway, text=white] {PV 10 kWp};
  \fill[cF1!35, rounded corners=1pt] (0,0.2) rectangle (2.9,0.7);
  \fill[cF1!60, rounded corners=1pt] (3,0.2) rectangle (9.9,0.7) node[midway, text=white] {hob};
  \fill[cF1, rounded corners=1pt] (10,0.2) rectangle (12.9,0.7) node[midway, text=white] {HP};
  \fill[cF1!60!black, rounded corners=1pt] (13,0.2) rectangle (23.9,0.7) node[midway, text=white] {wallbox};
  \node[anchor=west, font=\footnotesize\bfseries] at (24.2,0.45) {24 kW};
\end{tikzpicture}
\caption*{(c) Rated power per house}
\end{subfigure}\hfill
\begin{subfigure}[b]{0.49\textwidth}\centering
\begin{tikzpicture}
\begin{semilogxaxis}[
  width=\linewidth, height=4.6cm, xmin=1, xmax=200, ymin=0, ymax=1.05,
  xtick={1,2,5,10,20,50,100,200}, xticklabels={1,2,5,10,20,50,100,200},
  xlabel={Houses on one transformer, $n$}, ylabel={Coincidence factor $g(n)$},
  grid=major, grid style={gray!20}, tick label style={font=\scriptsize}, label style={font=\footnotesize},
  legend style={font=\scriptsize, draw=none, fill=white, fill opacity=0.85, text opacity=1, at={(0.98,0.42)}, anchor=east}, legend cell align=left]
\addplot[cF1, very thick, domain=1:200, samples=120] {0.95+0.05*x^(-0.75)};
\addlegendentry{EVs on one price signal}
\addplot[cF2, very thick, domain=1:200, samples=120] {0.9+0.1*x^(-0.75)};
\addlegendentry{Heat pumps, design temperature}
\addplot[cBrown, very thick, domain=1:200, samples=120] {0.125+0.875*x^(-0.75)};
\addlegendentry{Households without electric heating}
\end{semilogxaxis}
\end{tikzpicture}
\caption*{(d) Coincidence factor, \cref{eq:coincidence}}
\end{subfigure}
\caption{Growth of connected power and loss of diversity. (a,b)~The same street in 1975 and 2030: the building stock changes little, whereas heating, cooking, mobility, and generation are increasingly supplied through the service connection. (c)~Rated power of the main appliances of a German detached house. The light segment denotes lighting and appliances (3\,kW) in both cases The 2030 house can additionally export 10\,kW. (d)~Coincidence factor according to \cref{eq:coincidence}. For heat pumps at the design temperature, measured fleet coincidence factors are about 0.8--1.1 relative to rated electrical power~\cite{IEE2026heatpump}. The curve uses $g_\infty=0.9$. The curve for EVs responding to one price signal is illustrative. Without such a signal, at most 22--50\,\% of the charging points of small groups were in use simultaneously in field trials~\cite{NetzeBW2021carre,NetzeBW2022wangen}.}
\label{fig:legacy}
\end{figure*}

In Great Britain, most houses have a single-phase cut-out of 60--100\,A~\cite{GTC2023service}. About 14\,\% of British homes, between 3.1 and 4.7 million, share a service cable with neighbours (looped service)~\cite{DESNZ2026unlooping}. The shared cable limits the combined demand of these homes. A heat pump or a charging point therefore often requires unlooping first. Unlooping usually involves groundworks and the consent of the neighbours. It takes three to twelve weeks without complications and considerably longer in case of disputes. The cost of about £2,000 per property is not charged to the customer but socialised through network charges~\cite{DESNZ2026unlooping}. In Germany, each house is protected by a three-phase service fuse of typically 35--63\,A per phase, rarely only legacy 16\,A. The sum of all connected service fuses substantially exceeds the line's ampacity, which previously was protected by the feeder fuse against very large fault currents. Feeders and transformers instead are dimensioned for the expected coincident peak demand. The coincidence factor $g(n)$, the ratio of the coincident peak of $n$ customers to the sum of their individual peaks, approximately follows
\begin{equation}
  g(n) = g_\infty + (1-g_\infty)\,n^{-3/4},
  \label{eq:coincidence}
\end{equation}
where $g_\infty$ is the limit for large groups. German and Austrian planning guidelines use $g_\infty$ between about $1/8$ and $1/4$ for households without electric heating, with exponents between 0.5 and 1 instead of $3/4$~\cite{Sillaber2016}. With $g_\infty=1/8$, one hundred houses with an individual peak demand of 10\,kW have a coincident peak of only about 150\,kW (\cref{fig:legacy}(d)). Thus, one 400\,kVA transformer can supply well over a hundred households, whereas the sum of a hundred German three-phase 63\,A service fuses would add up to 4.4\,MVA. British planners express the same effect as an after-diversity maximum demand (ADMD), the peak demand of a large group of customers divided by their number. No protection device, and in most networks not even measurement, monitors whether the assumption of diversity, on which this over-booking rests, still holds.

The number of customers per transformer therefore determines how much a planner can rely on diversity. With $g_\infty=1/8$, \cref{eq:coincidence} yields $g\approx0.15$ for a hundred houses on a European transformer but $g\approx0.39$ for five houses on a small North American pole-mounted transformer. North American transformers are therefore dimensioned much closer to the sum of the individual peaks, whereas European LV networks rely heavily on diversity.

Measurement data from more than a thousand German households already indicated in 2012 that the real coincidence factors lie clearly above the classical planning curve \cite{Stetz2012smartmeter}.
Instead, values of $g_\infty$ were between 0.15 and 0.30.

\subsection{Voltage-dependent loads}

Resistive heaters, incandescent lamps, and directly grid-tied motors draw less power at lower voltage. A resistive load at 95\,\% voltage, i.e., --5\,\%, draws about 90\,\% of its rated power. Such loads where the current is following the voltage almost ohmically dampen voltage disturbances. North American utilities have previously exploited this property through conservation voltage reduction (CVR) to deliberately operate feeders in the lower part of the voltage band. A national assessment estimated an energy reduction of about 3\,\% for full deployment~\cite{PNNL2010cvr}. In Great Britain, Electricity North West lowered the voltage at 60 primary substations for one year from April 2014 (project CLASS). Each percent of voltage reduction lowered the active power by about 1.3\,\% on average. Reductions of 3\,\% and 5\,\% at peak time had no noticeable impact on customers~\cite{ENWL2015class}. A recent simulation study found that CVR remained effective even at high PV and EV penetration~\cite{Zheng2026cvr}. Power-electronic loads that regulate their power independently of the supply voltage do not provide this damping: they draw constant power and, at low voltage, run into their current limit. Measurements indicated that modern residential appliances largely behave even worse, as near-constant-power loads~\cite{Bokhari2014experimental}. Despite rapid changes of appliances, load models used in planning and stability analyses have changed little for decades \cite{Arif2018load}.

\subsection{Regional network architectures}

\begin{figure*}[!t]\centering
\includegraphics[width=\textwidth]{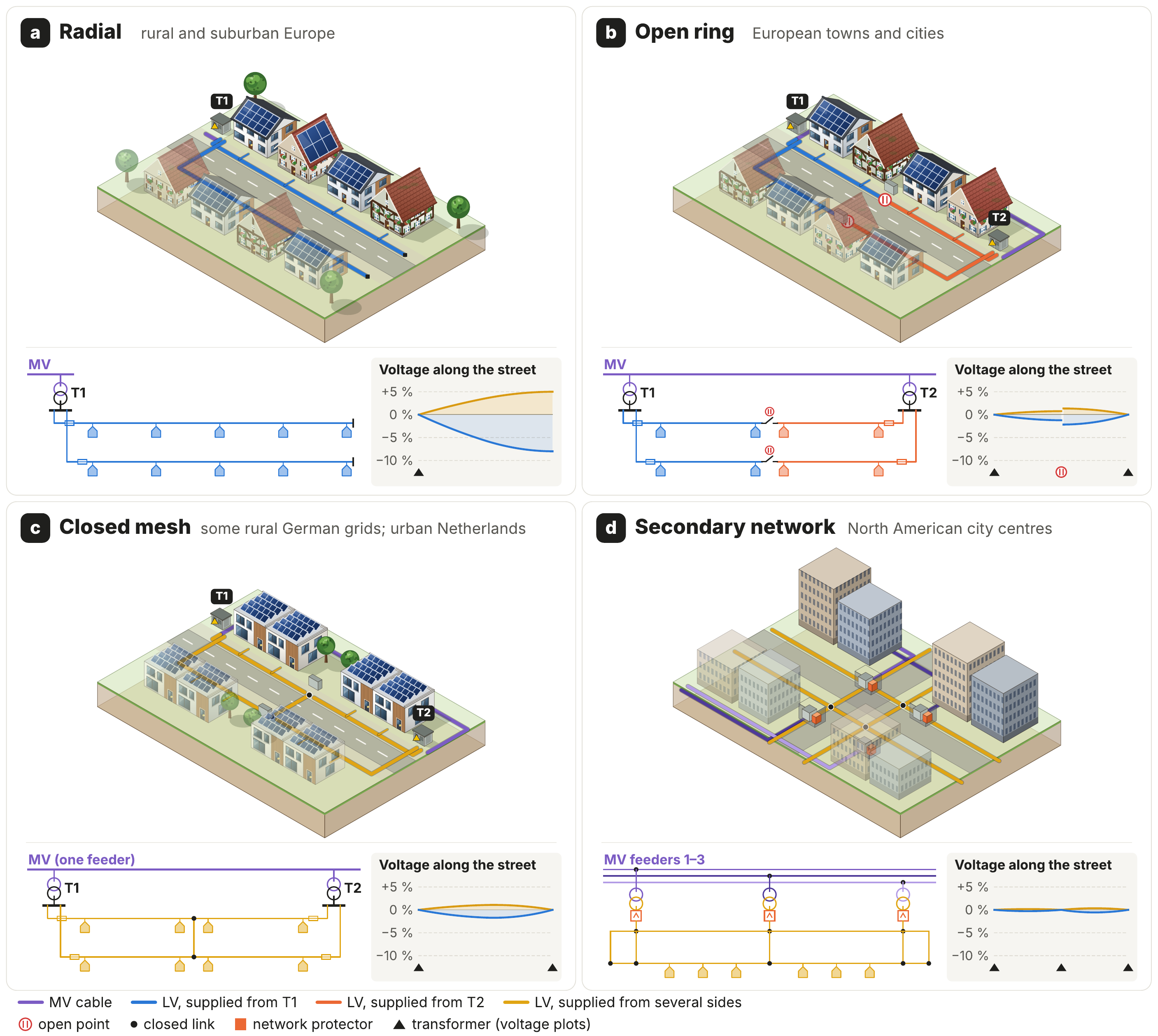}
\caption{Illustration of LV network topologies. The bottom right of each panel represents the voltage along the street in the evening with load (blue) and around noon with solar power (orange) for the same load/generation levels in all panels. Both are twice as high in the right half of the street, computed for a uniform resistive cable and scaled so that the radial case reaches $-8\,\%$. (a)~Radial: one transformer, the voltage falls in the evening and rises around noon towards the feeder ends. (b)~Open ring: cables from two transformers meet in cabinets as so-called open points, which divide the network into radial sections, the common urban configuration in Europe including Great Britain. (c)~Closed mesh supplied from one MV feeder, used by some rural German DSOs and in more than half of Stedin's LV networks: the closed links share the load between the transformers and flatten the voltage profile, but raise the fault current and complicate protection. (d)~Secondary network, used in the central business districts of some large North American cities such as New York, Chicago, and San Francisco (whereas almost 94\,\% of North American distribution systems are radial~\cite{NREL2009network}): transformers supplied from several MV feeders operate in parallel on a meshed LV grid through network protectors, which open on reverse power flow.}
\label{fig:topologies}
\end{figure*}

Low-voltage networks differ considerably between regions (\cref{fig:topologies}). In continental Europe, a 400\,kVA transformer typically supplies 100--200 customers through several feeders of up to about 1\,km.
In North America, larger cities have extended low-voltage networks, and so do strip malls and denser settlements. In large parts of the continent, however, including many urban and suburban areas, medium voltage is brought close to the home.
For the latter, medium-voltage lines run along the street, from where small pole- or pad-mounted transformers supply a few houses at 120\,V and/or split-phase 240\,V. Since the relative voltage drop for a given power and conductor scales with $1/V^2$, a 120\,V circuit experiences $(230\,V/120\,V)^2\approx 3.7$ times the relative voltage drop of a 230\,V circuit for comparable load. North American LV circuits are therefore typically kept shorter so that voltage problems occur predominantly on the medium-voltage feeders.

 These small transformers are dimensioned for residential air conditioning, which runs almost simultaneously on hot afternoons. Utilities accept loading above their rating for a few hours on such days and rely on the thermal time constant~\cite{IEEEC5791}. This peak, moreover, coincides with the output of rooftop PV, whereas heat pumps in Europe peak on winter evenings.

Most European urban LV networks are physically meshed but operated as open rings with normally-open points, which can be closed for maintenance or topology reconfiguration: cables from adjacent substations meet in cable distribution cabinets, where they are left disconnected so that each customer is supplied from one side. In a survey of 14 German DSOs from 2020, the median share of LV networks operated as closed meshes was about 1\,\% \cite{Weisenstein2021meshing}. Some, mainly rural, operators closed such open points around 2009--2013 as an inexpensive way to increase power capacity and voltage stability when they accommodate new generation. The respondents named mainly technical obstacles to closed operation: more complex protection, missing detection of topology faults, difficult fault location, higher short-circuit power, and operating costs. Six of the 14 responding grid operators would consider closed meshes as a standard topology, most of them only for urban secondary distribution, if an autonomously run and cost-efficient system could eliminate these obstacles~\cite{Weisenstein2021meshing}.

The Dutch DSO Stedin operates in contrast more than half of its LV networks as closed meshes but plans to operate all of them radially by 2040. Its main reasons are that meshing complicates protection coordination (through which fuses current could flow to a fault), increases total short-circuit currents, and conflicts with stricter requirements for protection against electric shock~\cite{Otter2026demeshing}.

Closing open points is easiest between feeders from the same transformer, as they do not introduce systematic no-load voltage differences, which can drive circulating currents, i.e., current that flows from one transformer with the slightly higher voltage into another one and back through the medium-voltage side. Connecting feeders of different transformers further requires a review of the upstream medium-voltage network and of the protection \cite{ENWL2018interconnected}.

The secondary, three-phase low-voltage networks of large North American cities (120\,V\,/\,208\,V) such as New York, Chicago, and San Francisco are the most strongly meshed LV systems. Each transformer connects through a network protector, a circuit breaker with a relay that opens on reverse power flow back into the MV feeder and therefore also separates faults on the MV side. The historically grown structures with high supply  reliability face the problem that PV export into the mesh can cause unintended tripping of the protection (Box~2).

A different constraint results from contractual limits. Most Italian households have a contracted power of only about 3\,kW, single-phase, which the meter enforces with a small tolerance (e.g., 10\,\%). The limit is in many cases primarily a contractual one and only secondarily a capacity limit. Still, Italian distribution planners historically assumed less power per household, which is largely incompatible with future demand. In an experiment for home charging, which the regulator has extended until mid-2027, participants may draw about 6\,kW at night and on holidays without paying for a higher contracted power~\cite{ARERA2020ev,ARERA2025ev}. Networks with such narrow margins leave little reserve for new high-power loads and sources and would require massive reinforcement to accommodate them.

\section{Electrification, Distributed Generation, and Power-Electronification}\label{sec:change}

\subsection{Connected power per household}

\Cref{fig:legacy}(c) compares the maximum power of a detached family home in 1975 and 2030. At present, solar generation, vehicle chargers, heat pumps with electric backup heaters, and recent induction hobs each operate close to or around 10\,kW. These levels will likely grow further. The rating of on-board chargers for instance has increased from 3.6\,kW single-phase via 7.2\,kW to 11\,kW three-phase, and 22\,kW is expected for the next generation~\cite{Rivera2021ev}. In Great Britain, most homes have a single-phase supply with a 60\,A, 80\,A, or 100\,A cut-out (13.8--23\,kVA). A standard home charging point of 7.2\,kW (32\,A) can run from it, whereas larger chargers may require a three-phase supply~\cite{GTC2023service}.
Most heat pumps draw less power than chargers, but they operate for long periods on cold days and are a new kind of load for European LV networks, which unlike networks in regions with widespread air conditioning were not dimensioned for this load.

The new loads are also less diverse, i.e., do not average out well over time. Heat pumps operate simultaneously in cold weather. A recent study measured coincidence factors of about 1.1 for air-source and 0.8 for ground-source heat pump fleets relative to the rated electrical power at the manufacturer test points A-7/W55 and B0/W55, which suggests that the devices exceed the power at the test points and offer practically no diversity at all \cite{IEE2026heatpump}. An analysis of uncoordinated home charging reported that aggregate demand can even overload local grids already at lower EV market shares as EV ownership clusters in certain neighbourhoods~\cite{Muratori2018impact}.

 With $g_\infty\approx1$, \cref{eq:coincidence} yields $g\approx1$ independent of the number of customers. For a hundred houses, the coincidence factor thus rises from about 0.15 to 1, i.e., almost sevenfold, but for five houses on a North American transformer only from 0.39 to 1. The networks that relied most on diversity therefore lose most. North America sees the same effect where heating is electrified. Utilities in the Northwest, the upper Midwest, and parts of the Southeast already reach their annual peak in winter~\cite{Walton2021winter}. The New England system operator expects heat pumps to shift the regional peak to winter by the mid-2030s~\cite{ISONE2024celt}.

Field tests of the German DSO Netze BW found that up to 50\,\% of EVs in an area charged at a time \cite{NetzeBW2021carre,NetzeBW2022wangen}. Active load management in these tests extended the average charging duration by about 30~minutes but was accepted by the participants~\cite{NetzeBW2022wangen}.

\subsection{Generation in the last mile}\label{sec:generation}

PV is one of the first power technologies that gained traction as a grass-roots project,\footnote{Wind power in Denmark may precede it. From the late 1970s, private owners and cooperatives erected small turbines. By the end of 1986, about 1,200 grid-connected turbines with a total of 75\,MW were in operation, typically of 55--100\,kW each, with 150--250\,kW units being commissioned. They were usually connected through a dedicated cable to the nearest 10/0.4\,kV secondary substation, avoiding LV lines shared with houses~\cite{Nielsen1987dk}. In 2001, private individuals owned more than half and cooperatives about one fifth of the Danish wind capacity~\cite{Heymann2013wind}.} supported by substantial subsidies. It has been installed foremost by consumers and connected mainly at the lowest voltage levels. Most new renewable capacity in Europe therefore now feeds into distribution grids~\cite{EUDSO2025}. Solar systems on homes peak at midday, when many residents are not there so that a street with a large share of PV exports for several hours on sunny days so that power flows from the LV into the MV grid (\cref{sec:village}).

Rooftop solar installations on family homes typically reach about 10\,kWp.
On days with enough consumption nearby, the power flows unregistered by the grid operator from a local PV setup through the feeder cable to the next load, e.g., a car charger, around the substation sensor and the fuse that was supposed to protect the cable.\footnote{Depending on the country, the meters are operated by the grid operator, the supplier, or a separate metering-point operator. Even where the grid operator receives the data, they are typically billing values that arrive with a delay rather than real-time measurements. In Germany, the grid operator has to actively order more timely voltage and current data from the metering-point operator and pays extra for minute resolution~\cite{MsbG}.
In Great Britain, network operators can access smart meter data through the central communications provider DCC to receive half-hour consumption data with some delay and only aggregated across several customers to protect privacy~\cite{ENWL2024dpp}.}
Plug-in PV systems (\textit{balcony solar power}) do not need permission in Germany up to 800\,VA inverter output and 2\,kW module power~\cite{BNetzA2024balkon,VDE4105}. Their registration is mandatory but not always done, so that they are not necessarily accounted for. Great Britain followed and has permitted plug-in PV devices of up to 800\,W since 27 August 2026. They likewise need to be registered with the network operator under G98~\cite{GOVUK2026plugin}. 
The LV grid was not designed for any generation and certainly not for this level. The voltage band allocated to generation is small (\cref{sec:legacy}), the protection concept as outlined above assumes unidirectional power flow from the higher voltage levels down towards the consumers, and the distribution grid including reverse flows is not closely monitored.

\subsection{Storage and price signals}\label{sec:storage}

Home batteries are commonly presented as the complement of rooftop PV to relieve the grid. Whether they do depends on how they are operated and which objective they pursue. About two million home storage systems may be installed in Germany, but most do not aim at lowest grid stress but in general maximum self-consumption or a cost optimisation scheme independent of the local grid conditions. Thus, they charge from the morning PV production and are full before noon so that the export peak reaches the grid almost unchanged. A forecast-based, grid-supportive charging mode is often available but not activated~\cite{Weniger2025heimspeicher}. Such forecast-based operation promises to relieve the grid at almost the same self-consumption~\cite{Moshovel2015grid}. However, there is admittedly little incentive for an owner to use it. Thus, typical home storage at present rarely helps the local grid.

Time-dependent, dynamic tariffs were meant to solve many such problems through market forces. As introduced above, European Directive 2019/944 requires consumers to receive access to such dynamic pricing, but specifically to reflect the spot market, which may reflect the large-scale energy balance for an entire bidding zone, but does not price in local grid conditions. The bidding zones in Europe are mostly national, but even the smaller ones in Italy are far too large to reflect local distribution grid problems. A dynamic price component that considers the feeder condition is not in place.

Batteries, chargers, and heat pumps that respond to unified large-area pricing therefore respond to the same signal at the same time, whether or not the local cable is already loaded. For heat pump fleets, market-based incentives tend to increase the coincidence (\cref{fig:herding} for illustration), whereas only local pricing components, such as dynamic network charges, previously demonstrated load shifting with grid-relieving effects~\cite{IEE2026heatpump}. The size of the effect is unclear yet. Synchronised demand may also influence the whole-sale price at some point and generate feed-back.

A recently presented model suggested that a battery fleet could raise the coincident peaks of a local grid by 83\,\% for fixed, exogenous price time series, but reduce it by 6\,\% relative to the case without batteries when prices responded to the demand~\cite{Hirth2026price}. Still, concentration of batteries risked local power peaks. Germany implemented legislation for spot-market pricing in its rather large bidding zone it shares with Luxembourg \cite{EnWG41a}. It furthermore also introduced an optional time-dependent component to the grid charges for controllable devices in 2025~\cite{BNetzA2023bk8}. The latter would be an interesting lever, but the current implementation fixes it in advance for an entire grid operator so that unpredicted congestion, e.g., due to regional shadowing of PV systems, could not be compensated and the resolution would furthermore not catch individual feeders. On the other hand, a grid operator should potentially not be incentivised to pass on all cost of congestion and a historically weak feeder to the connected parties for social reasons.

Importantly, battery inverters at present are grid-following converters just like solar inverters. Although the cells would allow overload, the power electronics furthermore do not offer short-circuit reserve beyond their rated current in case of a fault. In addition, they follow the same disconnection settings. Unless connection rules require otherwise, a large fleet of home batteries therefore neither reduces the grid impedance nor supports the voltage effectively.

\subsection{Properties of converter-interfaced devices}

Until recently, most loads were slowly responding, resistive, inductive, or electromechanical. All generation sourced from large synchronous generators connected to upstream parts of the grid. Almost all new devices, including PV and battery inverters, EV chargers, high-power information technology, drivers for modern optoelectronic lighting, and the power supplies of electronic equipment, are connected through power-electronic converters. Four properties of these converters are relevant for the network~\cite{Blaabjerg2006overview}.

\emph{Constant-power behaviour.} A converter that regulates its output power draws a current inversely proportional to its input voltage. Its incremental input resistance
\begin{equation}
  r = \frac{\mathrm{d}V}{\mathrm{d}I} = -\frac{V^2}{P}
  \label{eq:negres}
\end{equation}
is negative. A drop of the voltage increases the current, which pulls the voltage down further, which results in a positive feedback. This property was first analysed for direct-current (DC) supply systems, where it can destabilise the input filters of converters~\cite{Middlebrook1976input,Kacetl2023modular}. For a PV inverter that feeds a constant power, the sign of the effect is reversed, but only until the inverter reaches its current limit.

\emph{Fast closed-loop control.} Converters can change their power within milliseconds. Their current controllers can respond with kilohertz dynamics. Furthermore, their synchronisation relies on phase-locked loops designed for a stiff grid voltage~\cite{Blaabjerg2006overview}. If the grid impedance is larger than assumed in the design, these control loops can interact with each other as the current draw of one converter influences the grid voltage for the other, and with the network as every current change for one device leads to a measurable voltage drop for the others. These phenomena are part of converter-driven stability~\cite{Hatziargyriou2021definition}.

Voltage-support functions add further feedback loops. For an inverter with local Q(V) and P(V) characteristics, i.e., reactive and active power as functions of the voltage, the stability of the operating point depends on the bandwidth of the voltage measurement filter, the droop gains, the reactive-power limit, and the $R/X$ ratio of the line~\cite{Gui2024voltage}. With many such inverters on one feeder, their responses are coupled through the common feeder impedance. If one converter increases its current, the voltage at its neighbours falls, and constant-power converters respond by increasing their own current to maintain constant voltage times current. Many converters, each with low-order regulator planned and tested as stable systems on a stiff source, thus form a coupled system of high order that nobody designed through the shared impedance.

\emph{Limited overcurrent capability.} Transformers and rotating machines have large thermal time constants and can carry several times their rated current for seconds. Power semiconductors heat up within microseconds to milliseconds. Inverters therefore limit their output current during faults. After a sub-cycle transient, grid-following inverters typically supply about 1.1--1.5 times their rated current~\cite{Tuladhar2019impact}. Since 2016, the short-circuit calculation standard IEC~60909-0 of the International Electrotechnical Commission (IEC) accordingly models full converters as current sources. Their contribution is specified by the manufacturer and is of the order of the rated current~\cite{Balzer2024kurzschluss}. Additional inverters add rated power to a network, but they add little to the available fault current.

\emph{No grid support by default.} Interconnection rules were written for a small share of distributed generation. The 2003 version of IEEE~1547 did not permit distributed resources to actively regulate the voltage at the point of common coupling. Interconnection rules in the USA, Great Britain, Australia, and Germany required disconnection within 2~s, or 5~s in Germany, after loss of the main supply~\cite{Roy2015current}. Voltage regulation and ride-through capabilities have since become mandatory in several jurisdictions, e.g., through IEEE~1547-2018 in many US states, VDE-AR-N~4105 in Germany, and AS/NZS~4777.2 in Australia~\cite{IEEE1547,VDE4105,ASNZS4777}, but the installed fleet includes many devices certified to earlier rules. Furthermore, many functions are available but not activated. Home storage with an inactive grid-supportive mode is one example (\cref{sec:storage}).

\subsection{Fast converters on a slow grid}

\Cref{tab:timescales} compares the time scales of converters and of infrastructure. The two do not only differ in speed but also in how they react to stress. A transformer or a cable that is overloaded for some minutes ages faster but continues to operate A typical thermal fuse needs several times its rated current for seconds before it melts. A converter protects its semiconductors within microseconds to milliseconds by limiting its current or by disconnecting. Otherwise, the transistors die at about the same speed. When the grid is weak, it is therefore usually the converters that leave, often before any protection device of the grid has registered a problem. The disconnection of PV inverters at over-voltage and during transmission faults (\cref{sec:breaks}) are examples.

\begin{table}[!t]\centering
\caption{Time scales of converters and grid equipment}
\label{tab:timescales}
\footnotesize
\begin{tabular}{@{}p{0.52\columnwidth}p{0.40\columnwidth}@{}}
\toprule
Process & Time scale \\ \midrule
Semiconductor overload, converter current limit (typically thermal limit) & \textmu{}s to ms \\
Converter current control & bandwidth of kHz~\cite{Blaabjerg2006overview} \\
LV fuse, 63\,A gG & melts within 5\,s only above ${\approx}5\,I_\mathrm{n}$; may not melt within 10\,s below ${\approx}2.5\,I_\mathrm{n}$~\cite{IEC60269} \\
LV fuse, 250\,A gG, overload & does not melt within 3\,h at $1.25\,I_\mathrm{n}$; melts within 3\,h only at $1.6\,I_\mathrm{n}$~\cite{IEC60269} \\
Transformer with on-load tap changer (HV/MV) & initial delay 10--120\,s, then 5--60\,s per step~\cite{Sarimuthu2016review} \\
Distribution transformer (thermally) & winding ${\approx}4$\,min, oil ${\approx}3$\,h~\cite{IEC60076-7} \\
Innovation cycle of connected devices & a few years~\cite{Rivera2021ev} \\
Regulatory depreciation of LV cables and transformers (Germany) & 30--45 years~\cite{StromNEV} \\ \bottomrule
\end{tabular}
\end{table}

\subsection{Connected power versus network impedance}

A common consequence of the electrification is a rapid growth of the power potential connected to an LV network. The impedance of its cables and transformer, and therefore its short-circuit power, however remains unchanged. The supply impedance of a residential connection is typically a few hundred milliohms. The IEC reference impedance of $(0.24+j0.15)\,\Omega$ per phase ($(0.40+j0.25)\,\Omega$ for the phase--neutral loop) can serve as a representative value for European residential supplies~\cite{IEC60725}. The stiffness of a connection point relative to a connected device of rated power $S_\mathrm{r}$ is expressed by the short-circuit ratio
\begin{equation}
  \mathrm{SCR} = \frac{S_\mathrm{k}}{S_\mathrm{r}}, \qquad S_\mathrm{k} = \frac{V_\mathrm{n}^2}{|Z|},
  \label{eq:scr}
\end{equation}
where $Z$ is the impedance seen from the connection point. Values below about 3.0 are considered weak and below 2.0 very weak~\cite{IEEE1204}. The SCR was defined for a single large converter. When many small converters share a feeder, the ratio of the short-circuit power to their aggregate rating becomes relevant. It decreases with every additional device.

\section{Example}\label{sec:village}

\begin{figure*}[!t]\centering
\includegraphics[width=\textwidth]{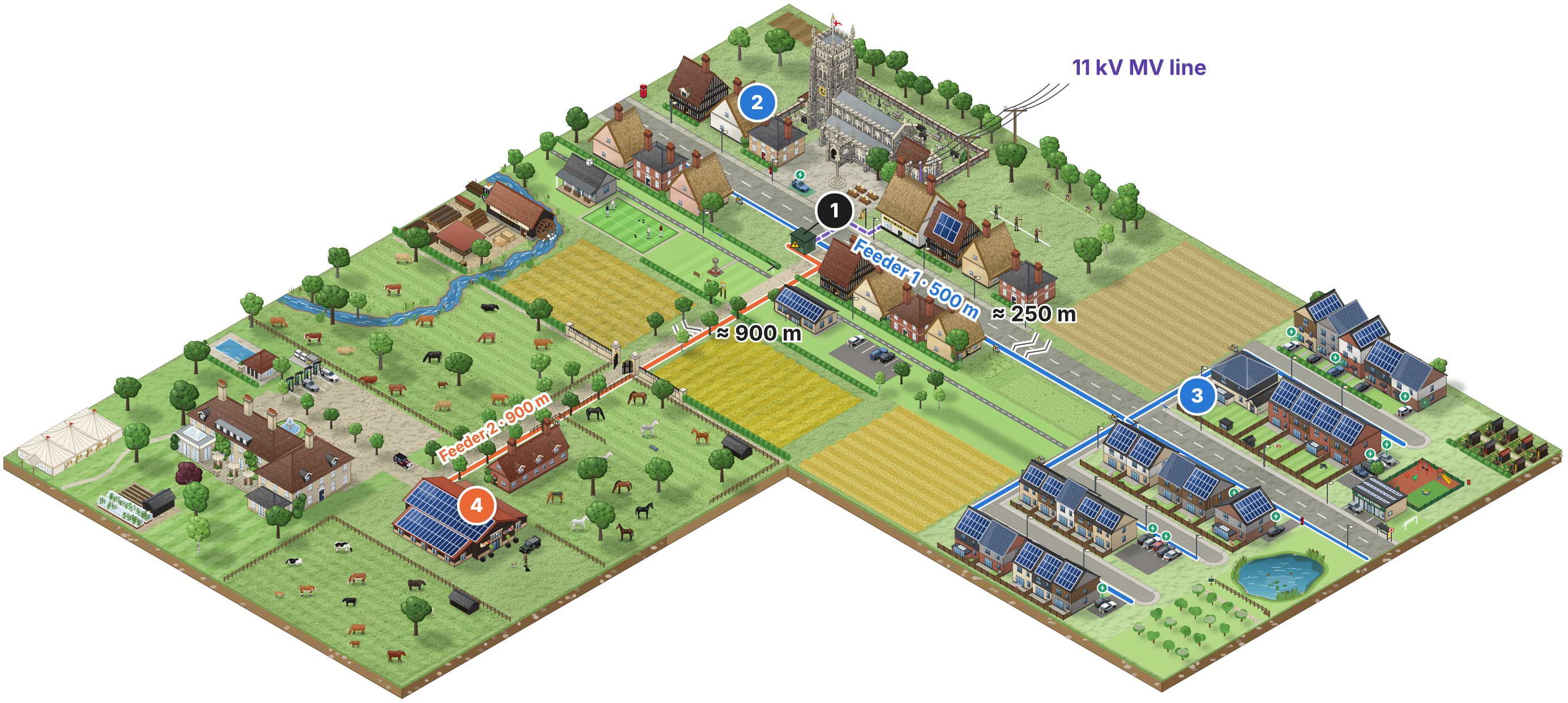}%
\caption{Example of a constrained MV/LV distribution system, drawn to scale (one grid unit corresponds to 4\,m, break marks indicate visually compressed distances). One 400\,kVA transformer with fixed tap (1) supplies an older village core (2) and a new development with 25 new houses with PV, heat pumps, and charging points (3) through Feeder~1 (500\,m), and a country estate with 100\,kWp of PV on a converted barn (4) through Feeder~2 (900\,m).}
\label{fig:village}
\end{figure*}

\Cref{fig:village} illustrates an example: a village supplied by one 400\,kVA secondary substation with $u_\mathrm{kr}=4\,\%$ and a fixed tap. Feeder~1 runs 500\,m along the main street, from an older village core with small loads, to a new development of 25 homes, each with PV, a heat pump, and a charging point. Feeder~2 runs 900\,m along a private avenue to a country estate whose owner installed 100\,kWp of PV on the roofs of a converted barn. Both feeders use NAYY\,4$\times$150 mm$^2$ aluminium cable with $R'=0.206\,\Omega/\mathrm{km}$ and $X'=0.080\,\Omega/\mathrm{km}$ ($R/X\approx 2.6$). These transformer and cable data are typical for continental Europe. For comparison, SP Energy Networks designs new British networks with ground-mounted transformers of 500\,kVA or 1,000\,kVA and radial mains of at least 185\,mm$^2$ aluminium Waveform cable with $R'=0.164\,\Omega/\mathrm{km}$ at 20\,$^\circ$C and $X'=0.074\,\Omega/\mathrm{km}$~\cite{SPEN2024lvdesign}. The voltage limits below are the British ones.
In Great Britain the voltage tolerance is $+10\,\%$ and $-6\,\%$ \cite{ESQCR2002}. Inverters certified to G98 disconnect above 262.2\,V ($+14\,\%$) for 1\,s or 273.7\,V ($+19\,\%$) for 0.5\,s~\cite{ENAG98}.

\begin{figure*}[!t]\centering
\begin{subfigure}[b]{0.55\textwidth}\centering
\begin{tikzpicture}
\begin{axis}[
  width=\linewidth, height=5.2cm, xmin=0, xmax=900, ymin=-11, ymax=13.5,
  xlabel={Distance from substation (m)}, ylabel={Voltage deviation (\%)},
  grid=major, grid style={gray!20}, tick label style={font=\scriptsize}, label style={font=\footnotesize},
  legend style={font=\scriptsize, draw=none, fill=white, fill opacity=0.85, text opacity=1, at={(0.02,0.02)}, anchor=south west}, legend cell align=left]
  \fill[cRed!10] (axis cs:0,10) rectangle (axis cs:900,13.5);
  \fill[cRed!10] (axis cs:0,-10) rectangle (axis cs:900,-11);
  \draw[cRed, dashed] (axis cs:0,10) -- (axis cs:900,10); \draw[cRed, dashed] (axis cs:0,-10) -- (axis cs:900,-10);
  \draw[cF2, densely dotted, thick] (axis cs:0,3) -- (axis cs:900,3) node[pos=0.5, above, font=\scriptsize] {+3\,\% planning limit for generation};
  \addplot[cF1, very thick] table[x=x, y=u] {figures/data/f1_noon.dat}; \addlegendentry{Feeder 1, sunny noon}
  \addplot[cF1, very thick, dashed] table[x=x, y=u] {figures/data/f1_eve.dat}; \addlegendentry{Feeder 1, winter evening}
  \addplot[cF2, very thick] table[x=x, y=u] {figures/data/f2_noon.dat}; \addlegendentry{Feeder 2, estate 100\,kWp}
  \addplot[cF2, thick, dotted] table[x=x, y=u] {figures/data/f2_noon25.dat}; \addlegendentry{Feeder 2, estate 25\,kW}
\end{axis}
\end{tikzpicture}
\caption{Voltage along both feeders}
\end{subfigure}\hfill
\begin{subfigure}[b]{0.43\textwidth}\centering
\begin{tikzpicture}[x=1.15cm, y=0.33cm, font=\scriptsize]
  \fill[cRed!10] (-0.3,10) rectangle (6.3,11);
  \foreach \v in {0,2,4,6,8,10} {\draw[gray!20] (-0.3,\v) -- (6.3,\v); \node[anchor=east, gray] at (-0.35,\v) {\v};}
  \node[rotate=90, font=\footnotesize] at (-1.05,5) {Voltage rise (\%)};
  \draw[cRed, dashed, thick] (-0.3,10) -- (6.3,10) node[pos=0.0, anchor=south west, font=\scriptsize\bfseries, yshift=1pt] {110\,\%: inverters disconnect};
  \fill[cGreen!15] (5.75,0) rectangle (6.15,5); \draw[cGreen, dashed] (5.75,0) rectangle (6.15,5); \draw[cGreen] (5.75,2) -- (6.15,2);
  \node[cGreen, rotate=90, font=\tiny] at (5.95,1) {MV 2\,\%}; \node[cGreen, rotate=90, font=\tiny] at (5.95,3.5) {LV 3\,\%};
  \node[cGreen, font=\tiny, align=center] at (5.95,6.0) {plan};
  \fill[cMV]   (0.6,0)    rectangle (1.4,2.0);   \node[above] at (1,2.0) {+2.0};
  \fill[cGray] (1.6,2.0)  rectangle (2.4,2.63);  \node[above] at (2,2.63) {+0.6};
  \fill[cF2]   (2.6,2.63) rectangle (3.4,9.22);  \node[text=white] at (3,8.4) {+6.6};
  \fill[cAmber](3.6,9.22) rectangle (4.4,9.29);  \node[above] at (4,9.3) {+0.07};
  \fill[cRed]  (4.6,0)    rectangle (5.4,9.29);  \node[text=white, font=\scriptsize\bfseries] at (5,8.4) {9.3};
  \foreach \a/\b/\y in {1.4/1.6/2.0, 2.4/2.6/2.63, 3.4/3.6/9.22, 4.4/4.6/9.29} \draw[gray, densely dotted] (\a,\y) -- (\b,\y);
  \foreach \x/\l in {1/MV, 2/Transf., 3/LV feeder, 4/Service, 5/Socket} \node[below, font=\scriptsize] at (\x,0) {\l};
\end{tikzpicture}
\caption{Voltage rise at the last new house, midday}
\end{subfigure}
\caption{Computed voltages for the example of \cref{fig:village}. (a)~Feeder~1 at midday (5\,kW export per new house) and on a winter evening (5\,kW demand per new house). Feeder~2 with the estate exporting 100\,kW or 25\,kW. (b)~Contributions to the voltage rise, assuming that the MV network uses its full allocation of 2\,\%. The LV cable alone contributes 6.6\,\% against a planning allocation of 3\,\% (green bracket). Cable data: NAYY\,4$\times$150\,mm$^2$, service cable 25\,m NAYY\,4$\times$35\,mm$^2$.}
\label{fig:vprofile}
\end{figure*}
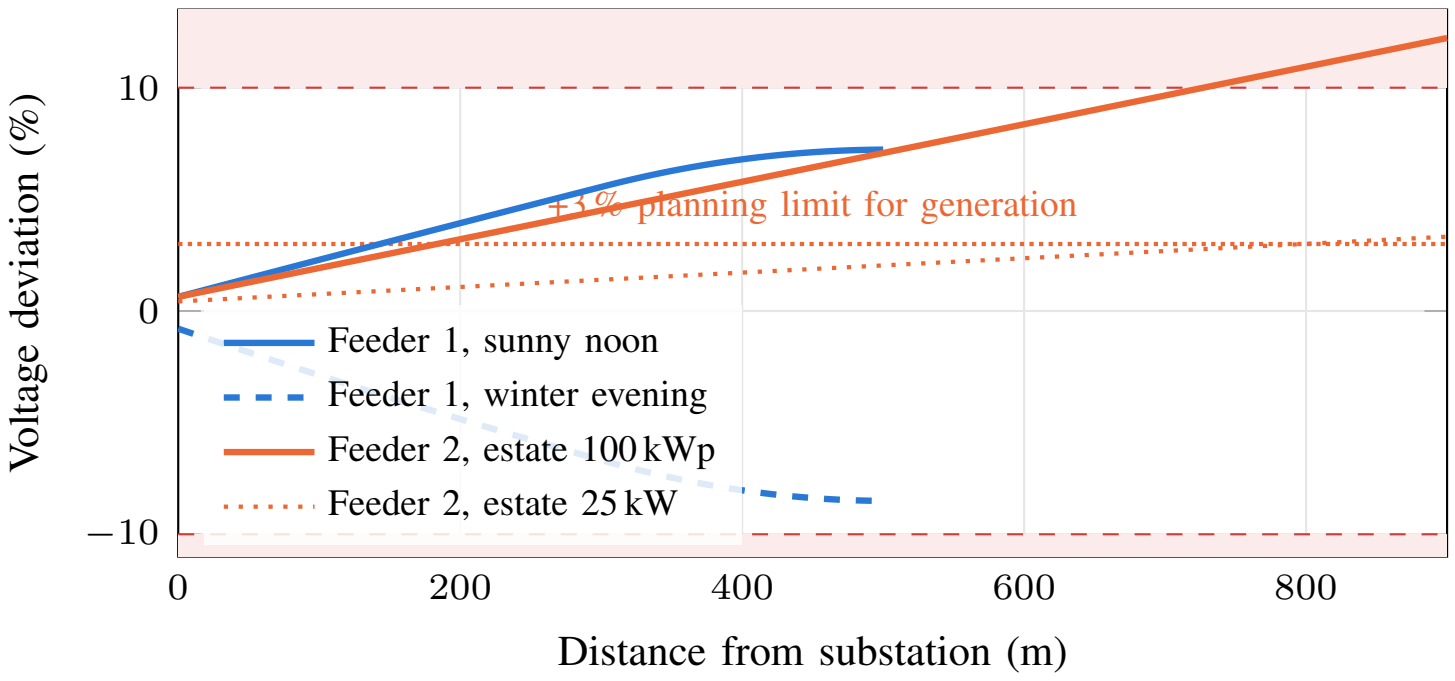
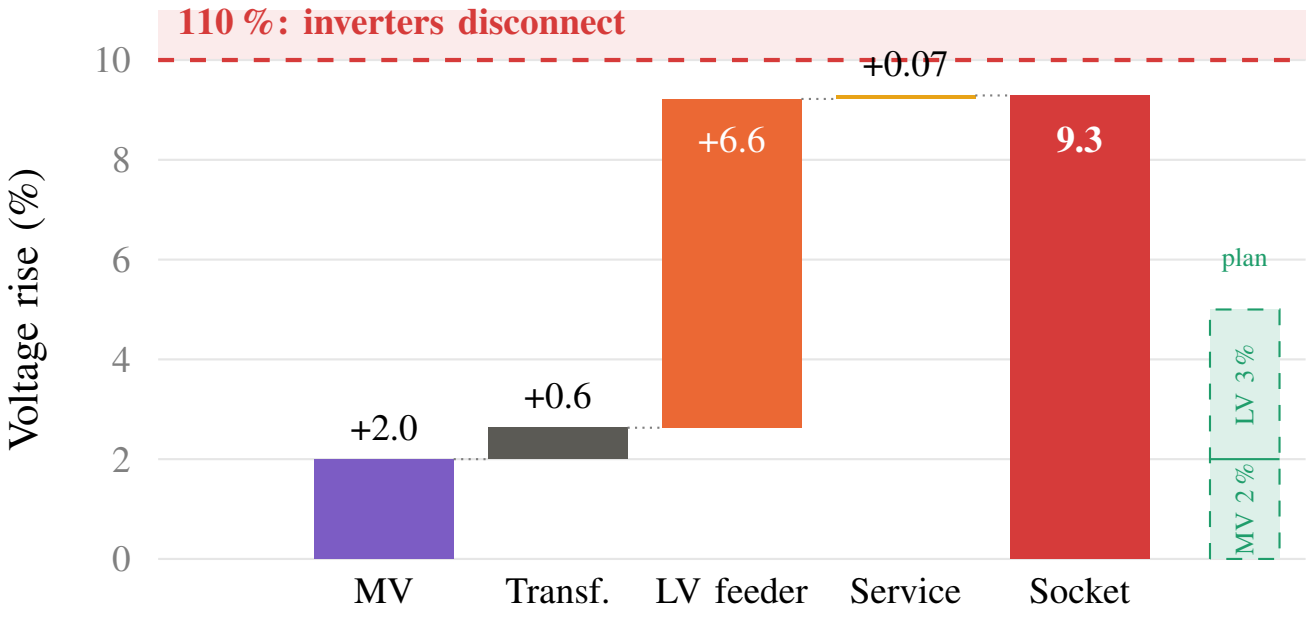

For a cable section with resistance $R$ and reactance $X$ as well as active power $P$ and reactive power $Q$, the relative voltage change is approximately
\begin{equation}
  \frac{\Delta V}{V_\mathrm{n}} \approx \frac{R\,P + X\,Q}{V_\mathrm{n}^2}.
  \label{eq:du}
\end{equation}
Summing \cref{eq:du} over the cable sections yields the profiles of \cref{fig:vprofile}(a). A net export of 5\,kW per new house raises the voltage at the last house by 7.2\,\%. The last house of the village core, which has no PV system, experiences a rise of 5.6\,\% caused by the generation further along the feeder.

The transformer feeds about 230\,kW back into the MV network. With a demand of 5\,kW per new house on a winter evening, the voltage at the same point falls by 8.5\,\%, which would be within the European band of $\pm10\,\%$ but violates the British limit of $-6\,\%$. The cable is loaded to 80\,\% of its rated current. The very same feeder thus approaches the upper voltage limit at midday and the lower limit in the evening. The British practice of setting the transformer high shifts both the minimum and maximum voltages upwards. At a no-load voltage of 250\,V, i.e., 8.7\,\% above the nominal value~\cite{SPEN2024lvdesign}, the voltage at the last new house would reach about 116\,\% at midday. This value exceeds the first trip setting of G98. In the evening, the voltage would remain close to the nominal value. On Feeder~2, an export of 100\,kW at the end of 900\,m of cable would raise the voltage by 12.2\,\%. Within the German 3\,\% criterion (\cref{sec:legacy}), the connection could accept only about 25\,kW. In contrast to common belief, it is this voltage-rise criterion rather than the short-circuit power that limits most PV connections~\cite{VDE4105}.

Reactive power changes these numbers little. If all inverters of the new houses operated at $\cos\varphi=0.9$, the voltage rise at the last house would decrease by only about a quarter, because the impedance of the path from the transformer, $(0.107+j0.055)\,\Omega$, is mainly resistive (\cref{sec:reactive}).
Reactive power from PV inverters or EV chargers for voltage control is well intended, but in cable networks its benefit ranges from limited to negligible. Instead, it even loads the upstream networks with additional reactive power (\cref{sec:reactive}).

\Cref{fig:vprofile}(b) decomposes the voltage rise at the last new house. If the MV network uses its full allocation of 2\,\%, the transformer adds 0.6\,\%, the LV cable 6.6\,\%, and the service cable 0.07\,\% (total of 9.3\,\%). The remaining margin to the 110\,\% limit is 0.7\,\% (1.6\,V). Under G98, inverters in Great Britain would disconnect only at $+14\,\%$.

The impedance argument of \cref{sec:change} can be quantified for the same point. The transformer impedance ($0.016\,\Omega$, referred to 400\,V) and the 500\,m cable ($(0.103+j0.040)\,\Omega$) result in a short-circuit power of about 1.3\,MVA at the end of Feeder~1 (neglecting the MV source impedance). Relative to the 25 PV inverters of the development (about 250\,kVA), the aggregate SCR according to \cref{eq:scr} is about 5. Including 25 charging points of 11\,kW, it falls to about 2.5, which would be considered weak for a single converter.

\section{Voltage and Thermal Limits}\label{sec:breaks}

\subsection{Steady-state voltage}\label{sec:voltage}

According to \cref{eq:du}, the voltage change along a feeder is proportional to the product of power and impedance. With bidirectional flow, the same voltage band must accommodate both the voltage rise caused by power exported to medium voltage and the voltage drop caused by load. Whether a feeder with clear load or generation dominance at a time first runs into the voltage or the current limit, depends on its length (\cref{fig:hosting}(a)). For power generation distributed uniformly along a feeder of length $\ell$, the voltage-limited hosting capacity is approximately
\begin{equation}
  P_{\mathrm{max},V} \approx \frac{\varepsilon\,V_\mathrm{n}^2}{R_\mathrm{T} + R'\ell/2},
  \label{eq:hosting}
\end{equation}
where $\varepsilon$ is the permitted relative voltage rise and $R_\mathrm{T}$ the transformer resistance, whereas the thermal limit $P_{\mathrm{max},I}=\sqrt{3}\,V_\mathrm{n} I_\mathrm{th}$ is independent of the length. For NAYY\,4$\times$150\,mm$^2$ with $\varepsilon=3\,\%$ and $I_\mathrm{th}=275$\,A, the two limits intersect at about 200\,m. For an aerial bundled cable 4$\times$70\,mm$^2$ or a bare overhead line with 50\,mm$^2$ aluminium conductors, they do so at about 100\,m. 

This intersection is considered the critical length, which in kilometres is roughly half the nominal voltage in kilovolts, i.e., about 0.2\,km for 400\,V LV cables. Above the critical length, the possible load decreases inversely with the length~\cite{Sillaber2016}. Long rural feeders are therefore typically voltage-limited, whereas short urban feeders are current-limited.

Operational data reflect these limits. In the Netherlands, more than 100,000 of about two million PV owners experienced inverter disconnection in 2023 (\cref{sec:intro}). After targeted reinforcement, the DSO Enexis no longer considered the problem a nationwide phenomenon in 2026~\cite{SolarMag2026nl}. In Flanders, over-voltage complaints peaked at about 5,100 in 2023 and decreased to about 2,200 in 2025 after the DSO had installed 1,133 additional substations in 2024 and 2025~\cite{Fluvius2026complaints}. Large-scale voltage measurements are rare. A manufacturer of home storage systems recorded the voltage at more than 100,000 German households with PV and batteries over a sunny holiday weekend in 2026. At midday, about 18\,\% of the connections operated between 243\,V and 253\,V \cite{E3DC2026whitepaper}. 0.15\,\% exceeded 253\,V, i.e., +10\,\%. The sample is restricted to households with generatio. Importantly, the manufacturer has a commercial interest in the interpretation. Nevertheless, the data indicate that the upper part of the band is widely used, while violations of the limit are still somewhat under control.

\subsection{Reactive power in resistive networks}\label{sec:reactive}

Reactive power is the standard means of voltage control in transmission and MV networks. According to \cref{eq:du}, an inverter operating at power factor $\cos\varphi$ compensates the fraction
\begin{equation}
  k = \tan\varphi\,\frac{X}{R}
  \label{eq:qeff}
\end{equation}
of the voltage rise caused by its active power. \Cref{tab:lines} lists $k$ for typical LV lines. 

British connection rules require generators only to be able to operate between $\cos\varphi=0.95$ lagging and leading and leave the control mode to agreement with the network operator~\cite{ENAG99}. At this limit, reactive power compensates about 13\,\% of the voltage rise on a 150\,mm$^2$ cable, 4\,\% on a 50\,mm$^2$ cable, and 5\,\% on an aerial bundled cable, but about a sixth to a third on bare overhead conductors. German connection rules (VDE-AR-N~4105) allow down to $\cos\varphi=0.9$ for larger systems, which raises these shares by about half, e.g., to 19\,\% on a 150\,mm$^2$ cable.

\begin{figure*}[!t]\centering
\tikzset{every picture/.append style={baseline=(current bounding box.north)}}%
\begin{minipage}[t]{0.49\textwidth}
\begin{subfigure}[t]{\linewidth}\raggedleft
\begin{tikzpicture}[trim axis left, baseline={(hc.north)}]
\begin{axis}[name=hc,
  scale only axis, width=\linewidth-1.3cm, height=3.75cm, xmin=0.05, xmax=1.5, ymin=0, ymax=230,
  xlabel={Feeder length (km)}, ylabel={PV hosting capacity (kW)},
  grid=major, grid style={gray!20}, tick label style={font=\scriptsize}, label style={font=\footnotesize},
  legend style={font=\scriptsize, draw=none, fill=white, fill opacity=0.85, text opacity=1, at={(0.98,0.98)}, anchor=north east}, legend cell align=left]
  \addplot[cF1, very thick, domain=0.05:1.5, samples=200] {min(190.5, 4.8/(0.103*x+0.0044))}; \addlegendentry{Cable NAYY 4$\times$150}
  \addplot[cBrown, very thick, domain=0.05:1.5, samples=200] {min(187.1, 4.8/(0.2215*x+0.0044))}; \addlegendentry{Aerial bundled cable 4$\times$70}
  \addplot[cF2, very thick, domain=0.05:1.5, samples=200] {min(145.5, 4.8/(0.297*x+0.0044))}; \addlegendentry{Bare overhead line Al 50}
  \addplot[cF1, thick, dashed, domain=0.05:1.5, samples=200, forget plot] {min(171.5, 4.8/(0.103*x+0.0044-(0.04*x+0.0152)*0.4843))};
  \addplot[cBrown, thick, dashed, domain=0.05:1.5, samples=200, forget plot] {min(168.4, 4.8/(0.2215*x+0.0044-(0.0345*x+0.0152)*0.4843))};
  \addplot[cF2, thick, dashed, domain=0.05:1.5, samples=200, forget plot] {min(131.0, 4.8/(0.297*x+0.0044-(0.15*x+0.0152)*0.4843))};
  \addlegendimage{black, thick, dashed}\addlegendentry{$\cos\varphi=0.9$ (dashed)}
  \node[font=\scriptsize, gray, anchor=west] at (axis cs:0.06,212) {current-limited};
  \node[font=\scriptsize, gray] at (axis cs:0.85,108) {voltage-limited};
\end{axis}
\end{tikzpicture}
\caption{Hosting capacity versus feeder length}
\end{subfigure}\par\medskip
\setcounter{subfigure}{2}%
\begin{subfigure}[t]{\linewidth}\raggedleft
\begin{tikzpicture}[trim axis left]
\begin{axis}[name=fl, scale only axis, width=\linewidth-1.3cm, height=2.35cm,
  xmin=0.05, xmax=1.5, ymin=0.45, ymax=4.55, ytick={1,2,3,4},
  yticklabels={Suburb, Village, {Rural, cable}, {Rural, ABC}}, yticklabel style={font=\scriptsize, align=right},
  xlabel={Distance from transformer to farthest house (km)},
  grid=major, grid style={gray!20}, tick label style={font=\scriptsize}, label style={font=\footnotesize},
  axis line style={line width=0.6pt}, tick style={black},
  after end axis/.append code={\draw[black, line width=0.6pt] (rel axis cs:0,0) rectangle (rel axis cs:1,1);},
  legend style={font=\scriptsize, draw=none, fill=white, fill opacity=.9, text opacity=1, at={(0.98,0.42)}, anchor=east, legend columns=1, row sep=-1pt},
  legend cell align=left]
  \fill[gray!10] (axis cs:0.2,0.45) rectangle (axis cs:1.5,3.5);
  \fill[gray!10] (axis cs:0.1,3.5) rectangle (axis cs:1.5,4.55);
  \draw[cF1, densely dashed] (axis cs:0.2,0.45) -- (axis cs:0.2,3.5);
  \draw[cBrown, densely dashed] (axis cs:0.1,3.5) -- (axis cs:0.1,4.55);
  \addplot[draw=none, fill=cF1!55, area legend] coordinates {(0.05,0.85) (0.363,0.85) (0.363,1.15) (0.05,1.15) (0.05,0.85)}; \addlegendentry{typical network}
  \fill[cF1!55] (axis cs:0.05,1.85) rectangle (axis cs:0.495,2.15);
  \fill[cF1!55] (axis cs:0.05,2.85) rectangle (axis cs:0.525,3.15);
  \fill[cBrown!55] (axis cs:0.05,3.85) rectangle (axis cs:0.228,4.15);
  \fill[cF1!30] (axis cs:0.363,0.85) rectangle (axis cs:0.459,1.15);
  \fill[cF1!30] (axis cs:0.525,2.85) rectangle (axis cs:0.669,3.15);
  \fill[cBrown!30] (axis cs:0.228,3.85) rectangle (axis cs:0.273,4.15);
  \addplot[only marks, mark=diamond*, mark size=2.4pt, cInk] coordinates {(0.621,1) (0.619,2) (0.709,3) (0.312,4)}; \addlegendentry{95\,\%-quantile network}
  \addplot[only marks, mark=diamond*, mark size=2.4pt, cInk, forget plot] coordinates {(0.425,1)};
  \node[font=\scriptsize, gray, anchor=east] at (axis cs:1.46,4.05) {voltage-limited};
\end{axis}
\end{tikzpicture}
\caption{Feeder lengths of reference networks}
\end{subfigure}
\end{minipage}\hfill
\begin{minipage}[t]{0.49\textwidth}
\setcounter{subfigure}{1}%
\begin{subfigure}[t]{\linewidth}\raggedleft
\input{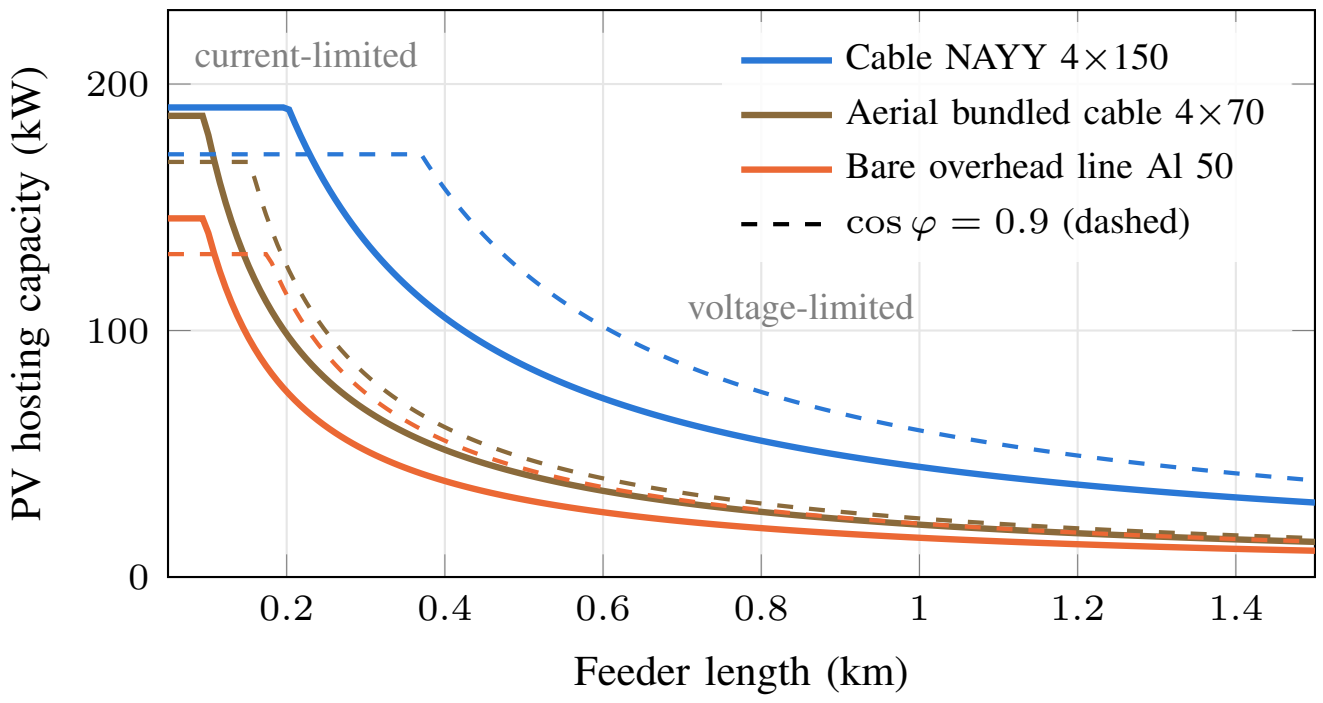}
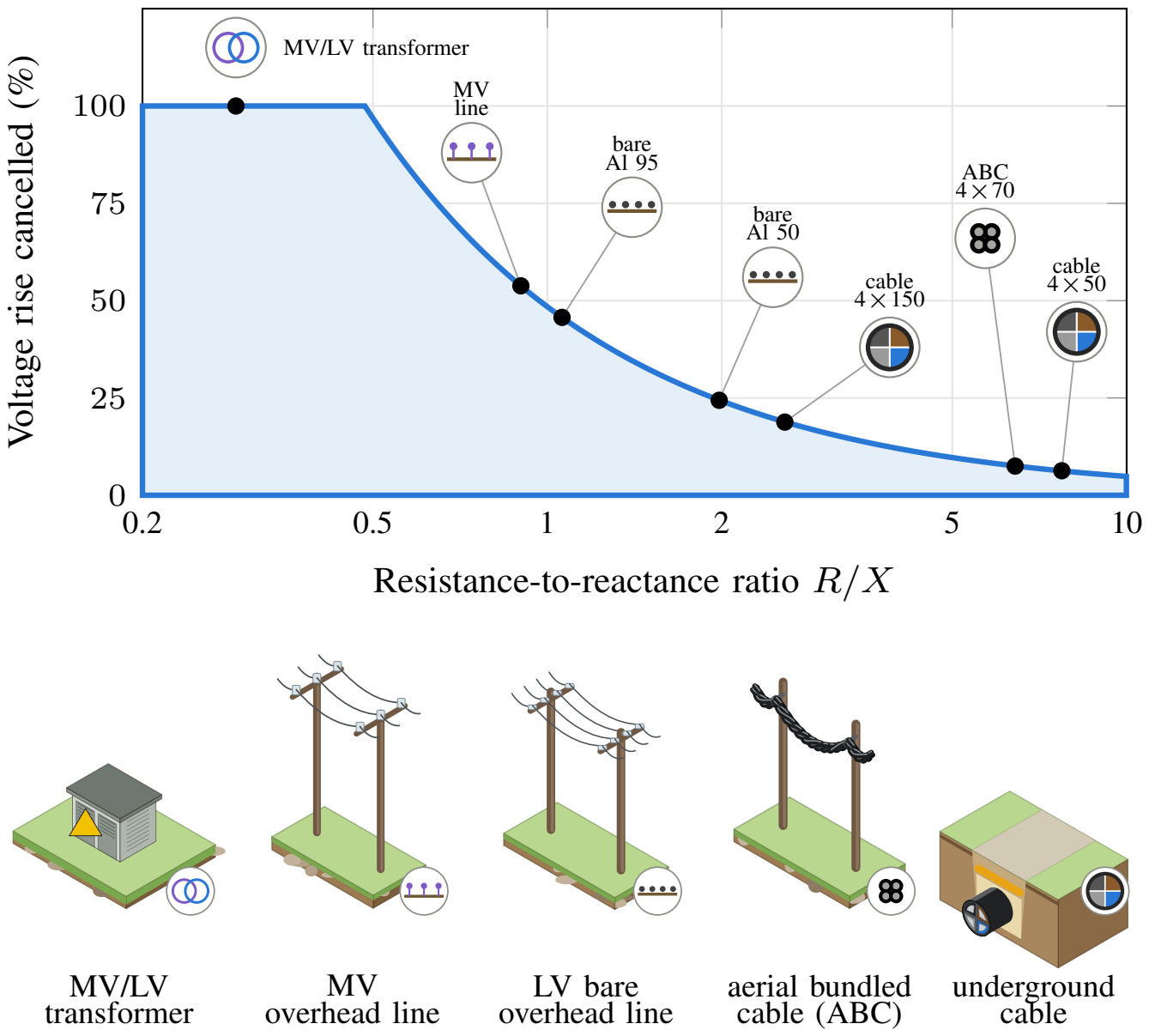
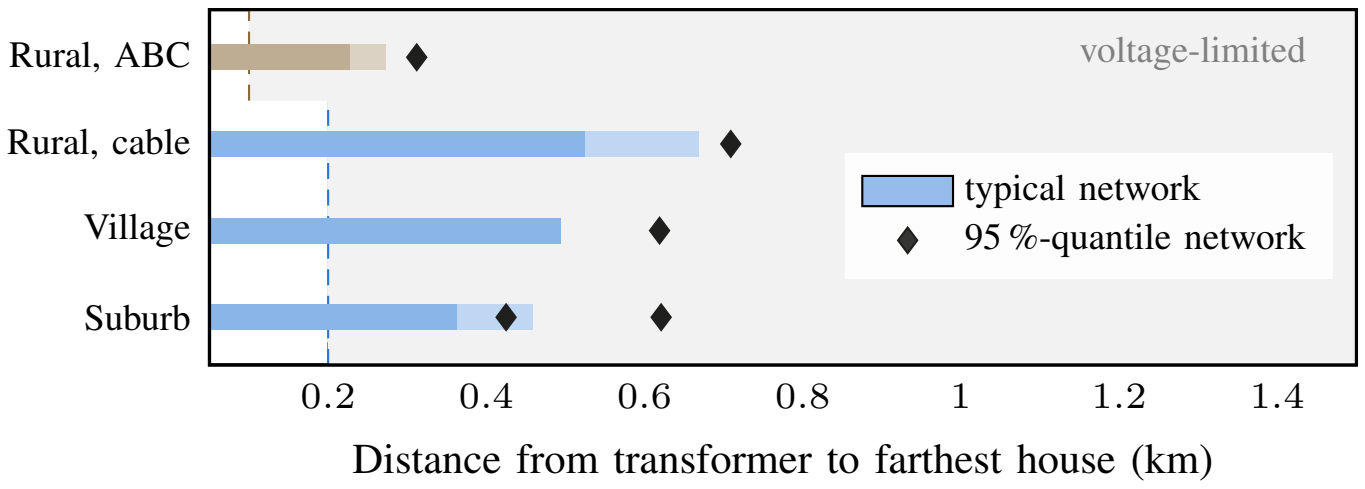
\caption{Effectiveness of reactive power}
\end{subfigure}
\end{minipage}
\caption{(a)~PV hosting capacity of a feeder with uniformly distributed generation according to \cref{eq:hosting}, limited either by a voltage rise of 3\,\% or by the thermal rating (275\,A, 270\,A, and 210\,A; ratings depend on installation conditions, line data of \cref{tab:lines}). Beyond about 200\,m (cable) or 100\,m (aerial bundled cable (ABC) 4$\times$70\,mm$^2$, bare line Al 50), the voltage limit is binding. Operation at $\cos\varphi=0.9$ (dashed) raises the voltage-limited hosting capacity at 600\,m by about 40\,\% for the cable and the bare line, largely owing to the reactance of the transformer, and by about 15\,\% for the aerial bundled cable; it reduces the thermal limit by 10\,\%. (b)~Fraction of the voltage rise compensated by reactive power at $\cos\varphi=0.9$ according to \cref{eq:qeff}, $\min(1,\tan\varphi\cdot X/R)$, for the lines of \cref{tab:lines} and a typical MV line. The badges show the conductor arrangement in cross section: the wider the spacing of the conductors, the larger the reactance and the effect of reactive power. The pictograms below show the corresponding line types.
(c)~Longest feeder, measured along the cables from the MV/LV substation to the farthest house including its service cable from a statistical analysis of 87 real low-voltage grids in Bavaria~\cite{Kerber2008statistik,Kerber2011aufnahme}, as implemented in \textit{pandapower}~\cite{Thurner2018pandapower}. Darker bars represent the shorter, lighter bar typical longer variants, diamonds their 95\,\% quantiles. Grey shaded areas indicate the lengths beyond which the voltage limit in (a) is the relevant one in case most of the power is flowing from or into the substation.
}
\label{fig:hosting}
\end{figure*}

Close to the transformer with its considerable leakage reactance, the effect is larger. For the path from the transformer to the end of Feeder~1 of \cref{sec:village}, $k\approx 0.25$. For generation distributed along a 600\,m feeder of 150\,mm$^2$ cable, the voltage-limited hosting capacity therefore increases by about 40\,\% at $\cos\varphi=0.9$, but on an aerial bundled cable by only about 15\,\% (\cref{fig:hosting}(a)). The reactive current however flows through the entire path. At $\cos\varphi=0.9$, it increases the current of each inverter by 11\,\%, adds to the loading and losses of cable and transformer (\cref{fig:hosting}(a)), and is drawn from the MV network.

\begin{table}[!t]\centering
\caption{Impedance of LV lines and fraction $k$ of the voltage rise compensated by reactive power, \cref{eq:qeff}}
\label{tab:lines}
\footnotesize
\setlength{\tabcolsep}{3.5pt}
\begin{tabular}{@{}lcccc@{}}
\toprule
Line type & $R'$ & $X'$ & $k$ at & $k$ at \\
 & ($\Omega$/km) & ($\Omega$/km) & $\cos\varphi=0.95$ & $\cos\varphi=0.9$ \\ \midrule
Cable NAYY 4$\times$50 & 0.64 & 0.083 & 4\,\% & 6\,\% \\
Cable NAYY 4$\times$150 & 0.21 & 0.080 & 13\,\% & 19\,\% \\
Aerial bundled cable 4$\times$70 & 0.44 & 0.069 & 5\,\% & 8\,\% \\
Bare overhead line Al 50 & 0.59 & 0.30 & 17\,\% & 24\,\% \\
Bare overhead line Al 95 & 0.31 & 0.29 & 31\,\% & 46\,\% \\
Transformer 400\,kVA, 4\,\%$^\ast$ & 0.0044 & 0.015 & 100\,\% & 100\,\% \\ \bottomrule
\multicolumn{5}{@{}l}{\scriptsize Line data from~\cite{Kerber2011aufnahme,Thurner2018pandapower}. $^\ast$Impedance in $\Omega$ referred to 400\,V, $k$ limited to 100\,\%.}
\end{tabular}
\end{table}

In contrast to GB, Germany has made voltage-dependent reactive power control, $Q(V)$, the factory default for new LV generators with VDE-AR-N~4105:2026-03, which applies from March 2026 with a one-year transition period. Earlier editions specified a power-dependent characteristic, $\cos\varphi(P)$, as the standard operating procedure~\cite{VDE4105}.
A study for the German grid-code body VDE FNN (Forum Netztechnik/Netzbetrieb im VDE) found in simulation that $Q(V)$ could increase the local generation capacity of existing feeders by up to 60\,\% in suburban and by 40\,\%--50\,\% in rural networks~\cite{FNN2015spannungshaltung}.

Field measurements and other simulation results are rather modest though. An Austrian field test found that $Q(V)$ compensated about one third of the voltage rise, at the cost of higher network losses and 5\,\%--10\,\% larger inverter ratings to provide such levels of reactive power~\cite{AIT2013morepv2grid}. In a simulated rural MV network, $Q(V)$ without a dead band reduced the maximum voltage from 1.063 to 1.054\,p.u.\ but tripled the reactive energy exchanged with the upstream grid and increased the losses by 8\,\%. A dead band reduced both effects~\cite{Schwenke2023qu}.

The effect of $Q(V)$ thus depends strongly on the line type and on the position in the feeder, but the requirement is the same for every connection. In cable networks dominant in larger urban areas, it may compensate roughly a quarter to a third of the voltage rise. However, much of it stems from the reactance of the transformer rather than of the cable. Furthermore, such injection shifts considerable reactive power into the transformer and the MV grid. Its effect is smallest on long feeders of small cables or aerial bundled cables. Only bare overhead lines of large cross section and generators close to the transformer offer a reasonable effect. However, overhead lines become rare in many places. Near transformers, on the other hand, voltage band compliance is notably less problematic as transformers still typically dominate at this place in impedance.

Reduction of active power at high voltage (volt--watt control) limits the voltage rise more reliably, also in resistive networks, and has been suggested as the primary local voltage control in LV cable networks~\cite{Tonkoski2011coordinated}. In a pilot with 15 customers in Hawaii, volt--watt control reduced active power above 1.06\,p.u. It curtailed less than 0.1\,\% of the PV energy at most sites to achieve voltage stability. In simulations of a feeder with 531 PV systems, the curtailment relative to an unconstrained grid averaged about 0.2\,\% but reached about 6\,\% for customers on overhead secondaries with a high ratio of PV to transformer rating~\cite{Giraldez2018advanced}.

Practice differs considerably between countries, both in which functions are active by default and in whether the network operator can change them later (\cref{tab:inverterpractice}). Australian residential inverters operate with volt--var and volt--watt characteristics by default. California and Hawaii require the presence of such functions~\cite{SolarVic2022settings,CPUCrule21,Hoke2023der}. Germany relies on reactive power, whereas Danish PV inverters are still operated at unity power factor~\cite{Gui2024voltage}. Where the network operator can choose the settings, it usually does so once, at connection. Remote changes of operating modes and setpoints are foreseen in California through the IEEE~2030.5 communication interface~\cite{CPUCrule21}. Remote reduction of active power is required in a growing number of places, including Germany, several Australian states, and Japan (\cref{tab:inverterpractice} and \cref{sec:regulation}). Static export limits are a simpler alternative, such as the 60\,\% cap for new German PV systems that the grid operator cannot yet control remotely\cite{Solarspitzen2025} or export-limitation schemes in Great Britain~\cite{ENAG100}.\footnote{Controllability in  Germany requires a smart meter gateway, a control box, and successful testing of remote control by the grid operator.} 

Settings can be locally differentiated. Australian inverters carry several regional setting groups, from which the network operator can select one~\cite{SolarVic2022settings}. Such selectivity can reflect the network, although by region rather than by line type. Uniform settings in contrast can create risks at fleet scale that no single device poses. German connection guidelines of 2005/2006 required PV inverters to disconnect at a frequency of 50.2\,Hz. With about 25\,GW installed by 2011, the simultaneous disconnection of this fleet after a frequency excursion would have endangered the European system. A 2012 ordinance therefore required more than 300,000 PV systems above 10\,kW to be retrofitted with staggered disconnection thresholds~\cite{BDEW2012fifty}. Voltage-dependent functions have the same structure: a characteristic that is harmless in one device acts in thousands of devices simultaneously.

\begin{table}[!t]\centering
\caption{Inverter functions for voltage and power control at LV connections: examples (status 2026)}
\label{tab:inverterpractice}
\footnotesize
\begin{tabular}{@{}>{\raggedright\arraybackslash}p{0.27\columnwidth}>{\raggedright\arraybackslash}p{0.67\columnwidth}@{}}
\toprule
Function & Examples \\ \midrule
Autonomous reactive power & Q(V) default in Germany since 2026, previously $\cos\varphi(P)$~\cite{VDE4105}; volt--var by default in Australia~\cite{SolarVic2022settings} and required in California and Hawaii~\cite{CPUCrule21,Hoke2023der}; fixed $\cos\varphi=0.95$ as standard setting in Japan~\cite{OCCTO2021pf}; unity power factor in Denmark~\cite{Gui2024voltage} \\
Reactive power set by the operator & Characteristic or fixed $\cos\varphi$ chosen at connection in Germany~\cite{VDE4105}; remote change of modes and settings via IEEE~2030.5 in California~\cite{CPUCrule21} \\
Autonomous active power reduction & Volt--watt by default in Australia~\cite{SolarVic2022settings}, in California~\cite{CPUCrule21}, and in Hawaii~\cite{Giraldez2018advanced}; voltage-rise suppression by output reduction in Japan~\cite{OCCTO2021pf}; reduction at over-frequency in Europe (network code RfG and EN~50549-1; in Germany VDE-AR-N~4105)~\cite{VDE4105} \\
Static export limit & 60\,\% of module power in Germany without smart meter gateway~\cite[§~9 EEG]{Solarspitzen2025}; export limitation in Great Britain~\cite{ENAG100}; 1.5\,kW per phase in South Australia without flexible exports~\cite{SAPN2023flexible} \\
Remote curtailment & Germany, PV $\ge$7\,kWp via smart meter gateway~\cite{Solarspitzen2025}; Australian emergency backstop and dynamic export limits~\cite{SAPN2020smarter,SAPN2023flexible}; Japan, new PV $\ge$10\,kW~\cite{TEPCO2025curtail}; rotating curtailment in Cyprus~\cite{CyprusMail2025} \\ \bottomrule
\end{tabular}
\end{table}

\subsection{Voltage dynamics}

Passing clouds can cast shadows over all solar setups of a low-voltage grid and drop generation of a feeder from 100\,\% to $<$10\,\% in seconds. Spread-out systems can low-pass-filter the ramp in some cases. One-minute measurements at 96 primary and bulk supply substations of the British DNO Western Power Distribution (now National Grid Electricity Distribution) showed cloud-driven current swings of more than 250\,A within ten minutes \cite{WPD2016sync}. Simulations of a residential network with dynamic load models nevertheless demonstrated voltage instability at a PV share of 40\,\% under heavy load when cloud-induced fluctuations were faster than the response of voltage regulation through the on-load tap changer, which is limited by switching or resetting switches and causes a step change of the voltage every time it switches. The instability was not detected with static load models and was removed by reactive power support from the PV inverters~\cite{Yan2012voltage}. Given the delays of mechanical tap changers of tens of seconds~\cite{Sarimuthu2016review}, such interactions between fast generation changes, slow regulators, and constant-power loads deserve attention in planning studies. Field evidence in LV distribution is so far limited.

\subsection{Thermal loading and loss of diversity}\label{sec:thermal}

\begin{figure*}[!t]
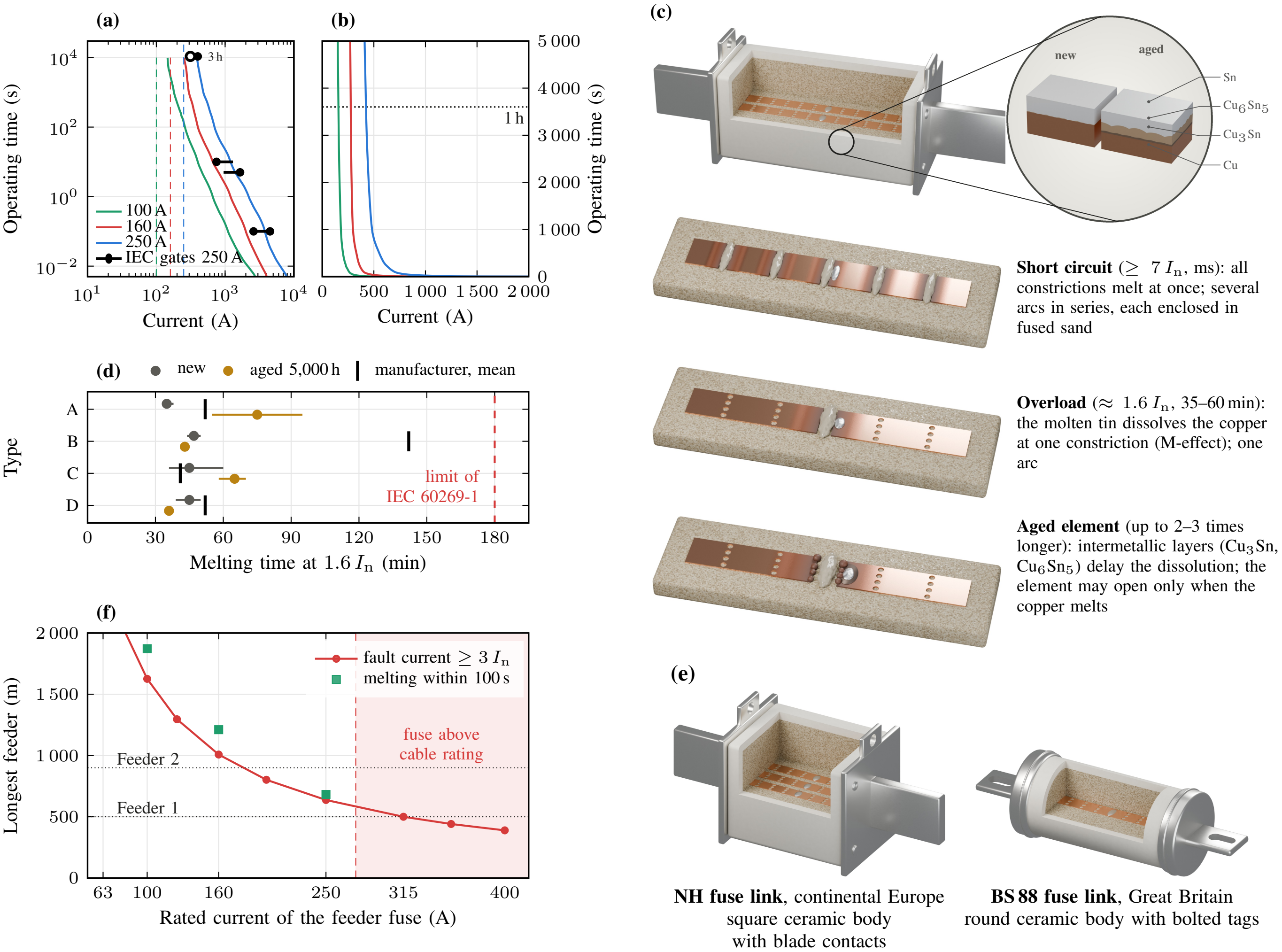
\centering
\newlength{\fuseTypesH}\setlength{\fuseTypesH}{2.4cm}\newlength{\fuseTypesGap}\setlength{\fuseTypesGap}{0.3cm}%
\begin{minipage}[t]{0.49\textwidth}\vspace{0pt}\centering
\begin{tikzpicture}
\pgfplotsset{fuseframe/.style={axis line style={line width=0.6pt, black},
  after end axis/.append code={\draw[black, line width=0.6pt] (rel axis cs:0,0) rectangle (rel axis cs:1,1);}, tick style={line width=0.4pt, black}, major tick length=2.5pt, minor tick length=1.5pt},
  fuseax/.style={fuseframe, 
  width=0.505\linewidth, height=4.9cm, grid=major, grid style={gray!20},
  tick label style={font=\scriptsize}, label style={font=\footnotesize},
  xlabel={Current (A)}, xlabel style={yshift=2pt}}}
\begin{axis}[fuseax, name=log, xmode=log, ymode=log,
  xmin=10, xmax=1e4, ymin=5e-3, ymax=3e4,
  ytick={1e-2,1e0,1e2,1e4}, minor grid style={gray!8}, minor tick num=0,
  ylabel={Operating time (s)}, ylabel style={at={(axis description cs:0,0.5)}, anchor=south, yshift=23pt},
  legend style={font=\scriptsize, draw=none, fill=none, at={(0.02,0.02)}, anchor=south west, row sep=-2pt, inner sep=1pt, nodes={inner sep=1pt}}, legend image post style={xscale=0.6},
  legend cell align=left]
  \addplot[cGreen, thick] table[x=I, y=t] {figures/data/fuse_gG100.dat}; \addlegendentry{100\,A}
  \addplot[cRed,   thick] table[x=I, y=t] {figures/data/fuse_gG160.dat}; \addlegendentry{160\,A}
  \addplot[cF1,    thick] table[x=I, y=t] {figures/data/fuse_gG250.dat}; \addlegendentry{250\,A}
  \draw[cGreen, densely dashed, thin] (axis cs:100,5e-3) -- (axis cs:100,1e4);
  \draw[cRed, densely dashed, thin] (axis cs:160,5e-3) -- (axis cs:160,1e4);
  \draw[cF1, densely dashed, thin] (axis cs:250,5e-3) -- (axis cs:250,3e4);
  \begin{scope}[black, line width=1.1pt]
    \draw (axis cs:750,10) -- (axis cs:1300,10);      \fill (axis cs:750,10) circle (1.7pt);
    \draw (axis cs:950,5) -- (axis cs:1650,5);        \fill (axis cs:1650,5) circle (1.7pt);
    \draw (axis cs:2590,0.1) -- (axis cs:4500,0.1);   \fill (axis cs:2590,0.1) circle (1.7pt); \fill (axis cs:4500,0.1) circle (1.7pt);
    \draw (axis cs:312.5,10800) -- (axis cs:400,10800); \fill[white, draw=black] (axis cs:312.5,10800) circle (1.7pt); \fill (axis cs:400,10800) circle (1.7pt);
  \end{scope}
  \node[font=\tiny, cInk, anchor=west] at (axis cs:420,10800) {3\,h};
  \addlegendimage{black, line width=1.1pt, mark=*, mark size=1.5pt}\addlegendentry{IEC gates 250\,A}
  \IfFileExists{figures/data/fuse_bs88_250.dat}{\addplot[cF1, thick, densely dashed] table[x=I, y=t] {figures/data/fuse_bs88_250.dat}; \addlegendentry{BS\,88, 250\,A}}{}
\end{axis}
\begin{axis}[fuseax, name=lin, at={(log.east)}, anchor=west, xshift=0.4cm, yticklabel pos=right, ylabel={Operating time (s)}, ylabel style={yshift=4pt},
  xmin=0, xmax=2000, ymin=0, ymax=5000, xtick={500,1000,1500,2000}, extra x ticks={0},
  scaled x ticks=false, scaled y ticks=false, ytick={0,1000,...,5000},
  yticklabel style={/pgf/number format/1000 sep={\,}}, xticklabel style={/pgf/number format/1000 sep={\,}}]
  \draw[cInk, densely dotted, line width=0.6pt] (axis cs:0,3600) -- (axis cs:2000,3600) node[pos=1, below left, font=\scriptsize, inner sep=1.5pt] {1\,h};
  \addplot[cGreen, thick] table[x=I, y=t] {figures/data/fuse_gG100.dat};
  \addplot[cRed,   thick] table[x=I, y=t] {figures/data/fuse_gG160.dat};
  \addplot[cF1,    thick] table[x=I, y=t] {figures/data/fuse_gG250.dat};
\end{axis}
\node[font=\footnotesize\bfseries, anchor=south west] at ([yshift=1pt]log.north west) {(a)};
\node[font=\footnotesize\bfseries, anchor=south west] at ([yshift=1pt]lin.north west) {(b)};
\path let \p1=(log.south west), \p2=(lin.south east) in \pgfextra{\pgfmathsetlengthmacro\fuseDW{\x2-\x1}\xdef\fuseDW{\fuseDW}};
\begin{axis}[fuseframe, name=tm, at={(log.south west)}, anchor=north west, yshift=-1.62cm,
  scale only axis, width=\fuseDW, height=1.85cm, xmin=0, xmax=195, ymin=0.45, ymax=4.55,
  ytick={1,2,3,4}, yticklabels={D,C,B,A}, xtick={0,30,60,90,120,150,180},
  grid=major, grid style={gray!20}, tick label style={font=\scriptsize}, label style={font=\footnotesize},
  xlabel={Melting time at $1.6\,I_\mathrm{n}$ (min)}, xlabel style={yshift=2pt},
  ylabel={Type}, ylabel style={at={(axis description cs:0,0.5)}, anchor=south, yshift=23pt},
  legend style={font=\scriptsize, draw=none, fill=none, at={(1.0,1.0)}, anchor=south east, legend columns=3, column sep=5pt, yshift=1pt},
  legend cell align=left]
  \draw[cRed, dashed, thick] (axis cs:180,0.45) -- (axis cs:180,4.55);
  \node[font=\scriptsize, cRed, anchor=east, align=right] at (axis cs:177,1.6) {limit of\\IEC 60269-1};
  \draw[cGray, thick] (axis cs:34,4.17) -- (axis cs:38,4.17);
  \draw[cGray, thick] (axis cs:44,3.17) -- (axis cs:50,3.17);
  \draw[cGray, thick] (axis cs:36,2.17) -- (axis cs:60,2.17);
  \draw[cGray, thick] (axis cs:39,1.17) -- (axis cs:50,1.17);
  \draw[cAmber!80!black, thick] (axis cs:55,3.83) -- (axis cs:95,3.83);
  \draw[cAmber!80!black, thick] (axis cs:41,2.83) -- (axis cs:45,2.83);
  \draw[cAmber!80!black, thick] (axis cs:58,1.83) -- (axis cs:70,1.83);
  \draw[cAmber!80!black, thick] (axis cs:34,0.83) -- (axis cs:38,0.83);
  \addplot[only marks, mark=*, mark size=1.8pt, cGray] coordinates {(35,4.17) (47,3.17) (45,2.17) (45,1.17)}; \addlegendentry{new}
  \addplot[only marks, mark=*, mark size=1.8pt, cAmber!80!black] coordinates {(75,3.83) (43,2.83) (65,1.83) (36,0.83)}; \addlegendentry{aged 5{,}000\,h}
  \addplot[only marks, mark=|, mark size=4pt, very thick, black] coordinates {(52,4) (142,3) (41,2) (52,1)}; \addlegendentry{manufacturer, mean}
\end{axis}
\node[font=\footnotesize\bfseries, anchor=south west] at ([yshift=1pt]tm.north west -| log.north west) {(d)};
\begin{axis}[fuseframe, name=reach, at={(tm.south west)}, anchor=north west, yshift=-1.55cm,
  scale only axis, width=\fuseDW, height=3.45cm, xmin=50, xmax=420, ymin=0, ymax=2000,
  xtick={63,100,160,250,315,400}, ytick={0,500,1000,1500,2000},
  yticklabel style={/pgf/number format/1000 sep={\,}},
  grid=major, grid style={gray!20}, tick label style={font=\scriptsize}, label style={font=\footnotesize},
  xlabel={Rated current of the feeder fuse (A)}, xlabel style={yshift=2pt},
  ylabel={Longest feeder (m)}, ylabel style={at={(axis description cs:0,0.5)}, anchor=south, yshift=23pt},
  legend style={font=\scriptsize, draw=none, fill=white, fill opacity=0.85, text opacity=1, at={(0.99,0.97)}, anchor=north east, row sep=-2pt},
  legend cell align=left]
  \fill[cRed!10] (axis cs:275,0) rectangle (axis cs:420,2000);
  \draw[cRed, densely dashed] (axis cs:275,0) -- (axis cs:275,2000);
  \node[font=\scriptsize, cRed, align=center, anchor=north] at (axis cs:347,1300) {fuse above\\cable rating};
  \addplot[cRed, thick, mark=*, mark size=1.2pt] table[x=In, y=l] {figures/data/fuse_reach_3In.dat}; \addlegendentry{fault current $\ge 3\,I_\mathrm{n}$}
  \addplot[cGreen, only marks, mark=square*, mark size=1.6pt] table[x=In, y=l] {figures/data/fuse_reach_100s.dat}; \addlegendentry{melting within 100\,s}
  \draw[cInk, densely dotted] (axis cs:50,500) -- (axis cs:420,500) node[pos=0.06, above right, font=\scriptsize, inner sep=1pt] {Feeder 1};
  \draw[cInk, densely dotted] (axis cs:50,900) -- (axis cs:420,900) node[pos=0.06, above right, font=\scriptsize, inner sep=1pt] {Feeder 2};
\end{axis}
\node[font=\footnotesize\bfseries, anchor=south west] at ([yshift=1pt]reach.north west -| log.north west) {(f)};
\end{tikzpicture}
\end{minipage}\hfill
\begin{minipage}[t]{0.49\textwidth}\vspace{0pt}\centering
\input{figures/tikz/fusemodes.tex}\par\vspace{6pt}
\resizebox{\linewidth}{!}{\input{figures/tikz/fusetypes.tex}}
\end{minipage}
\caption{Overload behaviour and selection of general-purpose (gG) fuse links. Time--current characteristics of gG fuse links for rated currents of 100\,A, 160\,A, and 250\,A on (a)~logarithmic and (b)~linear axes, with dashed lines at the rated currents. The curves are catalogue data of NH fuse links (SIBA~\cite{SIBA2012nh}, adapted from Lang~\cite{Lang2019flowr}). At 1.6 times the rated current, these fuses melt after about 50\,min (100\,A) and about 2\,h (160\,A and 250\,A). The black marks in (a) are the gates of IEC~60269-1 for 250\,A, which every gG fuse link must fulfill. The fuse link may not melt at the open mark but must reliably interrupt at the filled marks~\cite{IEC60269}. (c)~Cut-open NH fuse link with two copper fuse elements and tin solder deposits in quartz sand, which both tune the slower fusing behaviour. The magnifier shows the copper--tin interface. Intermetallic layers (Cu$_3$Sn, Cu$_6$Sn$_5$), thin in a new fuse element, grow to about 30--210\,\textmu m within 10,000\,h at 140--210\,$^\circ$C. Below are schematic states of the fuse element after operation. (d)~Melting times at $1.6\,I_\mathrm{n}$ of four commercial 250\,A gG fuse links of the NH system (Types A to D), new and after 5,000\,h of operation at elevated fuse-element temperature (A 140\,$^\circ$C, B and C 180\,$^\circ$C, and D 170\,$^\circ$C), compared with the mean values specified by the manufacturers and with the 3\,h limit of IEC~60269-1. Dots mark mean values and lines the range of three to five samples. Values in (c) and (d) from Kühnel~\cite{Kuehnel2020nh}. (e)~Illustrations of continental European NH and British BS~88 fuses. Both share teh same internal structure and belong to the gG category. (f)~Longest feeder for which a fault between phase and neutral at its far end still operates the feeder fuse, for NAYY\,4$\times$150\,mm$^2$ and the 400\,kVA transformer of \cref{sec:village} ($c=0.95$, medium-voltage source neglected). The red line follows the rule that the fault current must reach at least three times the rated current~\cite{SPEN2024lvdesign}. The green squares require melting within 100\,s according to the NH curves in (a)~\cite{ENWL2024lvdesign}. A large fuse protects the cable poorly against overload, whereas a small fuse limits the length of the feeder. The red area marks fuses above the cable rating of 275\,A.}
\label{fig:fusecurves}
\end{figure*}

Typically, the sum of the service fuse ratings at the connection point of homes exceeds the rating of the feeder to give homes more individual peak power allowance and account for diversity of loads and their use. If diversity decreases, a cable section can be overloaded without operation of any fuse. Each customer remains within its own fuse rating. Also the fuse at the feeder head carries only the net current, which may be moderate if some customers export while others import. The most heavily loaded section can then lie in the middle of the feeder, where it is not monitored by any protection device. Protection against such overload would require that the feeder rating exceed the sum of the service fuses, which is about ten times the present design (\cref{sec:legacy}).

Where the feeder fuse does carry the full current, it reliably interrupts short circuits but responds to moderate overload late or not at all. In continental Europe, LV feeders are protected by general-purpose (gG) fuse links with blade contacts (NH fuse system). In Great Britain, they are protected by BS~88 fuse links with bolted tags, whose time--current gates also follow IEC~60269 (\cref{fig:fusecurves}(e)). The rated current of the fuse must not exceed the current carrying capacity of the cable. At the same time, a fault at the far end of the feeder must still trigger the fuse. SP Energy Networks requires a fault current of at least three times the rated current there. Electricity North West requires the fuse to melt within 100\,s. A larger fuse therefore limits the length of the feeder (\cref{fig:fusecurves}(f))~\cite{SPEN2024lvdesign,ENWL2024lvdesign}. Within these limits, the rated current may be chosen close to the rating of the cable. Currents far above the rated current of the fuse can then flow for several hours before it finally trips \cite{Lang2019flowr}. During this time, over-current massively stresses the equipment.

IEC~60269-1 defines rules that every gG fuse link must meet, whether NH or BS~88 (black marks in \cref{fig:fusecurves}(a))~\cite{IEC60269}. A link for 250\,A must not melt within 10\,s at 750\,A but trip within 5\,s at 1,650\,A. At 100\,ms, it must melt between 2,590\,A and 4,500\,A. A link with a rated current $I_\mathrm{n}$ above 160\,A and up to 400\,A must not melt within a conventional time of three hours at $1.25\,I_\mathrm{n}$ and must melt within these three hours only at $1.6\,I_\mathrm{n}$. Between these levels, the standard leaves the operating time to the manufacturer (\cref{fig:fusecurves}(a),(b)). For four commercial 250\,A gG fuse links, Kühnel measured melting times of about 35\,min to 60\,min at $1.6\,I_\mathrm{n}$, whereas the mean values specified by the manufacturers for this current ranged from about 40\,min to more than 2\,h (\cref{fig:fusecurves}(d)). None of the fuse links operated within 3\,h at $1.25\,I_\mathrm{n}$, although in three of the four designs the tin spots (\cref{fig:fusecurves}(c)), which fuse manufacturers add to tune a fuse's medium- to long-term trip point, were already partly or fully molten. Their minimum melting current lies below $1.25\,I_\mathrm{n}$. Thus, they melt only after more than three hours~\cite{Kuehnel2020nh}. A NAYY\,4$\times$150~mm$^2$ feeder with a thermal rating of $I_\mathrm{z}=275$\,A~\cite{Thurner2018pandapower} may be protected by a fuse with $I_\mathrm{n}=250$\,A.
To be compliant with the standard, the fuse has to melt within 3\,h only at $1.6\,I_\mathrm{n}=400$\,A, which is 1.45 times the current-carrying capacity of the cable and about twice the cable's rated losses. At $1.25\,I_\mathrm{n}=312.5$\,A, which still stresses the cable with $1.14\,I_\mathrm{z}$, the fuse must not melt within 3\,h.

\begin{figure}[!t]\centering
\begin{tikzpicture}
\begin{axis}[
  width=\linewidth, height=5cm, xmin=17, xmax=31, ymin=0, ymax=185,
  xtick={18,21,24,27,30}, xticklabels={18:00,21:00,00:00,03:00,06:00},
  ylabel={Transformer load (kW)}, grid=major, grid style={gray!20}, tick label style={font=\scriptsize}, label style={font=\footnotesize},
  legend style={font=\scriptsize, draw=none, fill=white, fill opacity=0.85, text opacity=1, at={(0.99,0.62)}, anchor=east}, legend cell align=left]
  \draw[cRed, dashed, thick] (axis cs:17,160) -- (axis cs:31,160) node[pos=0.97, above, anchor=south east, font=\scriptsize] {160\,kVA rating};
  \addplot[cRed, very thick, fill=cRed!8] table[x=t, y=syn] {figures/data/herding.dat} \closedcycle; \addlegendentry{EVs start with tariff at 23:00}
  \addplot[cF1, thick, dashed] table[x=t, y=unc] {figures/data/herding.dat}; \addlegendentry{EVs charge on arrival}
  \addplot[gray, thick, dotted] table[x=t, y=base] {figures/data/herding.dat}; \addlegendentry{Households only}
\end{axis}
\end{tikzpicture}
\caption{Illustrative profiles of synchronised charging: transformer loading of 36 houses with twelve EVs (33\,\%) supplied by a 160\,kVA transformer. If all charging starts with a low tariff at 23:00, the load rises to about 160\,kW, which would be the full transformer rating here, and well above the evening peak. Charging on arrival would distribute the same energy.}
\label{fig:herding}
\end{figure}
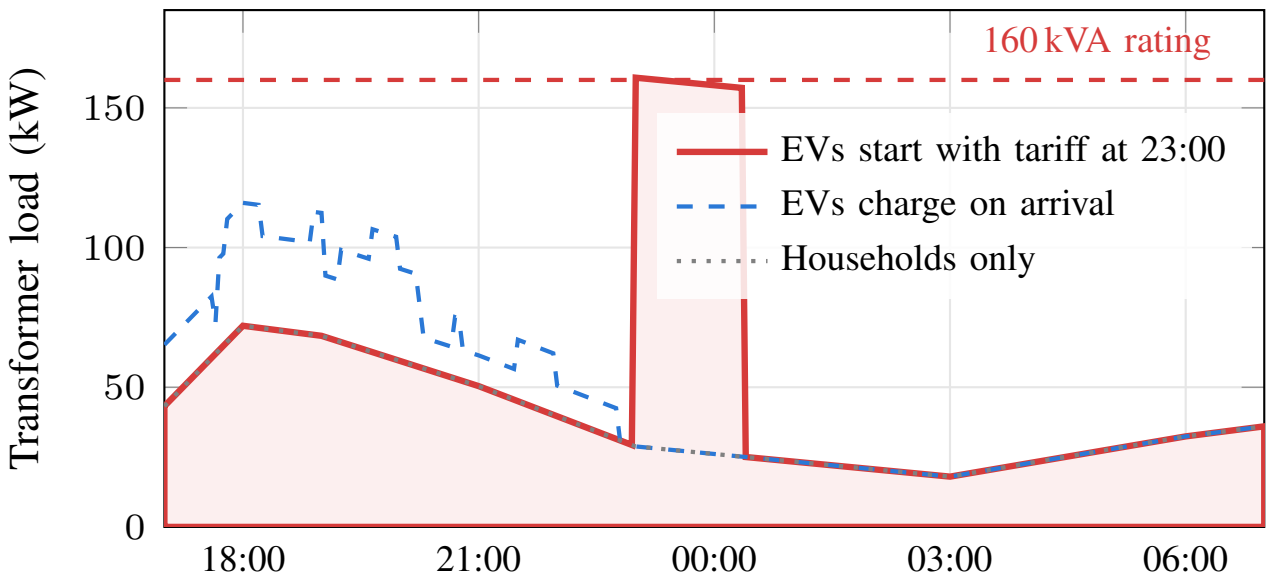

In the past when loads were diverse and not electronic, such overload cases were rare and most importantly in short peaks at best. Regular and long operation on the level of the thermal time constant of the cable in that range due to vehicle charging and heat pumps changes the situation fundamentally though. Daily evening charging and heat-pump operation (\cref{fig:herding}) will likely turn them into a recurring condition that degrades or damages the cable insulation and joints without any reaction of a fuse.

Sustained thermal stress also ages the fuse links themselves. At rated current and an ambient temperature of 25\,$^\circ$C, Kühnel reported for the fuse elements of the four designs about 110\,$^\circ$C to 145\,$^\circ$C \cite{Kuehnel2020nh}. At the interface between the tin solder and the copper element, inter-metallic layers (Cu$_3$Sn, Cu$_6$Sn$_5$) grew and reached thicknesses of about 30\,\textmu m to 210\,\textmu m within 10,000\,h at 140\,$^\circ$C to 210\,$^\circ$C (\cref{fig:fusecurves}(c)). These layers act as a barrier during an overload: after 5,000\,h at elevated element temperature, the melting time of one design at $1.6\,I_\mathrm{n}$ roughly doubled, and fuse elements aged at 160\,$^\circ$C interrupted the current only after the copper itself finally melted. Conversely, five of ten fuse links of another design operated prematurely after 2,300\,h to 3,000\,h at an element temperature of 210\,$^\circ$C. For two designs, Kühnel derived limit temperatures of the fuse element for long-term stable operation of 170\,$^\circ$C and 200\,$^\circ$C, 10\,K to 20\,K below the solidus temperature of the solder~\cite{Kuehnel2020nh}. Protection of cables against such moderate but repeated and long-term overload therefore at present depends on limiting the load, which Germany implemented through Section~14a EnWG and which other countries might monitor for their own further policies (\cref{sec:regulation}), and/or on measurement within the feeder.

\begin{figure*}[!t]\centering
\includegraphics[width=\textwidth]{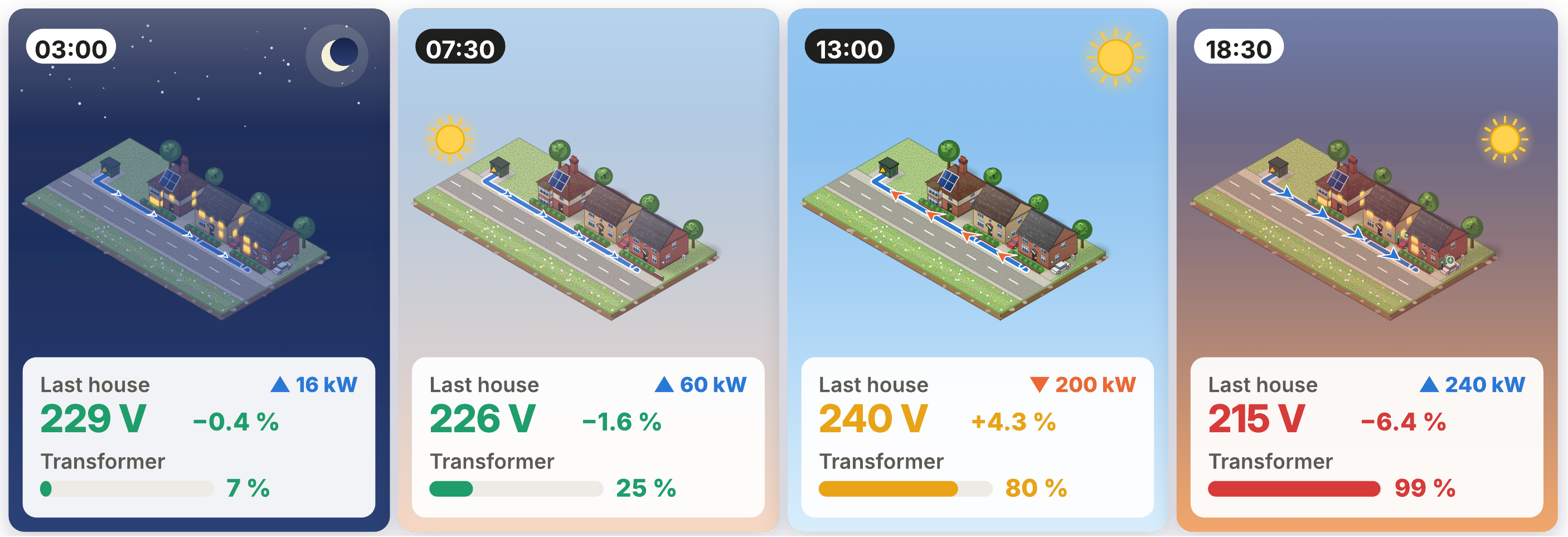}%
\caption{Daily operating points of a street of 40 houses supplied by a 250\,kVA transformer through two 500\,m feeders, with net power per house of 0.4\,kW, 1.5\,kW, --5\,kW, and 6\,kW at 3:00, 7:30, 13:00, and 18:30. Arrows indicate direction and magnitude of the power flow. The voltage at the last house varies between $+4.3\,\%$ and $-6.4\,\%$ relative to the load-free set point. The transformer loading (apparent power) varies between 80\,\% in reverse and 99\,\% in forward direction. Assumptions: 20 houses per feeder at equal spacing, NAYY\,4$\times$150\,mm$^2$, transformer with $u_\mathrm{kr}=4\,\%$ of which 1.1\,\% resistive, loads at power factor 0.97, PV at unity power factor.}
\label{fig:daynight}
\end{figure*}

\Cref{fig:daynight} shows the daily operating points of a street of 40 houses supplied by a 250\,kVA transformer through two 500\,m feeders. At midday, 200\,kW flow back through the transformer to medium voltage, which is then loaded to 80\,\% in reverse direction. The voltage at the last house rises by 4.3\,\%. In the evening, heat pumps and EV charging load the transformer to 99\,\% of its rating. The voltage at the last house falls by 6.4\,\%. With the transformer set to the nominal voltage, this drop would already violate the British lower limit of $-6\,\%$.

Beyond the weather, regional events and normal routine synchronise thermostatic loads. After an outage, all of them restart at once with depleted thermal storage, so that the restoring load can exceed the normal peak of the feeder (cold-load pickup)~\cite{Schneider2016clpu}. In an analysis of 337 British homes, heating demand rose steeply between 6 and 7 in the morning. The morning peak exceeded the evening peak mainly because heating started at about the same time in many homes~\cite{Hanmer2019routines}.

Time-variable tariffs may unintentionally reduce diversity further (\cref{sec:storage}). If the charging points or batteries of a street start at the beginning of a low-price period, they respond to the same signal at the same time. In the example of \cref{fig:herding}, twelve EVs in a street of 36 houses load a 160\,kVA transformer to its full rating at 23:00. This level exceeds the evening peak, for which the transformer was originally dimensioned. Charging on arrival would have distributed the same energy over several hours.

A real-life demonstration by researchers of the University of Strathclyde found that at electric-vehicle shares of only 20--30\,\%, uncoordinated smart charging creates demand peaks that exceed the conventional evening peak~\cite{Samende2025herding}. Early field data from San Diego show the effect at a single service transformer: where several neighbours charged electric cars on the same transformer, the peak demand reached up to nine times that of a single household. The utility replaced several transformers because of such clusters~\cite{INL2015sandiego}. A planning study for the Sacramento utility SMUD estimated that 93,000 EVs would overload about 1,000 service transformers, half of them on feeders of only 10\,\% of the substations~\cite{EPRI2021hotspots}. The British My Electric Avenue trial estimated that about 32\,\% of LV networks in Great Britain would require active intervention when 40--70\,\% of customers own an EV~\cite{EATech2015mea}.

Great Britain has meanwhile legislated against such synchronisation. Under the Electric Vehicles (Smart Charge Points) Regulations 2021, new private charging points must since 30 June 2022 have default charging hours outside the weekday peaks of 8--11\,h and 16--22\,h and apply a randomised start delay of up to 600\,s~\cite{UKSCP2021}. Planned Energy Smart Appliances Regulations are to extend comparable requirements, such as demand-side response and staggered restarts, to heat pumps and other electric heating by the end of 2027~\cite{DESNZ2026esa}.

\subsection{Phase unbalance and neutral current}

Almost all European LV networks are three-phase four-wire systems, e.g., phase conductors L1, L2, and L3 and the neutral N according to IEC~60445 (A, B, and C in North American practice). Still, many PV inverters, charging points, and appliances connect to a single phase, often the one the respective electrician unintentionally favours~\cite{Ma2020unbalance}. In Great Britain, where most houses have a single-phase supply~\cite{GTC2023service}, whole houses are distributed over the three phases. Unbalance obviously arises when their loads differ. In large condominium buildings that are often initially installed by the same electrician or rural areas with local electrician oligopolies, patterns can emerge.
The neutral current is the phasor sum of the phase currents (\cref{fig:pq}(b)).

Neutral current causes an additional voltage drop. For 9.2\,kW of PV at the end of 300\,m of NAYY\,4$\times$150\,mm$^2$, the voltage rise is a negligible 0.36\,\% if the power is distributed over three phases, but 2.1\,\% if it is connected to one phase. The single-phase current is three times the balanced phase current. The return path through the neutral doubles the loop resistance. German grid code therefore limits the unbalanced power per connection, e.g., home, to 4.6\,kVA~\cite{VDE4105}.

A broken neutral is particularly dangerous with the earthing arrangement of most British homes. Under protective multiple earthing (PME), the combined neutral and protective conductor (PEN) of the network also earths the installation. If this conductor breaks, for example after overheating by unbalanced currents, a dangerous voltage can appear between the earthed metal parts of the installation and true earth. A vehicle charged outdoors stands on true earth and would expose its user to this voltage. The British wiring regulations BS~7671 therefore allow a PME earth for an outdoor charging point only if the installation is balanced over three phases, has an earth electrode of very low resistance, or uses a device that detects the open PEN conductor and disconnects the vehicle~\cite{IET2020bs7671a1}. Many chargers integrate such detection by monitoring the supply voltage and disconnect within 5\,s if it leaves the range from 207\,V to 253\,V~\cite{IET2023opdd}. A weak feeder with a large voltage drop in the evening or a large voltage rise at midday can therefore disconnect chargers without any fault.

\subsection{Limited observability}\label{sec:observability}

At present, distribution networks are generally operated passively: they are dimensioned with planning values and safety margins and supervised by fuses. Currents, voltages, and conductor temperatures downstream, inside the grid are measured only in exceptional cases~\cite{Synwoldt2021}. Most LV networks are not monitored below the secondary substation. Many secondary substations are not monitored at all. The feeder fuse and current measurement only detects the total net current. Local generation in combination with loads can cause undetected and unprotected overload in the middle of a feeder  (\cref{sec:thermal}). Over-voltage is often detected only through customer complaints.

Great Britain has started to light up this blind spot. Since the price control period of 2023 to 2028 (RIIO-ED2), the network operators have had to perform the functions of a distribution system operator, including network visibility and the procurement of flexibility. Ofgem rewards their performance through a dedicated incentive~\cite{Ofgem2024dso}. UK Power Networks reported 11,768 active LV monitors for 2025/26. In the same year, SP Energy Networks contracted 185\,MW of flexibility and dispatched 3,196\,MWh~\cite{Ofgem2026dsoinc}. Measured LV data nevertheless remain incomplete. Some operators still use modelled values for parts of their LV networks~\cite{Ofgem2026dsoinc}.

Reinforcement cannot be targeted precisely without knowledge of where limits are violated. The established means of load control in continental Europe, audio-frequency or radio ripple control, i.e., boxes that respond collectively to signals provided by the grid operators, is one-directional and switches groups of storage heaters, water heaters, or heat pumps at scheduled times~\cite{Sillaber2016}. It provides no information about the state of the network. Great Britain used the comparable Radio Teleswitch Service, which has been phased out gradually since 2025~\cite{OfgemRTS}. 

Smart meters could provide such data, but their deployment differs widely. So does access to their data. In Great Britain, the suppliers install the meters and buy or rent them from meter asset providers~\cite{Ofgem2024smartcost}, whereas in Italy, France, and Spain the DSOs own the meters. In Germany, under the Metering Point Operation Act (Messstellenbetriebsgesetz, MsbG), the metering-point operator collects voltages and currents only on the network operator's order: quarter-hourly values transmitted once a day are a standard service, minute values a paid additional service for at most a quarter of the smart meters~\cite{MsbG}. Moreover, less than 6\,\% of German metering points had a smart meter gateway in June 2026~\cite{BNetzA2026smartmeter}, whereas Italy, Spain, France, Sweden, and the other Nordic countries have reached 80--100\,\%~\cite{ACER2025smartmeter}. In Great Britain, about 73\,\% of the domestic meters of large suppliers were smart in June 2026~\cite{DESNZ2026smartmeters}.
Estimating the state of an LV network from smart-meter voltages, with household loads replaced by estimates, required safety margins of about 1.5\,V and 40\,A in simulations and a field test~\cite{Brandalik2020se}. Voltage magnitudes alone sufficed to locate broken conductors, blown fuses, and swapped phases in a meshed network~\cite{Waeresch2018se}.
Few grid operators use state estimation, i.e., estimation of currents and/or voltages along feeders based on the sparse measurement data of their own sensors and smart meters in combination with accurate simulatable grid circuit models,  at this level so far~\cite{Primadianto2017dsse,deJongh2025dsse} and need to provide the exact network topology to the estimation~\cite{Tischbein2024topology}.

Methods developed for transmission grids estimate line parameters and errors through synchronised phasor measurements \cite{Pegoraro2022estimation}. Low-voltage grids do typically not provide such measurements \cite{deJongh2025dsse}. Converters connected to the grid but also electronic grid infrastructure could estimate the impedances very specifically and break it down into its components and contributors \cite{fang2020grid, Lu2025impedance}. 

\section{Converter Interaction, Power Quality, and Protection}\label{sec:converters}

The limits of \cref{sec:breaks} follow from the network impedance and the connected power. The mechanisms discussed in this section additionally depend on the dynamic properties of the converters (\cref{sec:change}) and on the fault current available in the network.

\subsection{Harmonics, supraharmonics, and flicker}

\emph{Harmonics and supraharmonics.} Power electronics often draw nonsinusoidal currents. Emission limits exist for harmonics up to 2\,kHz~\cite{IEC61000-3-2}, but devices up to 75\,W other than lighting are exempt, which also covers the widespread chargers of about 65\,W. Above 75\,W, the device class decides. Originally, every device whose input current had the pulse shape of a rectifier with smoothing capacitor fell into Class~D with limits proportional to its power. Since 2000, Class~D only covers personal computers, monitors, and television receivers~\cite{DBI2000harmonics}.

Most other devices, including multipurpose USB-C chargers, fall into Class~A, which specifies absolute currents per harmonic order, the same for every device from 75\,W up to 16\,A input current. A plain rectifier with a smoothing capacitor and the series impedance of its inrush limiter and EMI filter can therefore stay within these limits up to a few hundred watts at a power factor of only about 0.5--0.6, as a simple circuit simulation indicates, whereas it would exceed the Class~D limits severalfold.

Power-factor correction above 75\,W is therefore a design choice rather than an obligation for most devices. Teardowns of USB-C chargers of 100--150\,W show both: some have a boost PFC stage~\cite{ChargerLabAnker736,ChargerLabAnker747,ChargerLabXiaomi100,ChargerLabApple140}, others only a rectifier and bulk capacitors~\cite{ChargerLab100w,ChargerLabUgreen100}. Omitting the PFC stage saves its inductor, switch, and controller and thus volume as well as weight, which matters particularly in compact GaN chargers. Including it gives margin against the limits independent of the grid impedance and a regulated bulk voltage, which allows a smaller bulk capacitor and a resonant main converter optimised for one input voltage.

An explicit power-factor requirement, at least 0.9 at rated load, applies in the EU, through the Ecodesign Regulation (EU) No~617/2013, only to internal power supplies of 75\,W and above in desktop computers, but not to external power supplies~\cite{EU2013computers}. The cumulative effect of many small power supplies with similar distortion is significant. Many of them have no power-factor correction and share the same circuit topology. Typically, a capacitor sits behind a diode rectifier, which then draws current only in short pulses near the grid voltage peak. The third harmonics of these pulses add up as zero-sequence currents in the neutral conductor. Emission in the supraharmonic range from 2\,kHz to 150\,kHz has increased with the spread of power-electronic devices~\cite{Ronnberg2017supraharmonics}.

The electromagnetic emission of EV chargers depends strongly on their operating point \cite{Slangen2022supraharmonic}. Furthermore, several chargers can interact. The emission range typically overlaps the CENELEC-A band (3--95\,kHz), which the European Committee for Electrotechnical Standardization (CENELEC) defined for power-line communication, used among others by smart meters (\cref{fig:pq}(c)). Furthermore, interference with meter communication and interruptions of charging sessions have been reported. At three EV charging sites, charging was interrupted unintentionally although the voltage quality remained within normative limits~\cite{Streubel2022}. Field measurements of 14 heat pump models found considerable harmonic and supraharmonic current distortion in more than half and significant inrush currents in more than a quarter of them~\cite{Khokhlov2025heatpumps}.

AI computation systems, particularly on-premise AI that companies announced to install, could become a new source of flicker. Not only do such systems ramp up their power from standby to full load of kilowatts for a rack when an AI request arrives (training and inference). In synchronous training, all graphics processors furthermore tend to alternate between computation and communication, so that the power oscillates at about 0.2 to 3\,Hz~\cite{Choukse2025powerstab}. Vercellino et al. observed that a cluster of 16 four-GPU servers swung between about 12\,kW and 48\,kW \cite{Vercellino2026profiles}. Whereas the public discourse mostly discusses larger datacentres that are connected to higher voltage levels, in-house systems of companies, which feed from their normal grid connection, are not well monitored or studied but are likely to grow in the near future.

\subsection{Resonance and converter interaction}

\begin{figure*}[!t]\centering
\begin{subfigure}[b]{0.49\textwidth}\centering
\includegraphics[width=\linewidth]{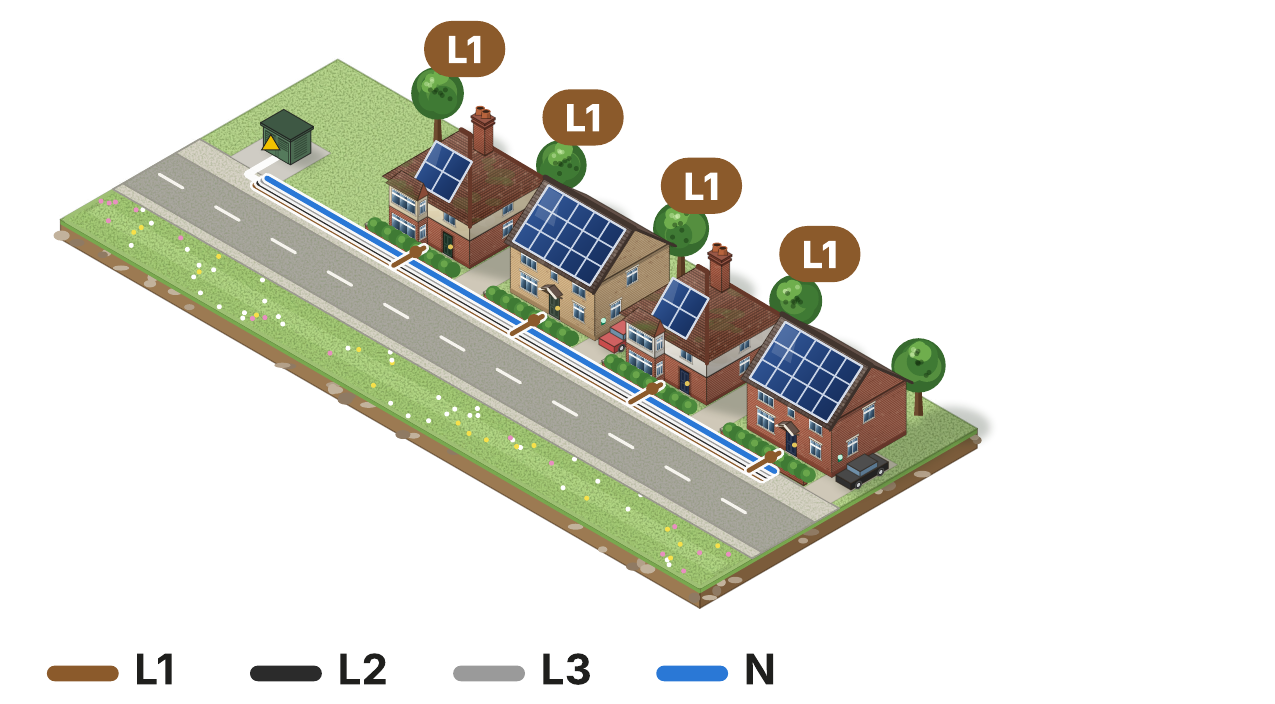}%
\caption{Single-phase devices concentrated on L1}
\end{subfigure}\hfill
\begin{subfigure}[b]{0.49\textwidth}\centering
\begin{tikzpicture}[font=\scriptsize, >=latex]
  \fill[gray!8] (0,0) circle (1.9);
  \draw[->, line width=1.6pt, cL1] (0,0) -- (90:1.6) node[above] {$\underline{I}_{\mathrm{L1}}=40$\,A};
  \draw[->, line width=1.6pt, cL2] (0,0) -- (-30:0.4) node[right] {L2};
  \draw[->, line width=1.6pt, cL3] (0,0) -- (210:0.4) node[left] {L3};
  \draw[->, line width=1.3pt, cF1, dashed] (0.18,0) -- (0.18,1.2) node[right, midway] {$\underline{I}_{\mathrm{N}}=30$\,A};
  \begin{scope}[xshift=2.6cm, yshift=-1.1cm]
    \node[anchor=west, font=\scriptsize\bfseries] at (0,2.75) {9.2\,kW PV, 300\,m NAYY 4$\times$150};
    \node[anchor=west] at (0,2.25) {spread on three phases};
    \fill[cGreen] (0,1.75) rectangle (0.36*1.6,2.0); \node[anchor=west, text=cGreen, font=\scriptsize\bfseries] at (0.36*1.6+0.05,1.88) {+0.36\,\%};
    \node[anchor=west] at (0,1.35) {all on L1};
    \fill[cRed] (0,0.85) rectangle (2.15*1.6,1.1); \node[anchor=west, text=cRed, font=\scriptsize\bfseries] at (2.15*1.6+0.05,0.98) {+2.1\,\%};
    \node[anchor=west, text=cRed, font=\footnotesize\bfseries] at (0,0.35) {six times the rise};
  \end{scope}
\end{tikzpicture}
\caption{Phase and neutral currents, voltage rise}
\end{subfigure}\\[4pt]
\begin{subfigure}[b]{0.49\textwidth}\centering
\begin{tikzpicture}
\begin{semilogxaxis}[
  width=\linewidth, height=4.6cm, xmin=2, xmax=150, ymin=40, ymax=120,
  xtick={2,5,10,20,50,100,150}, xticklabels={2,5,10,20,50,100,150},
  xlabel={Frequency (kHz)}, ylabel={Level (dB\textmu{}V)}, grid=major, grid style={gray!20}, tick label style={font=\scriptsize}, label style={font=\footnotesize}]
  \fill[cF1!10] (axis cs:3,40) rectangle (axis cs:95,120);
  \node[cF1, font=\scriptsize\bfseries] at (axis cs:12,113) {PLC band (CENELEC A)};
  \addplot[cF2, thick, fill=cF2!15] table[x=f, y=dB] {figures/data/spectrum.dat} \closedcycle;
  \draw[cF1, line width=2pt] (axis cs:35,80) -- (axis cs:91,80) node[pos=0.5, above, font=\scriptsize] {meter signal};
  \node[cF2, font=\scriptsize\bfseries, fill=white, inner sep=1pt] at (axis cs:16,98) {EV charger};
\end{semilogxaxis}
\end{tikzpicture}
\caption{Supraharmonics and smart-meter communication}
\end{subfigure}\hfill
\begin{subfigure}[b]{0.49\textwidth}\centering
\begin{tikzpicture}
\begin{loglogaxis}[
  width=\linewidth, height=4.6cm, xmin=100, xmax=5000, ymin=0.01, ymax=30,
  xtick={100,200,500,1000,2000,5000}, xticklabels={100,200,500,1k,2k,5k},
  ytick={0.01,0.1,1,10}, yticklabels={0.01,0.1,1,10}, xlabel={Frequency (Hz)}, ylabel={$|Z|$ ($\Omega$)}, grid=major, grid style={gray!20}, tick label style={font=\scriptsize}, label style={font=\footnotesize}]
  \fill[cMV!8] (axis cs:100,0.01) rectangle (axis cs:1000,30);
  \node[cMV, font=\scriptsize\bfseries, anchor=west] at (axis cs:105,0.025) {inverter control range};
  \addplot[gray!60, very thick] table[x=f, y=z5] {figures/data/resonance.dat};
  \addplot[cF1, very thick] table[x=f, y=z20] {figures/data/resonance.dat};
  \addplot[cRed, very thick] table[x=f, y=z50] {figures/data/resonance.dat};
  \node[gray, font=\scriptsize\bfseries, anchor=south west] at (axis cs:1350,13) {5 inverters};
  \node[cF1, font=\scriptsize\bfseries, anchor=south] at (axis cs:650,13) {20};
  \node[cRed, font=\scriptsize\bfseries, anchor=south east] at (axis cs:400,9) {50};
  \draw[black, thick] (axis cs:250,0.01) -- (axis cs:250,0.016);
\draw[black, thick] (axis cs:350,0.01) -- (axis cs:350,0.016);
\draw[black, thick] (axis cs:550,0.01) -- (axis cs:550,0.016);
\draw[black, thick] (axis cs:650,0.01) -- (axis cs:650,0.016);
\end{loglogaxis}
\end{tikzpicture}
\caption{Resonance frequency versus number of inverters}
\end{subfigure}
\caption{Illustrative example of unbalance and power quality. (a,b)~With 40\,A, 10\,A, and 10\,A in the three phases, the neutral carries 30\,A. The same PV power causes about six times the voltage rise when connected to one phase. (c)~EV chargers and PV inverters emit in the 2--150\,kHz range, which overlaps the band used by power-line communication of smart meters in France, Italy, and Spain (spectrum illustrative). British and German smart meters communicate by radio, mostly cellular, instead. (d)~Network inductance (0.3\,mH) with the filter capacitors of $N$ inverters (10\,\textmu{}F each), \cref{eq:fres}: the resonance frequency decreases from about 1.3\,kHz for five inverters to about 410\,Hz for 50, into the control bandwidth of the inverters and the range of the 5th to 13th harmonics (tick marks).}
\label{fig:pq}
\end{figure*}

\emph{Filter resonance.} Most inverters use second-order inductor--capacitor--inductor (LCL) filters to attenuate switching harmonics. The filter capacitances of $N$ inverters connected in parallel form a resonant circuit with the network inductance $L_\mathrm{g}$, whose resonance frequency is approximately
\begin{equation}
  f_\mathrm{r} \approx \frac{1}{2\pi\sqrt{L_\mathrm{g}\,N\,C_\mathrm{f}}}
  \label{eq:fres}
\end{equation}
for a filter capacitance $C_\mathrm{f}$ per inverter. As more inverters are connected, $f_\mathrm{r}$ decreases. In the example of \cref{fig:pq}(d), the resonance drops from about 1.3\,kHz for five to about 410\,Hz for 50 inverters. It can then coincide with low-order harmonics and fall within the bandwidth of the inverter current controllers. Harmonic interaction between a large number of PV inverters and the network was analysed two decades ago for an existing residential network with high PV penetration~\cite{Enslin2004harmonic}. Measurements have documented such harmonic instabilities of single-phase PV inverters in public LV networks~\cite{Kaufhold2025harmonic}. The mechanism has been analysed systematically~\cite{Wang2019harmonic}. The impedance-based stability criterion provides a practical assessment method~\cite{Sun2011impedance}.

\emph{Interaction of converters through the grid impedance.} \Cref{fig:weakgrid}(a) shows two battery inverters connected to the same weak feeder. Each has an LCL filter and control loops that were designed for a stiff grid. Two effects couple them to the network and to each other. First, the controllers interact through the shared grid impedance (\cref{sec:change}). A change of current in one inverter changes the voltage at the point of common coupling (PCC). Now, the other inverter, which regulates its power, adjusts its own current in response to reach its set power. Second, the grid inductance $L_\mathrm{g}$ adds to the grid-side inductance $L_{\mathrm{f},2}$ of each filter. With the converter-side inductance $L_{\mathrm{f},1}$ and the filter capacitance $C_\mathrm{f}$, the resonance frequency of the filter
\begin{equation}
  f_\mathrm{r} = \frac{1}{2\pi}\sqrt{\frac{L_{\mathrm{f},1} + L_{\mathrm{f},2} + L_\mathrm{g}}{L_{\mathrm{f},1}\,(L_{\mathrm{f},2} + L_\mathrm{g})\,C_\mathrm{f}}}
  \label{eq:lcl}
\end{equation}
decreases with increasing $L_\mathrm{g}$ towards $1/(2\pi\sqrt{L_{\mathrm{f},1} C_\mathrm{f}})$. The grid inductance is largest on overhead lines and close to the transformer, whose leakage inductance dominates the impedance there (\cref{tab:lines}). Once the resonance falls within the bandwidth of the current controller, the control can become unstable.

\Cref{fig:weakgrid}(b) presents a recording of a three-phase battery converter at a weak connection operated in Southern Europe. Because of the high source impedance, the converter's own current distorts the grid voltage noticeably, so that the current controller has difficulty producing sinusoidal currents. The source impedance also appears sufficiently inductive to shift the filter resonance towards the control bandwidth. After about 60\,ms, the control loses stability within roughly one cycle. The phase currents oscillate with growing amplitude, the neutral current reaches about 160\,A, and the over-current protection shuts the converter down.

\begin{figure*}[!t]\centering
\begin{subfigure}[b]{\textwidth}\raggedright
\providecommand{\wgwidth}{472.85pt}\hspace*{32.65pt}\resizebox{\wgwidth}{!}{\input{figures/tikz/weakgrid_setup.tex}}\par\centering
\caption{Two battery inverters with LCL filters at a weak feeder, where the grid impedance can shift the filter resonance into the controller's bandwidth (particularly for overhead lines and close to the transformer with its leakage inductance) and which interact through the grid impedance where one converter can change the voltage of the other one with its current.}
\end{subfigure}\\[6pt]
\begin{subfigure}[b]{\textwidth}\raggedright
\providecommand{\wgwidth}{472.85pt}\hspace*{32.65pt}\begin{tikzpicture}[trim axis left, trim axis right]
\pgfplotsset{wg/.style={scale only axis, width=\wgwidth, height=2.45cm, xmin=0, xmax=88.6,
  grid=major, grid style={gray!18}, tick label style={font=\scriptsize}, label style={font=\footnotesize},
  xtick={0,10,...,80}, unbounded coords=jump}}
\begin{axis}[wg, name=v, ymin=-500, ymax=500, ytick={-400,-200,0,200,400}, ylabel={Voltage (V)}, xticklabels={},
  legend style={font=\scriptsize, draw=none, fill=none, legend columns=-1, at={(0.5,1.03)}, anchor=south, /tikz/every even column/.append style={column sep=8pt}}, legend cell align=left]
  \fill[cRed!7] (axis cs:60,-500) rectangle (axis cs:71.5,500);
  \addplot[cL1, thick] table[x=t, y=v1] {figures/data/weakgrid_v.dat}; \addlegendentry{L1}
  \addplot[cL2, thick] table[x=t, y=v2] {figures/data/weakgrid_v.dat}; \addlegendentry{L2}
  \addplot[cL3, thick] table[x=t, y=v3] {figures/data/weakgrid_v.dat}; \addlegendentry{L3}
  \addplot[cF1, thick] table[x=t, y=vn] {figures/data/weakgrid_v.dat}; \addlegendentry{N}
  \draw[cRed, dashed, thick] (axis cs:71.5,-500) -- (axis cs:71.5,500);
\end{axis}
\begin{axis}[wg, at={(v.south west)}, anchor=north west, yshift=-0.25cm, ymin=-100, ymax=200, ytick={-100,-50,0,50,100,150,200}, ylabel={Current (A)}, xlabel={Time (ms)}]
  \fill[cRed!7] (axis cs:60,-100) rectangle (axis cs:71.5,200);
  \addplot[cL1, thick] table[x=t, y=i1] {figures/data/weakgrid_i.dat};
  \addplot[cL2, thick] table[x=t, y=i2] {figures/data/weakgrid_i.dat};
  \addplot[cL3, thick] table[x=t, y=i3] {figures/data/weakgrid_i.dat};
  \addplot[cF1, thick] table[x=t, y=in] {figures/data/weakgrid_i.dat};
  \draw[cRed, dashed, thick] (axis cs:71.5,-100) -- (axis cs:71.5,200);
  \node[font=\scriptsize, cRed, anchor=north west, align=left, fill=white, fill opacity=.85, text opacity=1, inner sep=1.5pt] at (axis cs:73,195) {overcurrent\\protection trips};
  \node[font=\scriptsize, cRed!80!black, anchor=north] at (axis cs:65.7,195) {unstable};
\end{axis}
\end{tikzpicture}\par\centering
\caption{Measured loss of stability of a three-phase battery converter at a weak connection}
\end{subfigure}
\caption{Converters at a weak feeder. (a)~Two battery inverters share the grid impedance of an overhead line and the transformer ($L_\mathrm{g}$, $R_\mathrm{g}$). Their controllers couple through the voltage drop across this impedance. The reactive part of the grid impedance $L_\mathrm{g}$ adds to the grid-side filter inductance $L_{\mathrm{f},2}$ and lowers the filter resonance, \cref{eq:lcl}. Voltages are measured on both sides of $L_{\mathrm{f},2}$ and currents at the converter-side inductance $L_{\mathrm{f},1}$ of Converter~1. (b)~Recording of grid voltages and currents at a weak LV connection: the voltage is distorted by the converter's own current and changes transiently. From about 60\,ms on (shaded), the current control becomes unstable. The over-current protection trips at about 72\,ms to prevent damage. In contrast to common beliefs, the battery storage was not able to provide any useful service to the feeder, rather the opposite.}
\label{fig:weakgrid}
\end{figure*}

\subsection{Protection with low fault current}

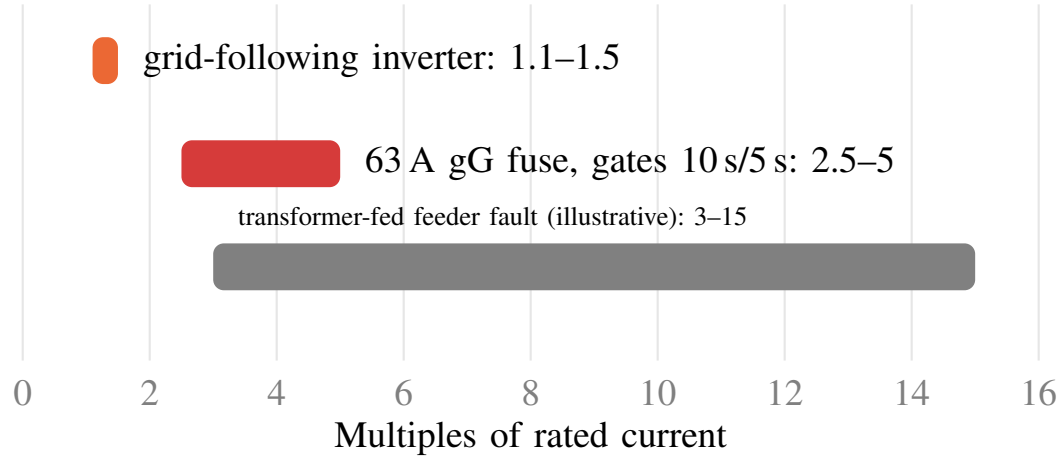
\begin{figure}[!t]\centering
\begin{tikzpicture}[x=0.42cm, y=0.62cm, font=\scriptsize]
  \foreach \v in {0,2,...,16} {\draw[gray!20] (\v,-0.4) -- (\v,3.4); \node[below, gray] at (\v,-0.4) {\v};}
  \node[below=8pt] at (8,-0.4) {Multiples of rated current};
  \fill[cF2, rounded corners=2pt] (1.1,2.55) rectangle (1.5,3.05); \node[anchor=west] at (1.6,2.8) {grid-following inverter: 1.1--1.5};
  \fill[cRed, rounded corners=2pt] (2.5,1.45) rectangle (5,1.95); \node[anchor=west] at (5.1,1.7) {63\,A gG fuse, gates 10\,s/5\,s: 2.5--5};
  \fill[gray, rounded corners=2pt] (3,0.35) rectangle (15,0.85); \node[anchor=west, font=\tiny] at (3.1,1.12) {transformer-fed feeder fault (illustrative): 3--15};
\end{tikzpicture}
\caption{Fault current in multiples of rated current. Grid-following inverters contribute about 1.1--1.5 times their rated current~\cite{Tuladhar2019impact}, whereas a 63\,A gG fuse is guaranteed to melt within 5\,s only above about 5 times its rated current and need not melt within 10\,s below about 2.5 times~\cite{IEC60269}. The range of transformer-fed faults is illustrative and depends on feeder length and cross section.}
\label{fig:faultcurrent}
\end{figure}

Fuses and over-current relays need a fault current well above the load current. According to the time--current gates of IEC~60269, a 63\,A general-purpose gG fuse need not melt within 10\,s below about 2.5 times its rated current and is only guaranteed to melt within 5\,s above about five times its rated current~\cite{IEC60269}. The pick-up current of over-current relays must exceed the maximum load current. For inverter fault currents that hardly exceed 1.1\,p.u., this margin vanishes~\cite{Tuladhar2019impact}. A transformer-fed fault provides such excess currents according to \cref{eq:ik}. Inverters do not (\cref{fig:faultcurrent}). Instead, they limit their current within microseconds to milliseconds, long before a fuse responds (\cref{tab:timescales}).
Fuses in converter-dominated low-voltage grids therefore have two limitations. They need a fault current that inverters cannot supply. To sustained moderate overload they respond only after hours or not at all (\cref{sec:thermal}).

\begin{figure*}[!t]\centering
\includegraphics[width=\textwidth]{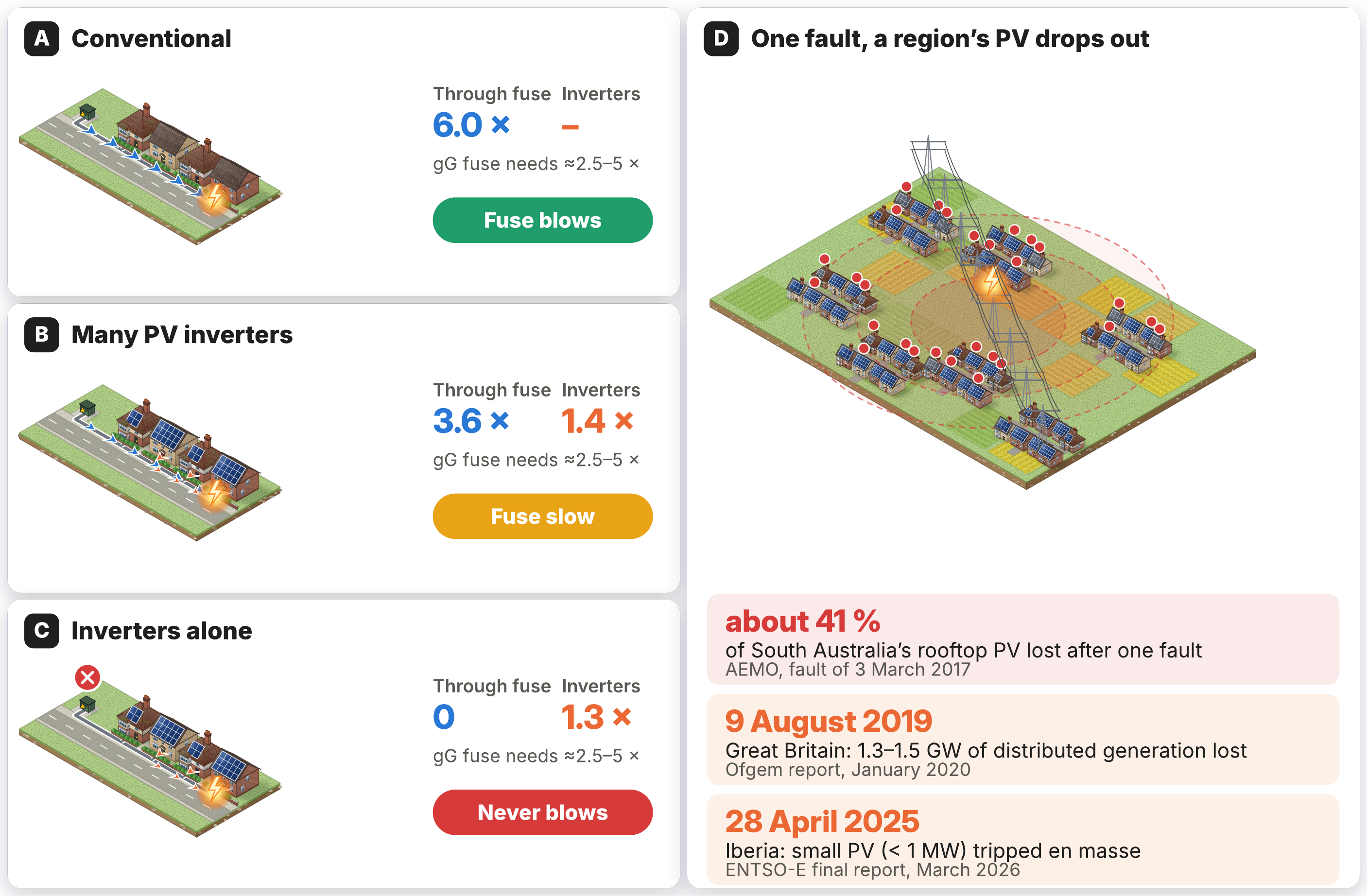}%
\caption{Faults in networks with a high share of inverters. (a)~Conventional feeder: the transformer supplies several times rated current through the feeder fuse. (b)~Inverters near the fault supply part of the current. the feeder fuse carries less current and operates later (protection blinding). (c)~Inverters alone supply only 1.1--1.5 times their rated current. (d)~A transmission fault causes a voltage dip over a wide area. Inverters without adequate ride-through capability disconnect simultaneously, as in South Australia (2017), Great Britain (2019), and the Iberian Peninsula (2025).}
\label{fig:faults}
\end{figure*}

Three cases can be distinguished (\cref{fig:faults}(a)--(c)). In a conventional feeder, the transformer supplies the entire fault current through the feeder fuse. If inverters are connected between the feeder head and the fault, they supply part of the fault current, which then does not pass the feeder fuse. The fuse opens later or not at all (protection blinding). If the upstream supply is lost, a section supplied only by inverters may not provide sufficient current to operate any fuse. Anti-islanding requirements are intended to disconnect the inverters in this case.

\subsection{Simultaneous disconnection}

Inverters must disconnect when the voltage leaves a specified range longer than a predefined duration, primarily to protect equipment and personnel. A fault in the transmission system is typically cleared within about 0.1\,s, but the associated voltage dip extends over a wide area. Inverters without so-called fault ride-through capability tend to disconnect in response to the dip simultaneously. The consequently lost generation appears as additional load for the bulk system (\cref{fig:faults}(d)).
Conventional power plants \textit{ride through} such voltage dips and keep injecting power, whereas inverters as those of solar systems initially could not. More recent device technology has the capability. The European \textit{Requirements for Generators}, which also Great Britain follows, requires fault ride-through only from large units (Type~B units, > 1\,MW in GB), so that practically all rooftop PV is exempt~\cite{NGESO2018rfg}. Germany has required it for all generators and storage systems since 2018~\cite{VDE4105}, Australia for new inverters since 2021, and South Australia already before \cite{ASNZS4777,SA2020vdrt}.
In the USA, IEEE~1547-2018 defines ride-through categories, but the individual states have to mandate their use and only some, such as California, have done so by now \cite{IEEE1547,IREC2026tracker,CPUC2014D1412035}.
After a transmission fault in South Australia on 3 March 2017, i.e., before the introduction of fault-ride-through requirements, about 40\,\% (35--47\,\%) of the distributed PV systems in the state disconnected or stopped their output \cite{AEMO2021behaviour}.

In California, Southern California Edison estimated from the increase in net load that about 145\,MW of distributed energy resources ceased to feed in after a transmission fault on 24 June 2021, and about 46\,MW in each of two further events that summer. The estimates are approximate, since the aggregate response of distributed resources cannot be measured directly~\cite{NERC2022california}. In another event in the western United States, at least 300\,MW of distributed generation tripped after faults on 500\,kV lines, together with about 1,300\,MW of voltage-sensitive load. The North American Electric Reliability Corporation (NERC) noted that older inverters without ride-through capability contributed to the loss~\cite{NERC2023lessons}. 

In Great Britain, a lightning strike on a transmission line on 9 August 2019 led to the loss of an estimated 1.3--1.5\,GW of distributed generation, partly through loss-of-mains protection. The subsequent low-frequency demand disconnection interrupted the supply of 1.15 million customers~\cite{Ofgem2020august}. In response, the British network operators ran the \textit{Accelerated Loss of Mains Change Programme}, which by August 2022 removed vector-shift protection and set the rate-of-change-of-frequency protection of existing distributed generators to 1\,Hz/s~\cite{ENWL2022alomcp}. Like the German 50.2\,Hz retrofit (\cref{sec:reactive}) and the firmware updates in Hawaii (\cref{sec:regulation}), it changed the settings of an installed fleet retroactively.

During the Iberian blackout of 28 April 2025, rooftop PV systems below 1\,MW, which are largely unmonitored, tripped on over-voltage protection and contributed to a rise of the net load in the distribution grids of about 317\,MW. The final report recommends high-voltage ride-through requirements for small PV and load-shedding schemes that do not disconnect distributed generation~\cite{ENTSOE2026iberia}. Such requirements apply only to new devices, however, whereas most installed systems use legacy devices that predate them and are here to stay until they eventually fail as they justifiably need to earn their own capital cost (\cref{sec:change}).

\section{Regulatory Responses}\label{sec:regulation}

\begin{figure*}[!t]\centering
\includegraphics[width=\textwidth]{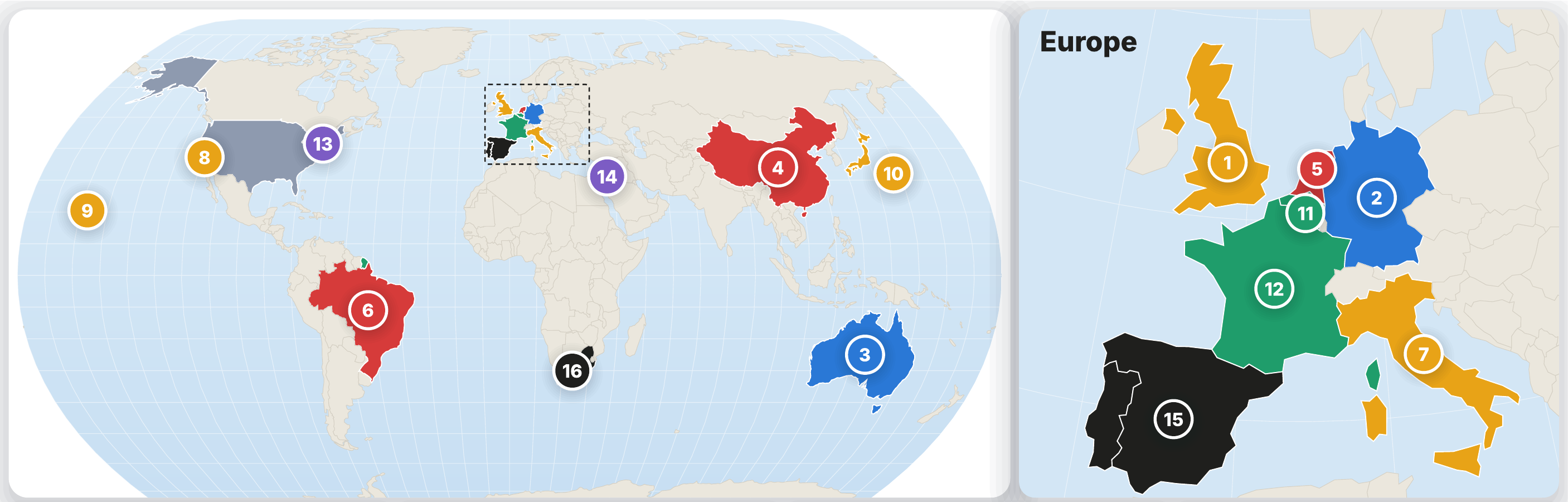}%
\caption{Regulatory and operational responses to the limits of LV networks. Colours and numbers refer to \cref{tab:levers}: control of connected devices (blue), rationing of connections (red), fixed local limits and device requirements (amber), price signals (green), operational emergency measures (purple), and events or largely unmanaged growth of rooftop PV (black). For the USA, which has several entries, only the numbers are coloured. Great Britain (1) has entries in Groups C and D. Map: Natural Earth.}
\label{fig:world}
\end{figure*}

\begin{figure*}[!t]\centering
\input{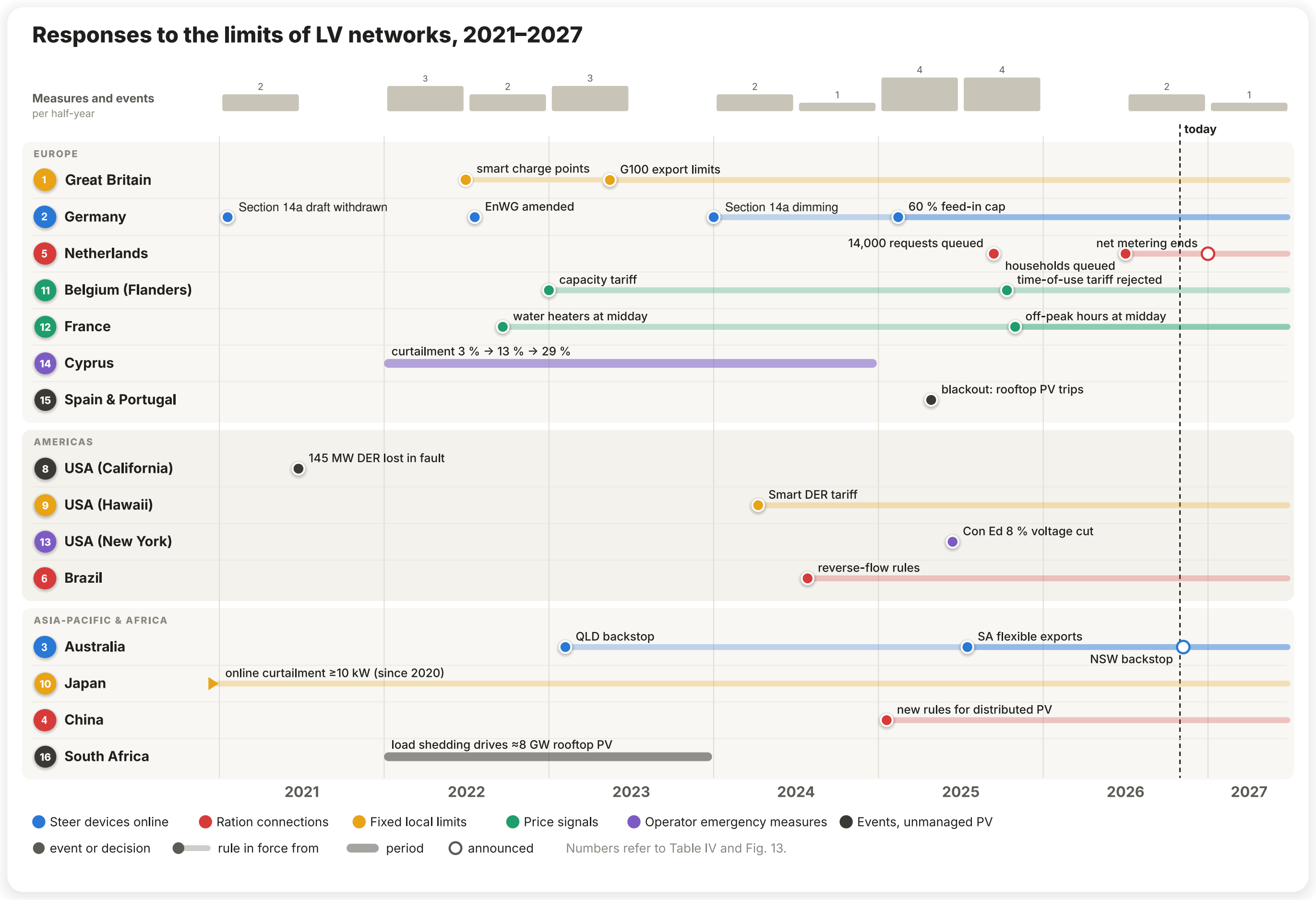}
\caption{Chronology of regulatory and operational measures, 2021--2027. QLD: Queensland; SA: South Australia; NSW: New South Wales; EnWG: German Energy Industry Act; REN: normative resolution of the Brazilian regulator ANEEL.}
\label{fig:timeline}
\end{figure*}

Regulatory measures indicate where physical limits are binding. Rules that restrict connections or permit network operators to curtail customer devices impose costs on customers and are adopted mainly where the alternatives are considered worse. \Cref{fig:world} and \cref{tab:levers} summarise the measures adopted in several countries, grouped by type. \Cref{fig:timeline} outlines them on their timeline.

\begin{table}[!t]\centering
\caption{Regulatory and operational measures (status 2026)}
\label{tab:levers}
\footnotesize
\begin{tabular}{@{}p{0.06\columnwidth}p{0.22\columnwidth}p{0.64\columnwidth}@{}}
\toprule
& Country & Measure \\ \midrule
\multicolumn{3}{@{}l}{\textit{A. Control of connected devices}} \\
2 & Germany & Section~14a EnWG: heat pumps, charging points, and storage may be limited to $\ge$4.2\,kW; connection cannot be refused~\cite{BNetzA2023par14a}. New PV $\ge$7\,kWp must be remotely controllable (smart meter gateway plus control box); new PV $<$100\,kWp without smart meter gateway may feed in at most 60\,\% of its module power~\cite{Solarspitzen2025}. \\
3 & Australia & Dynamic export limits up to 10\,kW per phase in South Australia, since adopted in Queensland and Victoria~\cite{SAPN2023flexible,SolarQuotes2024vic}; emergency backstop for rooftop PV in South Australia (2020), Western Australia (2022), Queensland (2023), Victoria (2024), and New South Wales (from late 2026)~\cite{SAPN2020smarter,WA2022esm,Energex2023backstop,VIC2024backstop,NSW2026backstop}. \\
\multicolumn{3}{@{}l}{\textit{B. Rationing of connections}} \\
4 & China & Many counties without remaining capacity for distributed PV (e.g., all counties of Hebei)~\cite{WRI2025china}; new management measures for distributed PV since January 2025~\cite{NEA2025measures}. \\
5 & Netherlands & Waiting lists with priorities set by the regulator ACM; about 14,000 requests for consumption capacity queued at regional DSOs in 2025~\cite{NBNL2025wachtrij}; households included from 1~July 2026~\cite{Netbeheer2026congestion}. \\
6 & Brazil & Law 14,300/2022 on distributed generation; reverse-flow assessment before connection regulated by ANEEL REN 1,098/2024~\cite{ANEEL2024ren1098,Cenario2025fluxo}. \\
\multicolumn{3}{@{}l}{\textit{C. Fixed local limits and device requirements}} \\
1 & Great Britain & Connect and notify for one heat pump ($\le$32\,A) or charging point within the existing service fuse and $\le$60\,A per phase; otherwise prior application~\cite{ENA2023connect}. Export limitation according to G100~\cite{ENAG100}. Smart charging points with off-peak default hours since 2022~\cite{UKSCP2021}. No direct control of devices by the network operator; licensing of third-party load controllers planned from 2028~\cite{Gowling2026loadcontrol}. \\
7 & Italy & Standard contractual limit, e.g., 3\,kW, enforced by the meter~\cite{ARERA2020ev}. \\
8 & USA (California) & Rule~21: mandatory smart-inverter functions including volt--var~\cite{CPUCrule21}. \\
9 & USA (Hawaii) & Mandatory smart-inverter functions and over-voltage tests; feeder PV limit raised from 120\,\% to 250\,\% of daytime minimum load~\cite{Hoke2023der}. \\
10 & Japan & Voltage band of $(101\pm6)$\,V; LV PV with fixed $\cos\varphi=0.95$ as standard and automatic voltage-rise suppression; online curtailment of new PV $\ge$10\,kW~\cite{OCCTO2021pf,TEPCO2025curtail}. \\
\multicolumn{3}{@{}l}{\textit{D. Price signals}} \\
1 & Great Britain & Demand Flexibility Service for reductions at times of national system stress~\cite{NESO2025dfs}; settlement in half-hour periods for all customers~\cite{Ofgem2026mhhs}; distribution charges in fixed regional time bands without local grid state~\cite{Ofgem2019TCR}. \\
11 & Belgium (Flanders) & Capacity tariff based on the highest monthly 15-minute peak since 2023; time-of-use network tariffs rejected in 2025~\cite{VREG2025capacity}. \\
12 & France & Off-peak hours of about 11 of the 14.5~million households with an off-peak tariff partly moved to midday, 2025--2027~\cite{CRE2025hphc}. \\
\multicolumn{3}{@{}l}{\textit{E. Operational emergency measures}} \\
13 & USA (New York) & Con Edison reduced the voltage by 8\,\% in parts of Queens and Brooklyn during the June 2025 heat wave~\cite{ConEd2025voltage}. \\
14 & Cyprus & Rotating remote curtailment of residential PV; 29\,\% of renewable energy curtailed in 2024~\cite{PVmag2025cyprus,CyprusMail2025}. \\
\multicolumn{3}{@{}l}{\textit{F. Events and largely unmanaged growth}} \\
15 & Spain, Portugal & Blackout of 28 April 2025; rooftop PV tripped on over-voltage~\cite{ENTSOE2026iberia}. \\
16 & South Africa & About 8\,GW of rooftop PV, built mainly during load shedding; many systems unregistered~\cite{EngNews2026sa,Energize2026sseg}. \\ \bottomrule
\end{tabular}
\end{table}

\subsection{Control of connected devices}
As already indicated throughout the text, Section~14a of the German Energy Industry Act (EnWG) is the most extensive example.
 Utility control of residential devices is not new, however. Southern California Edison tested direct control of air conditioners from 1976 on and turned off about 100,000 residential air conditioners at intervals during peaks~\cite{Strickler1988cycling}. In 1983, it extended the programme system-wide. Such programmes are voluntary, whereas German Section~14a applies to all new controllable devices.
The political capital needed to set it up demonstrates the severity of the problems in the distribution grid. A first draft of January 2021, which would have allowed network operators to switch off heat pumps, air conditioners, battery storage, and charging points, was withdrawn after public uproar. The law was amended in July 2022. The Federal Network Agency (BNetzA) issued the implementing determination on 27 November 2023, in effect only weeks later \cite{BNetzA2023par14a}.

Under Section~14a EnWG, network operators may no longer refuse the connection of a heat pump or charging point on the grounds of congestion, but they may limit such devices to a guaranteed minimum of 4.2\,kW (higher for large heat pumps). In return, the customer pays reduced network charges. The regulation thus replaces the rationing of connections by the control of operation.
Since fuses tolerate moderate overload of a cable for hours (\cref{sec:thermal}), such interventions are at present the only operational means by which a distribution system operator can keep cables within their thermal rating once the diversity of conventional loads gives way to a large number of heat pumps and charging points.
Since 25 February 2025, new PV systems of 7\,kWp and above must be remotely controllable through a smart meter gateway in combination with a control box. New systems below 100\,kWp without a smart meter gateway, including those still waiting for one, may feed in at most 60\,\% of their module rating~\cite[§~9 EEG]{Solarspitzen2025}.

In South Australia, participating customers receive a dynamic operating envelope. This dynamic operating envelope is an export limit of up to 10\,kW per phase that the network operator adjusts to the prevailing network conditions (fallback of 1.5\,kW per phase) \cite{SAPN2023flexible}. Customers who do not take part receive a fixed export limit of 1.5\,kW per phase, on some single-wire earth-return lines zero. Since July 2023, new inverters must support the scheme, which has been available statewide since June 2025. More than 88\,\% of the eligible customers participate \cite{SolarQuotes2025sapn}. Other states have adopted the concept. Queensland's network operators introduced flexible exports in 2023, and in Victoria, new inverters installed under the state's rebate programme must support them since 1 March 2024~\cite{SolarQuotes2024vic}. Several Australian states additionally require an emergency backstop, which allows remote curtailment of rooftop PV when system stability requires it. It applies to new systems in South Australia since September 2020 and in Western Australia since February 2022, there initially up to 5\,kW and since May 2026 up to 30\,kVA. Queensland followed in February 2023 for systems of 10\,kVA and above, Victoria in October 2024 for systems up to 200\,kW, and New South Wales follows from late 2026 on~\cite{SAPN2020smarter,WA2022esm,Energex2023backstop,VIC2024backstop,NSW2026backstop}.

\subsection{Rationing of connections}
In the Netherlands, the national capacity map shows large areas in which new connections are subject to waiting lists. In September 2025, about 14,000 requests for consumption capacity were queued at the regional DSOs~\cite{NBNL2025wachtrij}. Households have been included in the queues since 1~July 2026. Priorities are set by the framework of the regulator ACM~\cite{Netbeheer2026congestion}. From 2027 on, net metering (\textit{salderingsregeling}) will also not be available anymore \cite{SolarMag2026nl}.

In China, grid capacity for distributed PV is assessed per county. A 2025 study found that about 14\,\% of the counties of Zhejiang, 27\,\% of Shandong, half of Henan, and all of Hebei had no remaining capacity~\cite{WRI2025china}. The National Energy Administration replaced its 2013 rules for distributed PV by new management measures in January 2025~\cite{NEA2025measures}.

Brazil illustrates the conflict between a legal right to connect and the physical limits of the network. Distributed generation, mostly rooftop and small ground-mounted PV under net metering, has grown to about 39\,GW in more than 3.5~million consumer units by 2025. Under Law 14,300/2022, the credit for the network component of the tariff has been reduced step by step for new systems since 2023~\cite{CanalSolar2026fiob}. Distribution companies increasingly rejected new connections on the grounds that they would reverse the power flow through their transformers. In 2024, the national electricity regulator Ag\^encia Nacional de Energia El\'etrica (ANEEL) defined how such reverse-flow assessments must be performed. It exempted, among others, systems that do not export and small self-consumption systems up to 7.5\,kW~\cite{ANEEL2024ren1098}. The national system operator identified nine states in which reverse flow approaches overload limits, whereas the solar industry argues that connections are refused even where they are technically feasible~\cite{Cenario2025fluxo}.

\subsection{Fixed limits and device requirements}
In Great Britain, homes may connect a single heat pump or charging point and notify the network operator within 28 days if the assessed maximum demand of the premises remains within the rating of the existing service fuse and further conditions are met.\footnote{Under the joint process of the distribution network operators (DNOs) and the Energy Networks Association (ENA), \textit{connect and notify} applies only if one additional device is installed. The cut-out rating is know. Furthermore, the service has no adequacy, integrity, or safety concerns and is not looped. The assessed maximum demand including the new device is below the cut-out rating and at most 13.8\,kVA (60\,A) per phase, unless the premises is metered through current transformers. A heat pump system draws at most 32\,A and is listed as \textit{connect and notify} in the ENA heat pump database. Where applicable, the EV charger's alternating-current output is at most 30\,\% of the maximum import capacity. Otherwise the installer must apply before connecting, so that the network operator can assess whether the supply needs upgrading~\cite{ENA2023connect}.} Export-limitation schemes must comply with Engineering Recommendation G100~\cite{ENAG100}. Since June 2022, new home charging points must also come with off-peak default charging hours and a randomised start delay against synchronised charging (\cref{fig:herding})~\cite{UKSCP2021}. Great Britain has no counterpart to the German Section~14a: network operators cannot throttle individual devices in homes but rely on connection conditions and paid flexibility services. A licence for companies that control EV chargers, electric heating, and batteries, expected from 2028, regulates these third-party load controllers instead of direct access for the grid operator \cite{Gowling2026loadcontrol}.

California's Rule~21, the interconnection tariff approved by the California Public Utilities Commission, requires smart-inverter functions such as volt--var and volt--watt control~\cite{CPUCrule21}. Since March 2026, German connection rules make $Q(V)$ as a volt--var control concept the default for new LV generators , although reactive power has limited impact in dominantly resistive underground cables (\cref{sec:reactive}).

Hawaii reached these limits earlier than most other regions, because its island grids have no interconnections to diversify and average out. Distributed PV corresponds to about half of the statewide peak load. On Oahu, many feeders exceeded 100\,\% of their daytime minimum load by 2013 and 250\,\% by 2016~\cite{Hoke2023der}. Through its interconnection tariff (Rule~14H), the utility requires ride-through, volt--var control, and other advanced inverter functions, which were mandated before certification tests for them existed. It even widened the trip settings of legacy inverters retroactively through firmware updates. The utility could successfully increase the feeder limit for solar from 120\,\% to 250\,\% of the daytime minimum load, mostly through the requirement for every inverter to pass a load-rejection over-voltage test so that the inverter does not generate large voltage increases when the feeder disconnects abruptly \cite{Hoke2023der}.  The test is now part of IEEE~1547.1. Net metering, i.e., feeding in at the same kWh rate as electricity is bought, was closed to new customers in 2015. Under the new tariffs, export at midday is rarely economic, which made batteries highly attractive for most new PV systems \cite{Hoke2023der}. Brazil (since 2023) and the Netherlands (from 2027) have since followed with comparable reforms. To date, more than one third of family homes in Hawaii have rooftop PV \cite{HPR2024smartder}.

Japan combines a narrow voltage band with mandatory inverter functions. Under the Ordinance for Enforcement of the Electricity Business Act (Art.~38), customers supplied at a nominal 100\,V must receive $(101\pm6)$\,V, and at 200\,V $(202\pm20)$\,V~\cite{OCCTO2021pf}, a band of about $\pm6\,\%$ at 100\,V instead of the European $\pm10\,\%$ or the British $+10\,\%/-6\,\%$. Residential PV inverters must therefore limit the voltage rise automatically, by leading reactive power or by reducing their output. Since 2017, the national grid-interconnection code has specified a fixed power factor of 0.95 as the standard setting for LV PV. A revision for systems connected from April 2025 kept this value for systems that export, allowed systems at connection points that only import to follow the rules for installations without reverse power flow, and lets the network operator prescribe an individual value~\cite{OCCTO2024pf}. Japan also conducted one of the earliest field studies of clustered rooftop PV. Between 2002 and 2007, 553 houses with a total of 2.1\,MW of PV were supplied by one distribution network in Ota City. PV output had to be restricted at times to keep the line voltage within the band~\cite{Lave2011ota}. At the system level, PV systems of 10\,kW and above that applied for connection in the Tokyo area since April 2021 must be equipped for online curtailment by the network operator, whereas residential systems below 10\,kW are so far exempt~\cite{TEPCO2025curtail}.

\subsection{Price signals}
In Flanders, part of the network charge depends on the highest 15-minute demand of each household per month. The regulator found this tariff effective and decided against a change to time-of-use pricing~\cite{VREG2025capacity}.

Great Britain has no capacity element for households. The residual network charges are constant throughout the day. The remaining distribution charges vary by region and time band but are billed to suppliers on standard consumption profiles without any current grid-state component \cite{Ofgem2019TCR,Ofgem2026mhhs}. Great Britain is currently introducing settlement in half-hour periods for all customers, which would expose suppliers to the actual consumption profile of their customers, but it is at the discretion of the suppliers whether they pass this on in tariffs that vary with time~\cite{Ofgem2026mhhs}. Furthermore, Ofgem has deprioritised the reform of distribution charges~\cite{Ofgem2025duos}. The most visible signal for households is the national Demand Flexibility Service, for which about two million households and businesses registered in winter 2024/25 to reduce demand at times of national system stress~\cite{NESO2025dfs}. None of these signals reflects the state of a local feeder.

France uses its legacy off-peak tariff, previously for operating water heaters at night with the abundantly available nuclear power at that time, to shift demand towards the PV surplus in the late morning and afternoon. The regulator CRE decided this change with its network tariff TURPE~7. About 14.5~million households (40\,\%) use this tariff \cite{CRE2025hphc}. Although the system with the current smart meter receiver (\textit{Linky}) would technically allow individual control on a feeder level, it is used with static usage windows and across large regions. Germany set up the regulatory basis for dynamic energy tariffs and optional time-variable network charges \cite{EnWG41a,BNetzA2023par14a}, but neither considers the state of a local low-voltage grid or even individual feeder (\cref{sec:storage}). The European Commission proposed in July 2026 that network tariffs contain time-of-use and capacity elements, similar to the Flemish capacity tariff, and that at least 50\,\% of final customers have a smart meter by 2030 and 75\,\% by 2033. The proposal has yet to pass the legislation process \cite{EC2026tariffs}.

\subsection{Operational emergency measures}
In New York, Con Edison reduced the voltage by 8\,\% in parts of Queens and Brooklyn during a heat wave in June 2025 to relieve its network~\cite{ConEd2025voltage}. Cyprus, which like Hawaii operates an island system without interconnection, curtailed 3.3\,\% of its renewable energy in 2022, 13.4\,\% in 2023, and 29\,\% in 2024, to keep conventional units online for stability instead as larger storage is still missing~\cite{PVmag2025cyprus}. When the transmission operator orders curtailment, the distribution operator also disconnects residential PV systems remotely in rotating groups. In consequence, owners reported curtailment on most sunny days of some months~\cite{CyprusMail2025}.

\subsection{Unmanaged growth}
South Africa shows the opposite situation to regulated steering. In response to load shedding in 2022--2023 and rising tariffs, rooftop PV (mostly on commercial buildings) has grown to about 8\,GW, which exceeds the capacity of the national renewable procurement programmes \cite{EngNews2026sa}. By 2025, about 675,000 households had solar power. Bureaucracy and delays in municipal approval have left many systems unregistered though so that network operators cannot distinguish reduced demand from embedded generation. By-laws, billing, and technical rules designed for unidirectional power flow hinder export~\cite{Energize2026sseg}. Grid observability (\cref{sec:observability}) thus becomes a problem before voltage or thermal limits do.

\section{Brief Overview of Mitigation Options}\label{sec:toolbox}

\begin{figure}[!t]\centering
\includegraphics[width=\columnwidth]{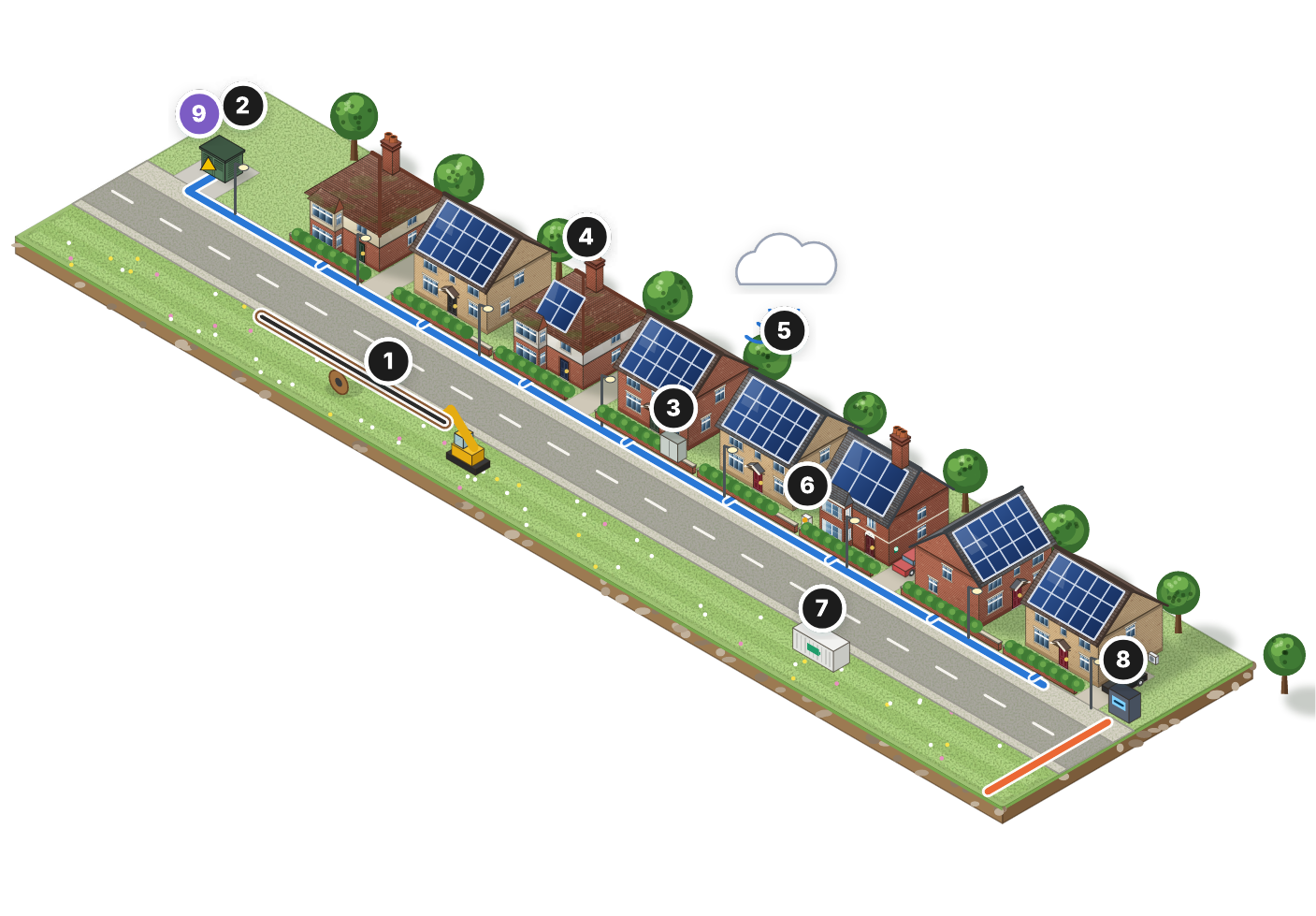}%
\caption{Illustration of the various measures of \cref{tab:toolbox}: (1)~reinforcement, (2)~regulated transformer, (3)~line regulator, (4)~inverter functions, (5)~dynamic limits, (6)~control unit for controllable loads, (7)~community battery, (8)~soft open point, (9)~auto-recloser in the substation.}
\label{fig:toolbox}
\end{figure}

Grid operators can solve some of their problems with grid reinforcement, control of voltage and of connected devices, and novel power-electronic equipment in the previously passive network. \Cref{tab:toolbox} compares them qualitatively. \Cref{fig:toolbox} illustrates them in their ecosystem.

\begin{table*}[!t]\centering
\caption{Effect of mitigation measures on LV network limits (qualitative)}
\label{tab:toolbox}
\footnotesize
\setlength{\tabcolsep}{4pt}
\begin{tabular}{@{}rlcccccllp{5.2cm}@{}}
\toprule
& Measure & V rise & V drop & Thermal & Unbal. & Protect. & Deploy & Cost & Remark \\ \midrule
1 & Reinforcement (cable, substation) & \Yes & \Yes & \Yes & \Prt & \Yes & years & high & Effective against most limits; constrained by civil works, permits, and labour \\
2 & Regulated transformer (rONT) & \Yes & \Yes & \No & \No & \No & months & medium & Cannot serve export and import on different feeders simultaneously \\
3 & LV line regulator & \Yes & \Yes & \No & \Wrs & \No & weeks & medium & Acts on one feeder; can increase unbalance \\
4 & Inverter functions Q(V), P(V) & \Prt & \No & \Wrs & \No & \No & days & low & Limited effect on resistive cables; reactive current increases losses \\
5 & Dynamic export/import limits & \Yes & \Yes & \Yes & \Prt & \No & weeks & low & Requires communication and network model \\
6 & Controllable loads (Section~14a) & \No & \Yes & \Prt & \No & \No & months & low & Requires smart meter gateway; acts on import only \\
7 & Community battery & \Prt & \Prt & \Prt & \No & \No & months & medium--high & Effective only if dispatched for the network \\
8 & Soft open point & \Yes & \Yes & \Yes & \Prt & \Prt & 1--2 years & medium--high & Controlled power transfer between feeders; pilot stage in LV \\
9 & LV auto-recloser & \No & \No & \Prt & \No & \Yes & weeks & medium & Restores supply after temporary faults \\ \bottomrule
\multicolumn{10}{@{}l}{\scriptsize \colorbox{cGreen!75}{\textcolor{white}{\checkmark}} effective \quad \colorbox{cGreen!25}{$\circ$} partly \quad -- no effect \quad \colorbox{cRed!75}{\textcolor{white}{!}} can worsen}
\end{tabular}
\end{table*}

\subsection{Network reinforcement}

Reinforcement by larger or parallel cables and particularly additional substations reduces the impedance and therefore solves various of the  problems discussed in \cref{sec:breaks,sec:converters}. However, its constraints are high cost and long lead times. The German distribution network study of 2014 estimated a need for 130,000--280,000\,km of additional lines and EUR~23--49~billion of investment by 2032, without intelligent technologies \cite{BMWi2014verteilernetz,dena2012verteilnetz}. Curtailment of about 3\,\% of the annual energy of PV and wind plants in the affected networks however could reduce the required expansion by more than 40\,\%. More tersely, the value of the solar energy not produced is lower than the grid cost that its feed-in would cause. Flanders installed more than a thousand additional substations in two years, which cut over-voltage complaints in half (\cref{sec:voltage}). 

Civil works, permits, and the availability of skilled labour determine the rate of reinforcement. Moreover, reinforcement alone cannot restore the old design margins: a feeder rated for the sum of the service fuses of all connected houses would need about ten times its present capacity.
The electricity sold through that feeder may not recover the cost within any reasonable time frame.

On long rural feeders, a larger cross section reduces the resistance only in proportion. Doubling the cross section of Feeder~2 of \cref{sec:village} would roughly double its hosting capacity from 25\,kW to 50\,kW, which is still far below the intended 100\,kW. The cable route would cost on the order of 100\,kEUR for civil works of 90--150\,kEUR per kilometre~\cite{Sillaber2016}.

\subsection{Voltage regulation}

\emph{Voltage-regulating distribution transformers} (German \emph{regelbarer Ortsnetztransformator}, rONT) add an on-load tap changer to the MV/LV transformer. Typical commercial designs (such as the reactor-type MR GRIDCON iTAP, the resistor-type MR ECOTAP VPD, and the Hitachi Energy VRDT) switch taps of the MV winding with vacuum interrupters in several steps and use resistors or reactors for the commutation. MR alone has delivered at least 10,000 units~\cite{MR2025ecotap}. The guideline of VDE FNN confirms that $>$5\,\% of voltage rise of solar electricity injection can be compensated for long feeders, but notes that a regulated transformer does not increase thermal limits and advises against parallel operation of several regulated transformers because of circulating reactive currents~\cite{FNN2016ront}. The same restriction applies to paralleled tap changers at higher voltage levels~\cite{Sarimuthu2016review}. In Great Britain, Electricity North West combined distribution transformers with on-load tap changers, switched LV capacitors, and remotely controlled switches that mesh LV feeders (project Smart Street). In a two-year trial at 38 distribution substations until 2017, the optimised voltage reduced the energy consumption of the customers by about 6\,\% to 8\,\%. The company reported that heat pumps, charging points, and PV could be connected without conventional reinforcement~\cite{ENWL2017smartstreetclosedown}. By 2024/25, 170 of 1,000 units planned for the end of RIIO-ED2 had been installed \cite{Ofgem2026EDannual}.

European DSOs consider the technology mature~\cite{EDSO2025radar}. The German DSO Bayernwerk has equipped about 10,000 of its 77,000 secondary substations (13\,\%) and uses regulated transformers as standard equipment. Still, most of the approximately 600,000 secondary substations in Germany are unregulated~\cite{ZfK2026bayernwerk}. A study of planning principles for 2040 concluded that regulated transformers will be needed in rural and suburban networks merely to keep the present network sizes once EVs charge at home, rather than to allow larger networks~\cite{Arnold2019planung}. 

Importantly, a tap changer shifts the voltage of all feeders connected to the collective busbar of a substation equally. It cannot compensate a voltage rise on one feeder and a voltage drop on another one at the same time or manage a feeder with large loads on one end and a lot of generation on the other one so that under- and over-voltage emerge simultaneously. That can occur for a feeder with large rooftop PV next to a feeder supplying commercial loads at midday or a new development attached to an older industry zone or a historic town centre (\cref{fig:village}).

Electronic tap changers are promoted intensively to replace the mechanical switches by semiconductors and can change taps within a half cycle without contact wear. A prototype for a 5\,kVA single-phase distribution transformer suggested lower reliability than that of conventional off-load tap changers, offset by the absence of oil maintenance and by modular replacement of the electronics~\cite{Quevedo2017electronic}. Simulation studies combine electronic tap changing for voltage regulation with inverter reactive power for local compensation and loss reduction~\cite{Kabiri2015electronic}.

Planning guidance recommends regulated transformers where the LV network is loaded fairly homogeneously, and line regulators in individual feeders where the loading is strongly inhomogeneous~\cite{Sillaber2016}. \emph{LV line regulators} insert an adjustable autotransformer into one feeder. Commercial units switch nine steps with thyristors, with control ranges of typically $\pm6$ to $\pm14$\,\% and three-phase ratings from 22 to 630\,kVA~\cite{Eberle2025lvrsys}. North American utilities routinely use single-phase step-voltage regulators with $\pm10\,\%$ in 32 steps on MV overhead lines, but not in LV networks.
Electronic versions, also with cost-efficient partial-power designs, are known and under development \cite{Keshavarzi2026compact}.

\subsection{Inverter-based voltage support}

PV inverters can absorb reactive power as a function of the voltage, Q(V), or reduce their active power at high voltage, P(V). Both functions are required in several jurisdictions (\cref{tab:inverterpractice}). Numerous coordinated and distributed schemes have been proposed~\cite{Gui2024voltage,Sun2019voltage}, but field application remains largely restricted to local characteristic curves. Since reactive power is of limited effect in resistive cable networks (\cref{sec:reactive}), parameterising the characteristics according to the line type and the position in the feeder, rather than uniformly, would use it where it is effective.

\subsection{Operating envelopes and controllable loads}

Dynamic operating envelopes, introduced first in South Australia, and the control of loads according to Section~14a EnWG transfer the decision to the network operator, which can set time-variable export or import limits based on the actual network state~\cite{Petrou2021limits,Liu2022envelopes}. These measures require communication, a network model, and measurements, which links them to the deployment of smart meters discussed in \cref{sec:observability}. In contrast to ripple control, which switches groups of devices on a schedule, they can respond to the actual state of the feeder.

\subsection{Storage}

Community batteries dispatched by the network operator can absorb midday PV generation and supply evening demand. Home batteries relieve the network only when they respond to a signal that carries local information, such as an operating envelope or a local state-dependent network charge (\cref{sec:storage}). No residential storage fleet is currently operated in accordingly at scale.

\subsection{Power-electronic network equipment}

\emph{Soft open points} (SOPs) replace a normally open point between two feeders by a converter or similar power electronics that transfer controlled active power between the feeders and ideally provide reactive power on each side. In studies of MV networks, a single SOP achieved an improvement similar to network reconfiguration with remotely controlled switches in all branches~\cite{Cao2016benefits} and substantially increased the hosting capacity of an 11\,kV network~\cite{Long2016sop}.
UK Power Networks installed two- and multi-terminal power-electronic devices at low-voltage open points in London and Brighton in the FUN-LV project (2013--2016)~\cite{UKPN2016funlv}, which they subsequently combined with automated reconfiguration switches and expanded it to the network level in a subsequent project \cite{UKPN2023activeresponse}. Western Power Distribution tested the SOP concept on medium voltage and connected two 33\,kV networks through a back-to-back converter of 20\,MW at Exebridge in 2018~\cite{WPD2018fpl}.
A cost--benefit analysis based on UK data estimated SOP costs of USD~100--400 per kVA \cite{Deakin2023sop}. It identified reinforcement deferral and reduced curtailment as the most promising applications, whereas faster supply restoration alone rarely justifies the investment.

Cost is therefore the main barrier for SOPs. Back-to-back SOPs process the entire transferred power. Series--shunt topologies derived from the unified power-flow controller (UPFC) process only the injected power. A UPFC-based SOP rated 1\,MVA can control a power exchange of up to 10\,MVA between feeders~\cite{Jiang2022sop}. In LV networks, the small line impedance means that a series voltage of a small fraction of the phase voltage is sufficient to control the feeder currents. Direct-injection topologies exploit this with low-voltage, high-current series modules that float with the potential of each phase. A shunt converter supplies them through high-frequency links, which avoids line-frequency series transformers~\cite{Lu2023direct}. Sharing the high-frequency magnetics between the modules, reduction of magnetics, and integration of various functions into the same transistors can reduce the size of such a controller by more than one third~\cite{Keshavarzi2026compact,Qin2025sop,10490123,11116202}. 

Series injection does not necessarily require power electronics. A regulator for meshed LV networks injects a series voltage of adjustable magnitude and angle through switched tap transformers. A 150\,kVA prototype was verified in a field test in a German LV network \cite{Lang2019flowr}. Its estimated cost of EUR~22--30~thousand corresponds to the annuity of roughly 1\,km of new cable. In a case study, coupling two neighbouring LV networks of different substations through such a regulator cost about half as much as reinforcement with parallel cables. A plain cable link between the two networks cost only about 2\,\% of the reinforcement, but left the power flow uncontrolled~\cite{Ma2022regulator}.

\emph{Solid-state transformers} (SSTs) replace the line-frequency transformer by a converter chain with a medium-frequency transformer and could control voltage, power flow, and fault current of each feeder~\cite{Huber2016solid}. The British LV Engine project commissioned three 500\,kVA units in 2023--2024. The first prototype failed its initial tests. The system reached an underwhelming average efficiency of 92.5\,\% when supplying a low-voltage DC (LVDC) network. For this special case of DC distribution, the lack of approved meters for billing LVDC customers was identified as the main barrier to deployment~\cite{SPEN2024lvengine}. 
Early DC vehicle chargers had similar problems with selling energy until proper meters became available.
European DSOs expect SSTs to require more than ten years to reach practical relevance~\cite{EDSO2025radar}.
AI datacentres might incubate and accelerate solid-state-transformer technology.

\emph{LVDC distribution} has been tested in Finnish field trials since 2008, including a $\pm750$\,V network supplying residential customers~\cite{Kaipia2016lvdc}. It requires a different protection concept and eliminates reactive power and frequency, but the voltage drop remains a consequence of the line resistance.
Furthermore, protection of DC, which does neither have lossless impedance to limit fault currents nor zero crossings of the current is more complicated and needs a substantial change of the underlying paradigm compared to AC, from sufficiently large fault currents to reliably trigger fuses to likely active suppression of fault currents and rapid disconnection of sources from short circuits through electronics.

\subsection{Protection}

Protection can be modernised incrementally.
Overload protection can follow the thermal state of the protected cable instead of the fuse characteristic. Thermal-replica relays, which integrate the current with the thermal time constant of the protected equipment, are established for motors and medium-voltage cables~\cite{IEC60255-149}. At the low-voltage feeder head, they would require current measurement along the feeder or good real-time state estimation and a controllable switching device.
Single-shot auto-reclosers that fit into existing LV fuse positions and restore supply after temporary faults are commercially available~\cite{Camlin2025bidoyng}. Solid-state circuit breakers interrupt within microseconds and do not depend on large fault currents~\cite{Rodrigues2021sscb}. DC distribution will likely depend on such behaviour due to faster rising fault currents and can use IEC-certified products \cite{ABB2024infinitus}.

\subsection{Grid-forming inverters}

Grid-forming inverters behave as voltage sources and can support the local voltage. However, their fault current remains limited by the semiconductor rating. At present, also their fault ride-through poses specific stability problems. In addition to the known transient angle instability, grid-forming converters can become transiently voltage-unstable when the reactive power they must absorb during a voltage dip exceeds the transfer limit between converter and network. Active power control can aggravate the stability problems \cite{Fang2024transient}. Specifications now include customer-scale devices~\cite{UNIFI2024gfm}, but residential products with grid-forming capability are practically not available to date.

\section{Open Questions}\label{sec:outlook}

The last mile of the electricity grid has grown historically. Due to its immense size, a redesign from scratch does not appear reasonable.
The practical challenge is the identification of affordable measures to support the ongoing transformation. Several questions appear particularly relevant.

\begin{enumerate}
\item \emph{Default behaviour of converters.} How should residential inverters, chargers, and heat pump drives behave in weak networks, including during faults, without requiring an action by the owner? Which fault current and voltage support can be expected from a fleet of small converters, at what cost, and how can the stability of many interacting local controllers be ensured?
\item \emph{Protection with low fault current and sustained overload.} Which detection principles and which electronic switching devices can protect LV feeders reliably when mostly (current-limited) electronics have to provide the fault current, and when sustained moderate overload, which fuses can tolerate for hours, becomes a regular condition? How can solutions be retrofitted into existing cabinets?
\item \emph{Low-cost observability.} Can measurements performed by inverters, chargers, and meters be combined into a reliable observation and estimation of the network state, including topology, phase assignment, and impedances?
\item \emph{Price signals with local information.} How can tariffs that follow wholesale prices be combined with a local component, so that batteries, chargers, and heat pumps respond in a staggered and locally appropriate manner rather than simultaneously, and how large are the resulting local peaks when the price feedback is taken into account~\cite{Hirth2026price}?
\item \emph{Requirements by network type.} Should inverter functions such as volt--var Q(V) and volt--watt P(V) be parameterised according to the line type and the position in the feeder, and how can millions of small devices receive or identify their parameters without individual manual set-up?
\item \emph{Power electronics for an actuated grid.} Can SOPs, partial-power flow controllers, SSTs, or LVDC links become sufficiently inexpensive, efficient, and reliable to compete with reinforcement where reinforcement is slow?
\item \emph{Models and standards.} Load models, stability criteria, and emission limits were developed for networks of passive loads. They need to be extended to converter-dominated LV networks, including the 2--150\,kHz range, dynamic load behaviour, and impedance-based interaction~\cite{Hatziargyriou2021definition,Ronnberg2017supraharmonics,Yan2012voltage}.
\end{enumerate}

Three conclusions for regulation follow from \cref{sec:regulation}. First, measurement below the secondary substation appears to be a condition both for operational control and for targeted reinforcement. Second, price and control signals require a local component, since uniform national signals can increase local peaks. Also uniform device requirements such as Q(V) are of very different value in different feeders locally. Third, connection requirements determine the properties of the installed fleet for decades. Requirements for network-supportive behaviour are least costly when they apply to new devices from the outset.

\section{Conclusion}

LV networks were designed as the passive end of a one-way system. Their designers assumed unidirectional power flow, small and diverse loads, slow, tolerant dynamics, large fault currents, and little need for measurement. Various developments affect all of these assumptions at the same time: electrification, generation and storage in the last mile, and power-electronification. The resulting limitations, namely over-voltage and under-voltage, thermal overload, unbalance, distortion and resonance, impaired protection and simultaneous disconnection, share a common cause. The connected power increases while the impedance of the network remains unchanged. The devices in homes, both loads and generation, follow tech-industry development cycles and change far faster than the network can. Price signals without local information can aggravate these limits by synchronising batteries and flexible loads. Finally, uniform device requirements, such as reactive power control in resistive cable networks, help less than expected.

Regulators have begun to respond. The diversity of their measures, however, indicates that no single measure is sufficient. Reinforcement can resolve several of the limits but is the slowest and most expensive option. Control can be deployed quickly but depends on measurements and rules. Power-electronic network equipment for actuation could combine both but has not yet reached maturity. The adaptation of LV networks to an electrified energy system requires coordinated work of power electronics engineers, network planners, and regulators.

\begin{figure*}[!t]
\begin{sidebar}{Box 2: Secondary networks and open rings}
\begin{minipage}[t]{0.36\textwidth}\vspace{0pt}
Manhattan and various other larger North American city centres use secondary networks. Transformers supplied from several MV feeders operate in parallel on a closed LV mesh. If one MV feeder fails, the remaining feeders supply the load without interruption. Each transformer is connected through a network protector that opens on reverse power flow from the mesh into the MV feeder, which is how MV faults are isolated. PV export into the mesh can therefore cause unintended operation of the protectors. In consequence, such networks impose strict export limits. In New York, about 1\,MW of PV was installed in 2005, of which Con Edison studied each larger installation individually~\cite{NREL2009nyc}.

A German suburban network has a similar physical structure but is operated differently. Cables from adjacent transformers meet in cabinets where they are left open, so that each customer is supplied from one side. Reverse power flow through the transformer is permitted, but the voltage rise along long feeders is limiting. Closing the normally open points would share load and flatten voltage profiles, but would require graded protection across the mesh. Only about 1\,\% of German LV networks are operated as closed meshes~\cite{Weisenstein2021meshing}. British suburban networks are operated in the same way. The open points are typically in link boxes under the pavement. Electricity North West has tested operating such networks interconnected~\cite{ENWL2018interconnected}.
\end{minipage}\hfill
\begin{minipage}[t]{0.62\textwidth}\vspace{0pt}
\includegraphics[width=\linewidth]{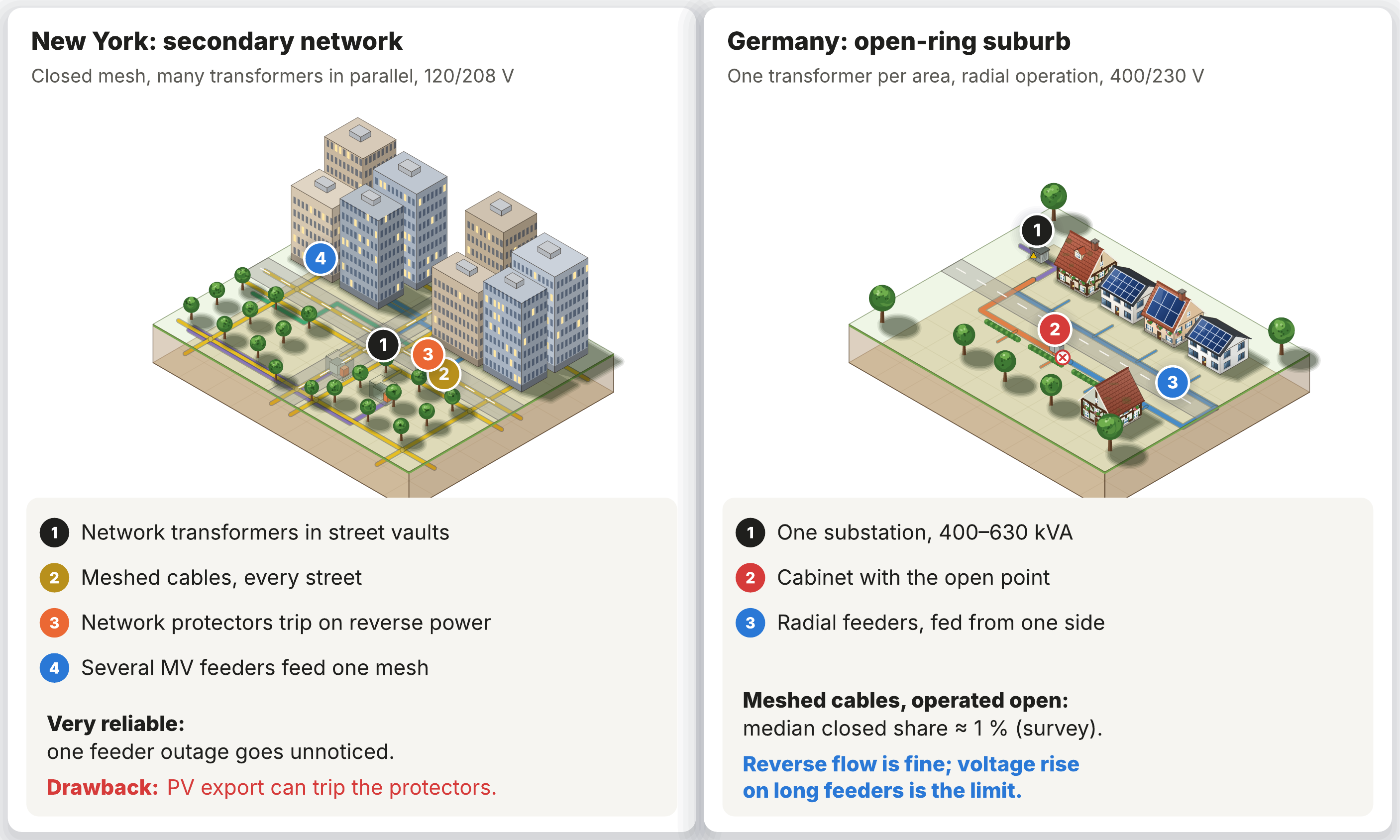}%
\end{minipage}
\end{sidebar}
\end{figure*}

\section*{Acknowledgement}
Artificial intelligence supported rephrasing and refinement of text, format, layout, and artwork. All conception, outlining, drafting, and polishing was done manually.

\balance
\bibliographystyle{IEEEtran}
\bibliography{IEEEabrv,refs_uk}

\end{document}